\documentclass[aps,twocolumn,superscriptaddress,nofootinbib,prb,floatfix]{revtex4-2}

\usepackage{graphicx}
\usepackage{placeins} 
\usepackage{amssymb,amsmath,amsfonts,bm}
\usepackage[normalem]{ulem}
\usepackage{hyperref}
\usepackage[dvipsnames]{xcolor}
\hypersetup{urlcolor=RoyalBlue, colorlinks=true,citecolor=RoyalBlue,linkcolor=RoyalBlue} 
\usepackage{physics}
\usepackage[final]{showkeys}
\usepackage{float}

\begin{document}
\title{Ising theory of topological transitions in planar dimer-loop models}

\author{Jay Pandey}
\affiliation{Department of Theoretical Physics, Tata Institute of Fundamental Research, 1 Homi Bhabha Road, Mumbai 400005} 
\author{Kedar Damle}
\affiliation{Department of Theoretical Physics, Tata Institute of Fundamental Research, 1 Homi Bhabha Road, Mumbai 400005}

\date{\today}
\begin{abstract}
We develop an effective theory for the Ising character of recently identified phase transitions between two topologically-distinct liquid phases in a class of two-dimensional frustrated spin $S=1$ magnets with competing anisotropies, whose low-temperature physics admits a description in terms of fully-packed dimer-loop models on planar lattices. The key ingredient of this theory is our identification of local Ising variables $\zeta$ and the corresponding dual Ising variables $\tau$, both of which admit a precise operational definition in terms of the original dimer-loop model and its observables. In nonbipartite dimer-loop models, we demonstrate that $\sigma(\vec{r})$, the local uniform magnetization density of $\zeta$, has critical behavior characteristic of the ferromagnetic Ising transition in two dimensions, while the test defect correlators of the dimer-loop model are correctly described by correlators of the dual Ising spin $\tau$. In the bipartite case, we argue that long-distance correlations of the Ising variables $\zeta$ have two components. One of these is controlled by the correlations of $\sigma(\vec{r})$, while the other is an oscillatory component with interesting critical behavior. We parametrize the strength of the corresponding oscillatory part of $\zeta$ by a coarse-grained field $\psi_{I}(\vec{r})$, and relate $\psi_{I}(\vec{r})$ to the height field $h(\vec{r})$ of the usual coarse-grained height theory for such fully-packed models. In this bipartite case, we demonstrate that the critical behavior of the oscillatory part of the correlation function of the dimer-loop occupation variables is best understood in terms of an interesting interplay between these Ising fields $\sigma$ and $\psi_{I}$, while the critical behavior of defect correlators of the dimer-loop model reflects the combined result of the correlations of the dual Ising variable $\tau$ and the correlations of vortex-like defects in the height field $h(\vec{r})$. We find that the predictions of this scaling theory match well with the results of earlier work as well as our own computational results.
\end{abstract}

\maketitle

\section{Introduction}
\label{sec:Intro}
Frustrated magnets have remained of interest in condensed matter physics in part due to the continuing discovery of new candidate materials, and in part due to the hope that they might realize interesting new physics, in particular, spin-liquid phases that are best understood in terms of emergent low-energy degrees of freedom~\cite{Bramwell_Gingras_review_2001_science,Balents_nature2010,
Broholm_Cava_Kivelson_Nocera_Norman_Senthil_Science_2020,Bramwell_Harris_review2020,
Clark_Abdeldaim_Annual_Review_of_Material_Research_2021,
Knolle_Moessner_Annual_Review_of_Condensed_Matter_Physics_2019}. 

A particularly well-understood possibility of this kind is the Coulomb spin liquid state~\cite{Henley_Coulombphasesreview2010} realized in a class of 
spin-ice materials~\cite{Bramwell_Gingras_review_2001_science,Bramwell_Harris_review2020}.
Recent work has added to our understanding of such possibilities by identifying the existence of an interesting regime of couplings in a class of two-dimensional spin $S=1$ frustrated magnets with competing anisotropies~\cite{Kundu_Damle_PRX_2025}. If this regime can be realized in a material, the prediction~\cite{Kundu_Damle_PRX_2025} is that the magnet will display two topologically-distinct Coulomb liquid phases at low temperature, separated by an interesting phase transition that has a correlation length exponent that falls in the Ising universality class. 

The low-temperature physics in this interesting regime admits a description in terms of fully-packed dimer-loop models~\cite{Kundu_Damle_PRX_2025,Kundu_Damle3Dpreprint2025,
Pandey_Kundu_Damle_NonBipartiteDimerLooparXiv2026,Kundu_thesis2024} defined on a lattice whose links correspond to the locations of the spins of the $S=1$ frustrated magnet. These dimer-loop models are interesting in their own right as natural interpolations of the well-studied and well-understood fully-packed dimer models~\cite{Fisher_1961,Fisher_Stephenson_1963,Kasteleyn_1961_1209,Kasteleyn_1963} and fully-packed loop models~\cite{Blote_Nienhuis_1994_PRL,Kondev_Gier_Nienhuis_1996,Liu_Deng_Garoni_2011} that provide the simplest classical examples of entropy-dominated liquid phases~\cite{Henley_Coulombphasesreview2010}. 

In terms of this dimer-loop description, the easy-axis components $S^z_r$ of the original $S=1$ spin variables are linearly related to the dimer and loop occupation numbers of the corresponding links of the lattice whose links host the sites of the frustrated magnet. The key finding of these studies is that such systems generically host two topologically-distinct liquid phases, separated by an interesting transition that has a numerically estimated correlation length exponent $\nu \approx 1$ (with rather small error bars) that strongly suggests that these transitions all fall in the Ising universality class. 

In geometric terms, the two phases are distinguished by the loop size distribution, which is dominated by short loops in one phase, while exhibiting power-law behavior dominated by large loops in the other phase~\cite{Kundu_Damle_PRX_2025,Kundu_Damle3Dpreprint2025,
Pandey_Kundu_Damle_NonBipartiteDimerLooparXiv2026}. In dynamical terms, the two phases are distinguished by the dynamics of a pair of elementary test defects introduced into the fully-packed system~\cite{Kundu_Damle_PRX_2025,Kundu_Damle3Dpreprint2025,
Pandey_Kundu_Damle_NonBipartiteDimerLooparXiv2026}. One of these corresponds to the free end of an open string, while the other corresponds to the termination of this open string on a loop. In the short-loop phase, these two defects are bound to each other in the sense that the probability that they are a distance $r$ apart (equivalently, the test-defect correlation function) falls off exponentially with $r$. In contrast, in the long-loop phase, the two defects are however deconfined. 

The sense in which they are deconfined in the two dimensional long-loop phase depends on whether the dimer-loop model is bipartite or not: In the non-bipartite case~\cite{Pandey_Kundu_Damle_NonBipartiteDimerLooparXiv2026}, the test-defect correlator goes to a nonzero constant in the large-$r$ limit in the long-loop phase, {\em i.e.}, exhibits true deconfinement.  In contrast,  in the bipartite case~\cite{Kundu_Damle_PRX_2025}, the test-defect correlator decays as a power-law with $r$ in the long-loop phase, {\em i.e.}, it exhibits power-law deconfinement. This is related to the fact that both the short-loop and the long-loop phases are Coulomb liquids in the bipartite case and admit a description~\cite{Kundu_Damle_PRX_2025} in terms of a fluctuating divergence-free polarization field $\vec{P}$.
Note however that elementary test defects exhibit true deconfinement in the three-dimensional long-loop Coulomb phase~\cite{Kundu_Damle3Dpreprint2025}.

Finally, the transition between the two liquid phases can also be thought of as a topological transition~\cite{Kundu_Damle_PRX_2025,Kundu_Damle3Dpreprint2025,
Pandey_Kundu_Damle_NonBipartiteDimerLooparXiv2026}. In the bipartite case~\cite{Kundu_Damle_PRX_2025,Kundu_Damle3Dpreprint2025}, it corresponds to a confinement-deconfinement transition exhibited by the flux of the divergence-free polarization field $\vec{P}$ in samples with a periodic boundary condition. In the non-bipartite case~\cite{Pandey_Kundu_Damle_NonBipartiteDimerLooparXiv2026} with periodic boundary conditions, configurations are characterized by a  $Z_2$-valued winding number in each periodic direction, analogous to the winding numbers defined for the fully-packed triangular lattice dimer model~\cite{Moessner_Raman_2008}. The transition then corresponds to three of the four winding sectors being suppressed in the thermodynamic limit in the short-loop phase but not in the long-loop phase~\cite{Pandey_Kundu_Damle_NonBipartiteDimerLooparXiv2026}.
\begin{figure}
\centering
\includegraphics[width=\linewidth]{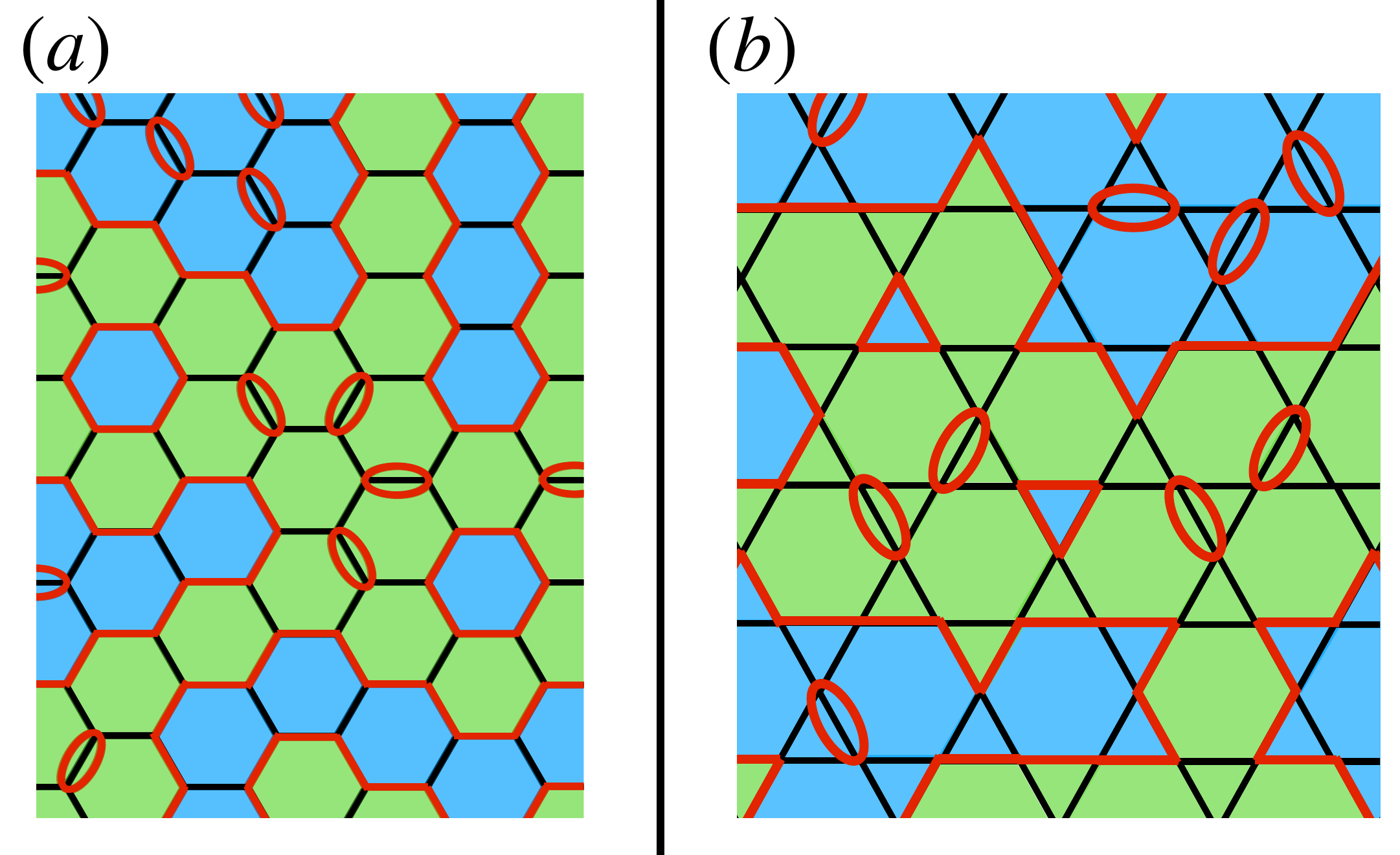}
\caption{(a) and (b): Configurations of dimers and closed loops respecting the full-packing and hard-core constraints on the honeycomb lattice (left) and kagome lattice (right). Dimers are shown in red as length-two loops traversing a single honeycomb bond twice in both directions. Extended closed loops are (also shown in red) traversing, only once, multiple bonds of the lattice. Also shown are the corresponding Ising spin variables $\zeta$ located at dual lattice sites at the centers of the plaquettes of the original lattice. Green (blue) plaquettes correspond to Ising spins in the $\zeta = 1$ ($\zeta = -1$) state. Nontrivial loops (of length $s> 2$) thus play the role of  domain walls separating oppositely oriented Ising spin domains.}
\label{fig:FullyPackedConfig}
\end{figure}

These characterizations of the phases and the transition between them are all quite far-removed from the usual description of a two-dimensional Ising theory. Why then is the correlation length exponent equal to its two-dimensional Ising value of $\nu = 1$ within numerical error bars? In previous work on three-dimensional bipartite dimer-loop models, the analogous question was partially addressed via some heuristic arguments~\cite{Kundu_Damle3Dpreprint2025}. The purpose of the present work is to demonstrate that a much more detailed understanding of this Ising behavior is possible in the two-dimensional case.  The result is a complete scaling theory for the Ising character of these phase transitions.

The key ingredient of this theory is our identification of local Ising variables $\zeta$ and the corresponding dual Ising variables $\tau$, both of which admit a precise operational definition in terms of the original dimer-loop model and its observables. 
These precise operational definitions of the basic variables that enter the scaling theory allows us to use detailed numerical tests to validate our conclusions. In addition, we find that this theory provides a full account of all the long-distance correlators studied in Ref.~\cite{Kundu_Damle_PRX_2025} and Ref.~\cite{Pandey_Kundu_Damle_NonBipartiteDimerLooparXiv2026}. 

In nonbipartite dimer-loop models, we demonstrate that $\sigma(\vec{r})$, the local uniform magnetization density of $\zeta$, has critical behavior characteristic of the ferromagnetic Ising transition in two dimensions, while the elementary test defect correlators of the dimer-loop model map to correlators of the dual Ising spin $\tau$. 
\begin{figure}
\centering
\includegraphics[width=\linewidth]{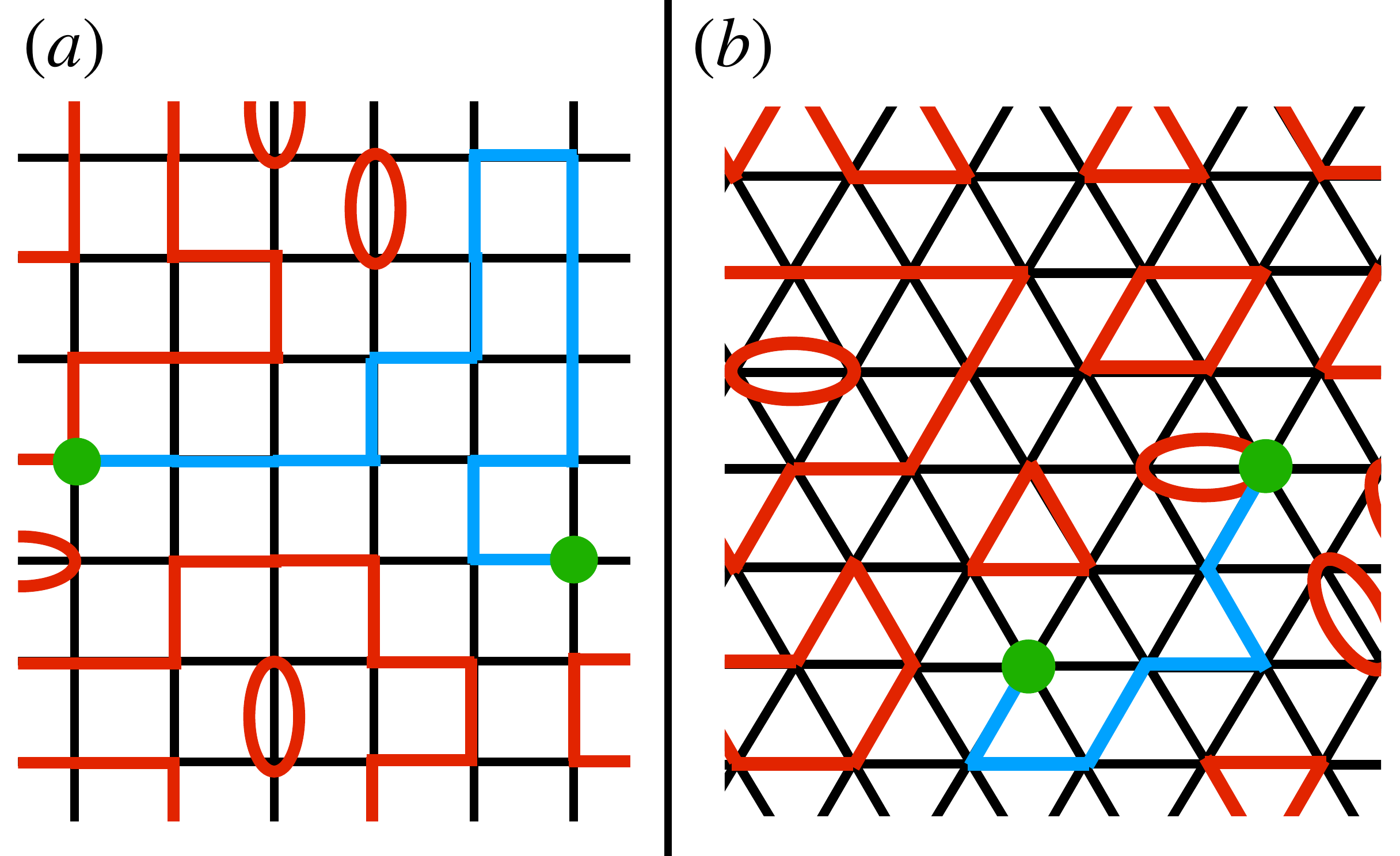}
\caption{(a) and (b): Configurations of the dimer-loop model (depicted with the same conventions as Fig.~\ref{fig:FullyPackedConfig}) that violate the full-packing and hard-core constraints in a minimal way, creating a pair of elementary defects at a pair of sites. One of these sites has only one loop segment touching it, which violates the full-packing constraint. This site corresponds to the end of an {\em open string} (blue) whose other end terminates on a different loop (either a nontrivial loop or a dimer) at a site that violates the hard-core condition.}
\label{fig:HalfVortexSchematic}
\end{figure}

In the bipartite case, apart from this Ising criticality exhibited by the uniform magnetization field $\sigma(\vec{r})$, long-distance correlations of the Ising variables $\zeta$ also have an {\em oscillatory component} with interesting critical behavior. We parametrize the strength of the corresponding oscillatory part of $\zeta$ by a coarse-grained field $\psi_{I}(\vec{r})$, and relate $\psi_{I}(\vec{r})$ to the height field $h(\vec{r})$ of the usual coarse-grained height theory~\cite{Kundu_Damle_PRX_2025,Henley_Coulombphasesreview2010,
Ramola_Damle_Dhar_PRL_2015,Patil_Dasgupta_Damle_2014,Desai_Pujari_Damle_2021} for such fully-packed models. In this bipartite case, we demonstrate that the critical behavior of the oscillatory part of the correlation function of the dimer-loop occupation variables is best understood in terms of an interesting interplay between these coarse-grained Ising fields $\sigma(\vec{r})$ and $\psi_{I}(\vec{r})$. On the other hand, the critical behavior of the elementary defect correlators of the dimer-loop model reflects the combined result of the correlations of the dual Ising variable $\tau$ and the correlations of vortex-like defects in the height field $h(\vec{r})$. 

The rest of this paper is organized as follows: In Sec.~\ref{sec:Review}, we review the dimer-loop models, their connection with spin systems, their phase diagram, and, in the bipartite case, their description in terms of a field theory for a coarse-grained height field $h(\vec{r})$. We also review the algorithm of Refs.~\cite{Kundu_Damle_PRX_2025,Kundu_Damle3Dpreprint2025,Kundu_thesis2024,
Pandey_Kundu_Damle_NonBipartiteDimerLooparXiv2026}, which we use for the additional computational work described in Sec.~\ref{sec:FreshComputations} (see below). In Sec.~\ref{sec:IsingVariables}, we introduce the precise definitions of the Ising field $\zeta$ and its dual $\tau$. 
In Sec.~\ref{sec:FreshComputations}, we describe the additional numerical results we have obtained in order to fully test the predictions of our Ising theory for these confinement-deconfinement transitions.
In Sec.~\ref{sec:ScalingTheory}, we develop our scaling theory and summarize the resulting predictions for the critical properties of the transition and the long-wavelength behavior of various correlation functions in both phases. We also
 provide evidence that this scaling theory correctly accounts for some of the puzzling earlier results of Ref.~\cite{Kundu_Damle_PRX_2025} as well as our own additional Monte Carlo results. Finally, in Sec.~\ref{sec:Discussion}, we provide a discussion of our results and flag an interesting open question that is motivated by these results.

\section{Dimer-loop models: A review}
\label{sec:Review}
The partition function of the fully packed dimer-loop model is given by
\begin{equation}
	Z(w)= \sum_{\mathcal{C}} w^{n_d(\mathcal{C})},
	\label{eq:Partfn}
\end{equation}
where $n_d(\mathcal{C})$ denotes the number of dimers in a fully-packed configuration $\mathcal{C}$ of dimers and loops (see Fig.~\ref{fig:FullyPackedConfig}). Each dimer (equivalently, a {\em trivial loop} of length $s=2$) carries a fugacity $w \geq 0$, while loops of length $s > 2$ carry unit fugacity. In this convention, the length $s$ of a loop refers to the number of sites it touches.  As $w$ is tuned from $0$ to $\infty$, the model interpolates between two well-known limits: the $O(1)$ fully packed loop model~\cite{Blote_Nienhuis_1994_PRL,Kondev_Gier_Nienhuis_1996,Liu_Deng_Garoni_2011} at $w = 0$, and the fully packed dimer model~\cite{Kasteleyn_1961_1209,Fisher_1961,Fisher_Stephenson_1963} in the $w \to \infty$ limit. 

The two limits are not smoothly connected. Indeed, previous work has established that there is an intervening phase transition at a nonzero finite $w_c$, which separates these two limits on both bipartite and nonbipartite lattices in two dimensions, as well as on some three-dimensional lattices.~\cite{Kundu_Damle_PRX_2025,Pandey_Kundu_Damle_NonBipartiteDimerLooparXiv2026,
Kundu_Damle3Dpreprint2025,Kundu_thesis2024}. In geometric terms, this transition is from a long-loop phase at small $w$, with a power-law loop size distribution, to a short-loop phase at large $w$, which is dominated by small loops. In the long-loop phase the power-law loop size distribution matches very well in two dimensions to the known properties of loops of the six-vertex model (equivalently, the O($1$) loop model universality class). At $w_c$ in the two-dimensional examples, the loop size distribution is again a power law, but with a different set of universal exponents characterizing this power-law scaling behavior.

Quite generally on bipartite lattices, fully-packed dimer-loop configurations contributing to the partition function $Z$ can be described in terms of a divergence-free polarization field 
$\vec{P}_{\langle AB \rangle} = \hat{e}_{\langle AB \rangle} (n_{\langle AB \rangle} - 1/z)$ 
on links $\langle AB \rangle$ of the bipartite lattice, where $\hat{e}_{\langle AB \rangle}$ is the unit-vector from the $A$ sublattice site to the $B$ sublattice site of the link, $z$ is the coordination number of the lattice and the link occupation number $n_{\langle AB \rangle}$ is $0$ if the link is unoccupied, $1/2$ if it is occupied by a segment of a nontrivial loop, and $1$ if it is occupied by a dimer~\cite{Kundu_Damle_PRX_2025,Pandey_Kundu_Damle_NonBipartiteDimerLooparXiv2026,
Kundu_Damle3Dpreprint2025,Kundu_thesis2024}. The divergence-free constraint on $\vec{P}$ is a restatement of the full packing constraint on the dimer-loop configurations. 

Solving for the zero-divergence constraint by writing the polarization field as the transverse derivative of a scalar height field, $P_{\mu} = \epsilon_{\mu \nu} \Delta_{\nu} H(\vec{R})$, defines a microscopic height field $H(\vec{R})$ on sites $\vec{R}$ of the dual lattice (we will consistently use $\vec{R}$ for such dual lattice sites, while $\vec{r}$ will be used both for sites of the original lattice on which the dimer-loop model is defined, and as the spatial coordinate for coarse-grained fields). As in the pure dimer and pure loop limits, long-wavelength properties of the dimer-loop model at all $w$ admit a description via a Gaussian effective field theory written in terms of $h(\vec{r})$, a coarse-grained version of the microscopic height, with effective action
\begin{equation}
S = \pi g \int d^2r (\nabla h)^2 \; ,
\label{eq:Seff}
\end{equation}
where $g(w)$ is a $w$-dependent stiffness parameter~\cite{Kundu_Damle_PRX_2025,Henley_Coulombphasesreview2010}.

With periodic boundary conditions, the flux of this polarization field in each periodic direction is a topological quantity unaffected by local changes to the dimer-loop configuration~\cite{Kundu_Damle_PRX_2025,Pandey_Kundu_Damle_NonBipartiteDimerLooparXiv2026,
Kundu_Damle3Dpreprint2025,Kundu_thesis2024}; this is a natural generalization of the well-known characterization of fully-packed dimer configurations in terms of such fluxes~\cite{Henley_Coulombphasesreview2010}. 
In terms of this topological flux invariant, the transition at $w_c$ also admits a characterization as a confinement-deconfinement phenomenon, whereby only integer-valued fluxes survive the thermodynamic limit in the large-$w$ phase, while both half-odd-integer and integer flux sectors contribute to $Z$ in the thermodynamic limit for $w<w_c$.
In the nonbipartite case, there is an analogous topological distinction between the two phases in terms of $Z_2$ valued winding numbers for systems with periodic boundary conditions~\cite{Pandey_Kundu_Damle_NonBipartiteDimerLooparXiv2026,Moessner_Raman_2008}. 

There is yet another characterization of the difference between the two phases, in terms of oscillatory behavior of the correlation function of dimer-loop variables at the columnar (three-sublattice) wavevectors for square-lattice (honeycomb-lattice) dimer loop models. In the large-$w$ phase, this correlation function has a part that decays as a power-law with oscillations at these wavevectors.   These oscillatory power-laws in the large-$w$ phase of the dimer-loop model are continuously connected to the well-known behavior of the fully-packed dimer model, which constitutes the $w \rightarrow \infty$ limit of the dimer-loop model. In this well-understood limit,  these correlations are known to to correspond to the correlation function
\begin{equation}
\langle e^{2\pi i h(\vec{r})} e^{-2 \pi i h(0)}\rangle
\label{eq:Exp2pihCorrelator}
\end{equation}
 of the Gaussian effective field theory. 
 
 In Ref.~\cite{Kundu_Damle_PRX_2025}, it was argued that the flux confinement-deconfiment transition separating the large-$w$ phase from the small-$w$ phase implied that the coarse-grained field $h(\vec{r})$ in Eq.~\ref{eq:Seff} had a compactification radius of $1$  throughout the large-$w$ phase, but the corresponding compactification radius in the small-$w$ phase was pinned at $1/2$. Since the leading term in the height representation of the columnar or three-sublattice Fourier mode of dimer-loop variables is, on symmetry grounds, the vertex operator $\exp(2\pi i h)$, the correlations of the columnar or three-sublattice order parameter have a power-law form determined by the correlation function of this vertex operator in the large-$w$ phase of the dimer-loop model, but not in the small-$w$ phase. This is because $\exp(2\pi i h)$ is not a ``legal'' operator of the effective field theory Eq.~\ref{eq:Seff} when the compactification radius is $1/2$, as is the case in the small-$w$ phase. This provides a rationale for the absence of this power-law oscillatory component of the dimer-loop correlation function in the small-$w$ phase. [In Sec.~\ref{sec:ScalingTheory}, we will provide a much more precise argument for this distinction between the two phases; this argument has the virtue of also predicting the critical properties of the three-sublattice and columnar order parameters.]

Configurations with open strings (see Fig.~\ref{fig:HalfVortexSchematic}), {\em i.e.}, a simple path of links occupied by segments of a loop that has been cut open,  do not contribute to the partition function $Z(w)$ of the fully-packed system, since the full-packing constraint prohibits the elementary defects at each end of such an open string~\cite{Kundu_Damle_PRX_2025,Pandey_Kundu_Damle_NonBipartiteDimerLooparXiv2026,
Kundu_Damle3Dpreprint2025,Kundu_thesis2024}. Each such elementary defect corresponds to a site that is touched by only one loop segment. The corresponding elementary antidefect can be of two types: First, it can be associated with a site touched by three loop segments, two of which can be chosen to be part of a closed loop. Second, it can correspond to a site that is touched by a dimer (which counts as a closed loop of length $s=2$) and by a segment of a nontrivial (length $s > 2$) loop. Since dimers and nontrivial loops are hard-core objects, such antidefects are also forbidden in the statistical mechanics of these fully-packed dimer-loop models. Note that a site not touched by any dimer or loop can be viewed as a bound state of two elementary defects, {\em i.e.} a double defect (with a similar notion of double antidefects). And naturally, all such bound states of defects or antidefects are also excluded from the configuration space of the fully-packed dimer-loop model.

In the bipartite problems, such an elementary defect-antidefect pair corresponds to a pair of half-vortices of vorticity $\pm 1/2$ in the height field $h(\vec{r})$ of the coarse-grained effective field theory Eq.~\ref{eq:Seff}, while a bound-state of two defects or two antidefects (as interpreted above) is associated with unit vortices in this height field. In the nonbipartite case, there is no such interpretation in terms of vorticity, since there is no coarse-grained height theory that describes the long-distance properties of the system.

The computational algorithm used in the work of Refs.~\cite{Kundu_Damle_PRX_2025,Pandey_Kundu_Damle_NonBipartiteDimerLooparXiv2026,
Kundu_Damle3Dpreprint2025,Kundu_thesis2024} also allows a direct measurement of the correlation function $C^{(e)}(\vec{r})$ of an elementary defect-antidefect pair, operationally defined as the following ratio of the partition functions:
\begin{equation}
C^{(e)}(\vec{r}) = Z_{(e)}(w)/Z(w) \; ,
\label{eq:CeDefn}
\end{equation}
where $Z_{(e)}(w)$ is the partition function of a  system in which there is such an defect-antidefect pair separated by $\vec{r}$ and $Z(w)$ is the partition function of the original dimer-loop model with no defects (here, we use the supescript $e$ for ``elementary''). Specifically, the ``half-vortex update'' introduces an elementary defect-antidefect pair into a fully-packed configuration, keeps the elementary defect fixed at the ``tail of the worm'', and constructs a random walk for the antidefect at the ``head of the worm'', which updates the configuration before the antidefect returns to the defect site and the two annihilate. The histogram ${\tilde{C}}^{(e)}(\vec{r})$ of the head-to-tail displacement of the worms of the so-called ``half-vortex worm update'' is a Monte Carlo estimator for $C^{(e)}(\vec{r})$. 

In a similar way, the ``unit-vortex worm'' update procedure provides partial information about $C^{(d)}(\vec{r})$, the analogous correlation function defined as the following ratio of partition functions:
\begin{equation}
C^{(d)}(\vec{r}) = Z_{(d)}(w)/Z(w) \; ,
\label{eq:CdDefn}
\end{equation} 
where $Z_{(d)}(w)$ is the partition function a  system in which there is a pair of double-defects (a site not touched by any loop or dimer and the corresponding antidefect) separated by $\vec{r}$ and $Z(w)$ is the partition function of the original dimer-loop model with no defects (here, we use the superscript $d$ for double-defects). Specifically, deconfined behavior of the histogram ${\tilde{C}}^{(d)}(\vec{r})$ of head-to-tail displacements of these unit-vortex worms implies the deconfinement for  $C^{(d)}(\vec{r})$, although confined behavior of ${\tilde{C}}^{(d)}(\vec{r})$ cannot be used to conclude anything definite about confinement of $C^{(d)}(\vec{r})$~\cite{Kundu_Damle_PRX_2025,Pandey_Kundu_Damle_NonBipartiteDimerLooparXiv2026,
Kundu_Damle3Dpreprint2025,Kundu_thesis2024}.

In the small-$w$ long-loop phase of the bipartite problems, $C^{(e)}(\vec{r})$ was found to have power-law correlations with a power-law exponent that fits well to the predictions of the coarse grained height field theory Eq.~\ref{eq:Seff}~\cite{Kundu_Damle_PRX_2025}. In contrast, $C^{(e)}(\vec{r})$ was found to decay exponentially at large $r$ in the large-$w$ short-loop phase in the bipartite models, and this was understood as being related to the topological flux confinement phenomenon that characterises the short-loop phase~\cite{Kundu_Damle_PRX_2025}.
The behavior of $C^{(e)}(\vec{r})$ in the nonbipartite case is different: In the long-loop phase, it displays genuinely deconfined behavior, and goes to a nonzero constant at large $r$~\cite{Pandey_Kundu_Damle_NonBipartiteDimerLooparXiv2026}. This was understood~\cite{Pandey_Kundu_Damle_NonBipartiteDimerLooparXiv2026} as being analogous to similar and well-known behavior of the elementary defects of the usual triangular-lattice dimer model~\cite{Moessner_Sondhi_2003,Moessner_Sondhi_Fradkin_2001}. However, in the short-loop phase of these nonbipartite models, the behavior was similar to the behavior in the bipartite short-loop phase~\cite{Pandey_Kundu_Damle_NonBipartiteDimerLooparXiv2026}.
In the bipartite case, ${\tilde{C}}^{(d)}(\vec{r})$  has power-law behavior in the short-loop phase, implying power-law deconfined behavior of $C^{(d)}(\vec{r})$~\cite{Kundu_Damle_PRX_2025}. In the nonbipartite problem,  ${\tilde{C}}^{(d)}(\vec{r})$  goes to a nonzero constant in the large-$r$ limit, implying similar long-range behavior of $C^{(d)}(\vec{r})$~\cite{Pandey_Kundu_Damle_NonBipartiteDimerLooparXiv2026}. Thus, the transition also has a dynamical characterization in terms of the confinement or deconfinement of test-defect correlation functions $C^{(e)}(\vec{r})$ and $C^{(d)}(\vec{r})$.

The transition at $w_c$ is associated with a diverging correlation length in all the cases studied so far~\cite{Kundu_Damle_PRX_2025,Kundu_Damle3Dpreprint2025,
Pandey_Kundu_Damle_NonBipartiteDimerLooparXiv2026}. In two dimensions, the corresponding exponent was found to be $\nu =1 $ to within statistical errors (which are rather small)~\cite{Kundu_Damle_PRX_2025,Pandey_Kundu_Damle_NonBipartiteDimerLooparXiv2026}. This suggests a transition in the two dimensional Ising universality class. The specific heat was found to display a correspondingly weak singularity, that can also be fit reasonably well to the logarithmic behavior characteristic of an Ising transition in two dimensions~\cite{Kundu_Damle_PRX_2025,Pandey_Kundu_Damle_NonBipartiteDimerLooparXiv2026}. As already noted in the Introduction, our goal here is to clarify the precise sense in which this transition is an Ising transition.

\section{Ising variables}
\label{sec:IsingVariables}
Our key insight is the identification of a natural construction that uniquely defines, up to a global $Z_2$ spin flip, an Ising field $\zeta(\vec{R})$ on plaquette centers $\vec{R}$ that form the dual of the planar lattice on whose links live the dimers and loops of a two-dimensional fully-packed dimer-loop model. This construction, illustrated pictorially in Fig.~\ref{fig:FullyPackedConfig}, proceeds as follows: On the dual lattice, fix $\zeta(\vec{R} = 0)$ randomly to be $+1$ or $-1$. This random choice fixes the corresponding $Z_2$ ambiguity in our construction and introduces a global $Z_2$ symmetry, in much the same way that the global $Z_2$ symmetry appears in the Fortuin-Kastelyn (FK) cluster representation~\cite{Fortuin_Kasteleyn_1972,Chayes_1997} of Ising models (although our construction itself is unconnected with the FK representation). 

With $\zeta(0)$ fixed in this manner, the rest of the Ising field $\zeta(\vec{R})$ is constructed as follows:  Each $\vec{R} \neq 0$ is reached from the origin along a dual lattice path, comprising links of the dual lattice. When each dual lattice link along this path is traversed, one checks if it crosses a segment of a nontrivial loop ({\em i.e.}, a segment of a loop of length $s > 2$). If this is the case, one flips the Ising variable upon crossing this loop segment, so that the $\zeta$ on either side of the loop segment have opposite sign. On the other hand, if the dual lattice link traversed crosses a dimer or an empty link of the original lattice, the Ising variable is not flipped, so that the $\zeta$ on either side have the same sign. 

For this construction of $\zeta(\vec{R})$ to be free of any ambiguity associated with the choice of path from the origin to $\vec{R}$ on the dual lattice, one needs two things: First, it is obvious that the full packing and hard core constraints need to be obeyed everywhere by the configuration of the dimer-loop model. In addition, when periodic boundary conditions are imposed, there is also a second perhaps less obvious condition, which is topological in nature: In the bipartite cases, the configuration must belong to one of the integer flux sectors, with both components of the flux vector being an integer. In the non-bipartite cases, the equivalent restriction is that the $Z_2$-valued winding variable in both directions should be even. Together, these conditions imply that $\zeta(\vec{R})$ flips sign an even number of times when we traverse any loop on the dual lattice, including (when periodic boundary conditions are used) loops that wind around a periodic direction.

Now, consider the situation that arises during the construction of worms in the ``half-vortex'' worm algorithm that already played a role in our discussion  in Sec.~\ref{sec:Review}. What this worm update does at intermediate steps is to create an open string connecting an elementary defect, say at the origin, to an elementary antidefect at a site $\vec{r}$. Since we identify the nontrivial loops of a dimer-loop configuration with domain walls of an Ising variable $\zeta(\vec{R})$ on the dual lattice, the interpretation of this open string follows immediately: this open string, which connects the head and the tail of the worm constructed by the ``half-vortex'' worm algorithm, maps to a string of frustrated bonds that is forced into the corresponding Ising configurations, exactly as in Kadanoff and Ceva's construction~\cite{Kadanoff_Ceva_1971} of the disorder operators $\tau(\vec{r})$ (that play the role of the dual Ising field in the well-known duality transformation of planar Ising models). 

This argument is motivated by a similar line of reasoning, that was used to interpret the analog of the defect correlator $C^{(e)}(\vec{r})$ in our recent work on dimer models that admit an interpretation in terms of the physics of planar Ising models~\cite{Chaudhury_Pandey_Damle_preprint}.
For completeness, we now provide a somewhat more detailed account of this line of reasoning:
The idea of the original disorder operator construction of Kadanoff and Ceva~\cite{Kadanoff_Ceva_1971} is to introduce a ``seam'' of antiferromagnetic exchange couplings in an otherwise ferromagnetic Ising model for the ``original'' Ising variables~\cite{Kadanoff_Ceva_1971}.  This seam creates two ``frustrated'' plaquettes in the original Ising model, with the product of the signs of the exchange couplings being negative on these two plaquettes (this sign is positive on all other plaquettes)~\cite{Kadanoff_Ceva_1971}. The actual shape of this seam is not meaningful, since the only thing that matters for the physics is that it connects two frustrated plaquettes at certain locations~\cite{Kadanoff_Ceva_1971}. 

In terms of the domain structure of configurations of the ``original'' Ising variables, this has the following effect: In addition to the usual domain walls which form closed loops that run through ``frustrated'' bonds (with higher-than-minimum bond energy) and separate two oppositely aligned domains of spins, every Ising configuration now has an open string of frustrated bonds that connects the two frustrated plaquettes~\cite{Kadanoff_Ceva_1971}. The Kadanoff-Ceva construction~\cite{Kadanoff_Ceva_1971} associates the dual Ising variables $\tau$ with these two frustrated plaquettes and defines the correlation function of the dual Ising variables via the ratio of the partition function with and without this seam of antiferromagnetic bonds. For our case, since the ``original'' Ising variables $\zeta$ live on dual lattice sites, the frustrated ``plaquettes'' are in fact associated with sites of the lattice that hosts the dimer-loop model. 

In the nonbipartite dimer-loop models, the head and the tail of the worm constructed in the half-vortex worm update are thus completely characterized in terms of insertions of the Kadanoff-Ceva dual Ising field $\tau$. In the bipartite case, one needs an additional ingredient to analyze the head-to-tail correlator $C^{(e)}(\vec{r})$: The head and the tail also host (in addition to insertions of the Kadanoff-Ceva disorder operator $\tau$) a pair of vortices of vorticity $\pm 1/2$ in the height field $h(\vec{r})$. We view these as being created by insertions of half-vortex creation operators $v_{\pm 1/2}$ of the height theory.

\section{Computational study}
\label{sec:FreshComputations}

In order to carefully test the various predictions of the scaling theory we present in the next section, 
we have revisited the numerical study of the dimer-loop models of Ref.~\cite{Kundu_Damle_PRX_2025} and Ref.~\cite{Pandey_Kundu_Damle_NonBipartiteDimerLooparXiv2026}. Specifically, we have performed Monte Carlo simulations of these models on the square, honeycomb, triangular, and kagome lattices with periodic boundary conditions.
For the square lattice dimer-loop model, we studied lattices with linear size $L = 128, 256, 512,$ and $1024$. 
For the honeycomb, triangular, and kagome lattice dimer-loop models, linear dimensions were chosen to be multiples of six: $L = 90, 180, 360,$ and $720$ for the honeycomb lattice dimer-loop model; $L = 360, 576, 720,$ and $1440$ for the triangular lattice dimer-loop model; and $L = 96, 192, 384,$ and $768$ for the kagome lattice dimer-loop model. In all these cases, we have implemented the algorithm that has been documented in earlier
 work~\cite{Kundu_Damle_PRX_2025,Pandey_Kundu_Damle_NonBipartiteDimerLooparXiv2026}, and followed their conventions for the unit cells and other aspects of the lattice geometry. 

 Our principal motivation for revisiting the numerics is of course to construct the microscopic Ising
  field $\zeta$ defined in Sec.~\ref{sec:IsingVariables}. In the bipartite cases, we have also obtained independent measurements of the $w$-dependent stiffness constant $g(w)$ for a grid of values of $w$ that spans both phases and includes the best estimates of the critical points from Ref.~\cite{Kundu_Damle_PRX_2025}. These estimates are obtained by fitting the measured flux histograms to the Gaussian distribution that follows from the effective action Eq.~\ref{eq:Seff}, following the conventions and procedure of Ref.~\cite{Kundu_Damle_PRX_2025}. We have also revisited the elementary defect correlator at criticality on both the bipartite as well as nonbipartite cases. Finally, we have studied the nature of the correlations between empty links in the honeycomb lattice dimer-loop model. These datasets will turn out to be the key ingredient of various tests of the scaling theory we present in the next section.

\section{Scaling Theory}
\label{sec:ScalingTheory}

Our scaling theory relies on identifying the Fourier modes of the microscopic Ising variable $\zeta(\vec{R})$ that contribute to the large-distance properties of various correlation functions of these two-dimensional dimer-loop models in both phases and in the vicinity of the critical point. To this end, we note that the large-$w$ phase is dominated by dimers, and hence the Ising variable $\zeta$ is expected to develop ferromagnetic ordering in this phase; indeed, in terms of the Ising variables, the $w \rightarrow \infty$ limit is a perfect ferromagnet with saturated magnetization. 
Since $\tau$ is the Ising field dual to $\zeta$, this also implies that $\tau$ must have exponentially-decaying short-ranged correlations in this dimer-rich large-$w$ phase. On the other hand, in the small-$w$ phase in which $\zeta$ is short-range correlated, $\tau$ is predicted to have long-range ferromagnetic order. This will play a role in our analysis of defect correlators in Sec.~\ref{subsec:DefectCorr} below.

These arguments make it clear that one of the ingredients of our scaling theory should be $\sigma(\vec{r})$, the coarse-grained local magnetization density of the Ising variable $\zeta$ in a small neighbourhood of $\vec{r}$. For this and other coarse-grained fields of the scaling theory, the distinction between direct and dual lattice coordinates is of course irrelevant, so we use $\vec{r}$ as the argument for all such coarse-grained fields.
In the nonbipartite case, there is no reason to expect that $\zeta(\vec{R})$ has any other Fourier modes that contribute to long-distance correlations. 

The bipartite case is different: In this case, the microscopic Ising variable $\zeta(\vec{R})$ is expected to have other Fourier modes that play an important role in the large-distance behavior of various correlation functions. On the square lattice, these correspond to a signal at the ``columnar'' wavevectors $(\pi,0)$ and $(0,\pi)$, while in the honeycomb lattice case, the corresponding Fourier modes are associated with three-sublattice order and are at $\pm (2\pi/3, 2\pi/3)$ in the Brillouin zone. The presence of these additional modes in the bipartite cases follows directly from our definition of $\zeta$ in terms of the microscopic dimer-loop variables: Since the correlation function of dimer-loop variables features oscillatory power-law behavior at these wavevectors in the large-$w$ phase and at criticality~\cite{Kundu_Damle_PRX_2025}, the $\zeta$ field must also have similar power-law correlations. Indeed, as we argue in Sec.~\ref{subsec:ColumnarCorr}, the $\zeta$ field has such oscillatory power-law correlations in {\em both} phases.

To include these modes of $\zeta$ in our description, we introduce a coarse-grained complex-valued field $\psi_{I}(\vec{r})$ that encodes the strength of the corresponding oscillatory behavior of the Ising variables $\zeta$ in the neighbourhood of $\vec{r}$. In the square lattice case, $\psi_{I}$ has a real part that encodes the strength of oscillatory behavior at wavevector $(\pi,0)$, while the imaginary part encodes the strength of the oscillations at wavevector $(0,\pi)$ . In the honeycomb lattice case, the field $\psi_{I}$ encodes the strength of the oscillatory signal orresponding to the three-sublattice wavevector $(2\pi/3, 2\pi/3)$.  
We will argue in Sec.~\ref{subsec:ColumnarCorr} that the dominant long-wavelength correlations of the coarse-grained field $\psi_{I}(\vec{r})$ are correctly encoded by the vertex operator $\exp(2\pi i h(\vec{r}))$ in both the large-$w$ and the small-$w$ phase of these two-dimensional dimer-loop models; that this is a valid description in the small-$w$ phase relies on the fact that $\psi_{I}$, being related to the strength of a Fourier mode of $\zeta$, is only defined in flux sectors with integer flux vectors.

Having introduced the scaling fields $\sigma$ and $\psi_{I}$, we are now in a position to derive the consequences of this scaling theory and test them against existing numerical results as well as the results of additional numerical studies (summarized in Sec.~\ref{sec:FreshComputations}). Before we proceed along these lines, we highlight one shortcoming of our scaling approach: Since our definition of the microscopic Ising variables $\zeta$ does not distinguish between empty links and links occupied by dimers, it will become increasingly difficult to numerically test for the long-wavelenth correlations of the scaling field $\psi_{I}(\vec{r})$ as one approaches the $w \rightarrow \infty$ limit, in which the microscopic Ising variables $\zeta$ develop perfect ferromagnetic order. 
In practice, this is not an important drawback, since our focus is the critical point and the phases in the immediate vicinity of the critical point. 

\subsection{Ising susceptibility and Binder ratio}
\label{subsec:ChiBinder}

First, and most direct, is the prediction that the Ising spins $\zeta(\vec{R})$ constructed in this way from each dimer-loop configuration will show behavior near $w_c$ characteristic of a ferromagnetic critical point, {\em i.e.}, the correlation length corresponding to the connected correlation function of the coarse-grained field $\sigma(\vec{r})$ will diverge as $|\delta w|^{-\nu}$, where $\nu = 1.0$ is the Ising correlation exponent and $\delta w \equiv w-w_c$. At criticality, $\sigma(\vec{r})$ will develop power-law correlations, with power-law exponent $\eta_{\rm Ising} = 1/4$.

To test this in our numerical simulations, we keep track of
\begin{equation}
M \equiv \sum_{\vec{R}} \zeta(\vec{R})
\label{eq:DefnM}
\end{equation} 
for each configuration that belongs to one of the allowed flux or winding sectors in our simulations and define the corresponding magnetization density as $m= M/L^2$. Using this, we compute the uniform suscepbitility 
\begin{equation}
\chi_{m} = \langle M^2 \rangle/L^2 
\label{eq:DefnChi}
\end{equation}
as well the corresponding Binder ratio 
\begin{equation}
B_m = \langle m^4 \rangle/\langle m^2\rangle^2 \; .
\label{eq:DefnBm}
\end{equation}
From the preceeding analysis, our prediction is that these observables show scaling behavior characteristic of the Ising universality class, {\em i.e.},  with the Ising exponents $\nu = 1.0$ and $\eta_{\rm Ising} = 1/4$.

\begin{figure}
\centering
\begin{tabular}{c}
\includegraphics[width=0.7\linewidth]{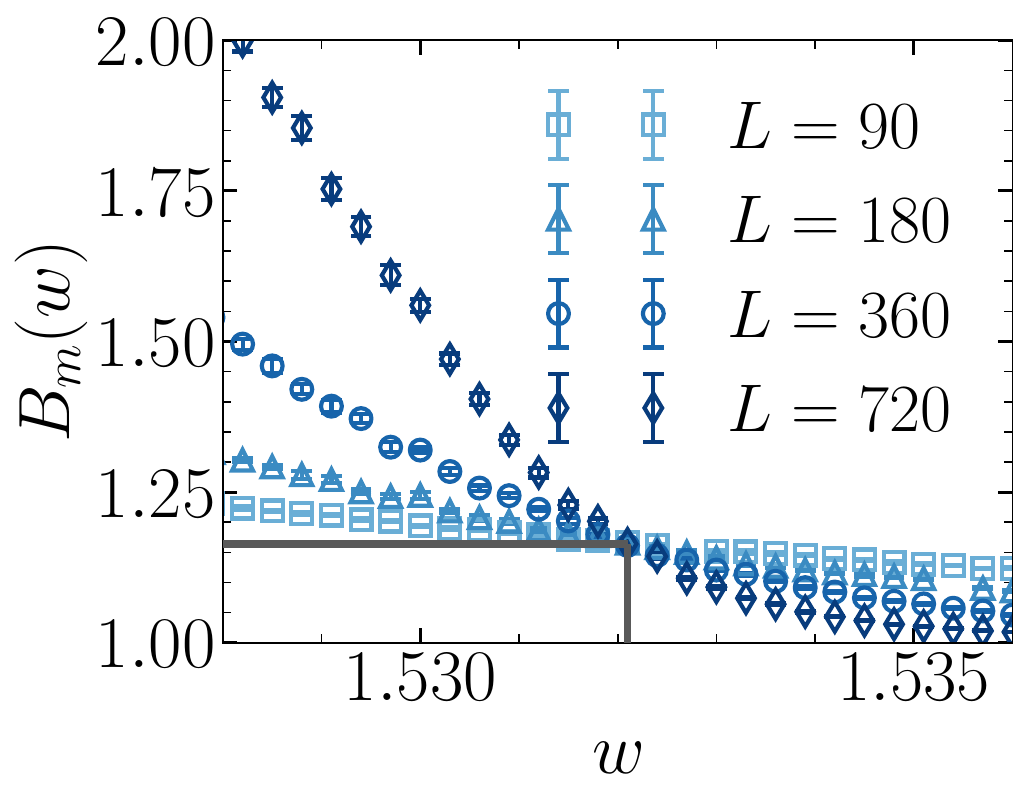} \\
(a) \\[0.3cm]
\includegraphics[width=0.7\linewidth]{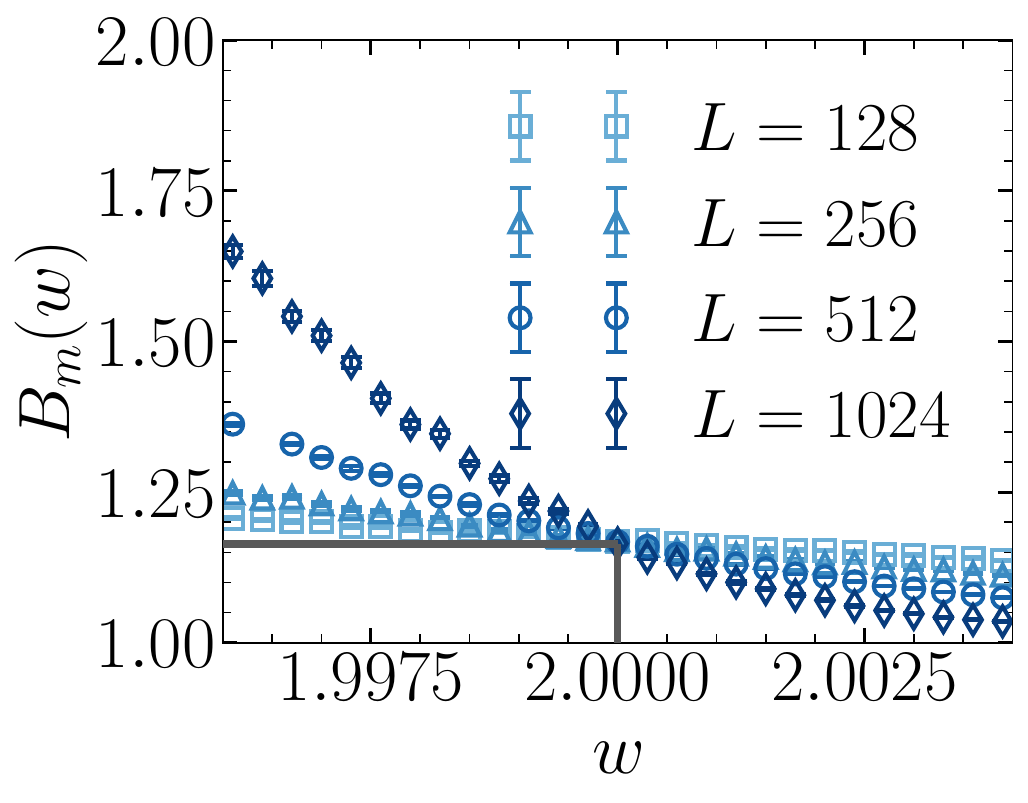} \\
(b)
\end{tabular}
	\caption{Binder ratio $B_m$ for the dimer-loop model on (a) the honeycomb and (b) square lattices, {\em i.e.}, with Ising variables $\zeta$ defined on the triangular and square lattices.
	For all cases, $B_m(w)$ exhibits a well-defined crossing at critical points $w_c \approx 1.5321(3)$ and  $w_c \approx 2.0000(3)$ respectively in these two cases, consistent with the locations of the critical points estimated in Ref.~\cite{Kundu_Damle_PRX_2025} (marked in figures by the vertical line). At criticality, $B_m^{\rm crit} \approx 1.164$, consistent with the known Ising value of this universal ratio (marked in figures by the horizontal line).}
		\label{fig:BinderCrossingBipartite}
\end{figure}

\begin{figure}
\centering
\begin{tabular}{c}
\includegraphics[width=0.7\linewidth]{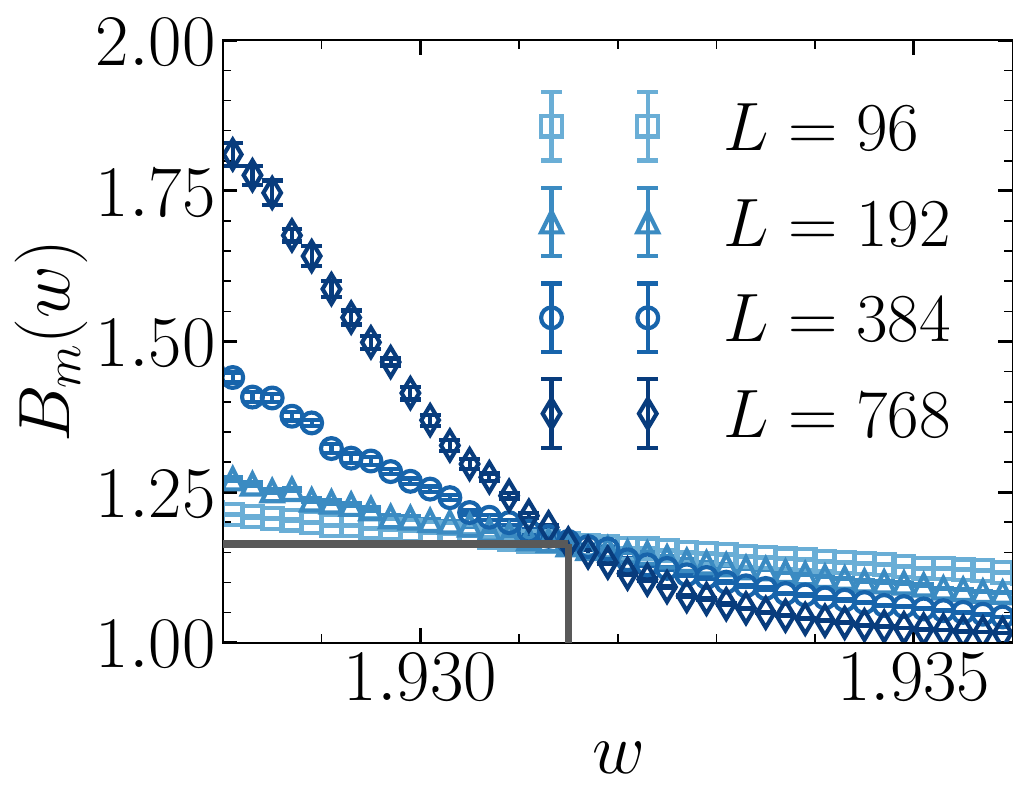} \\
(a) \\[0.3cm]
\includegraphics[width=0.7\linewidth]{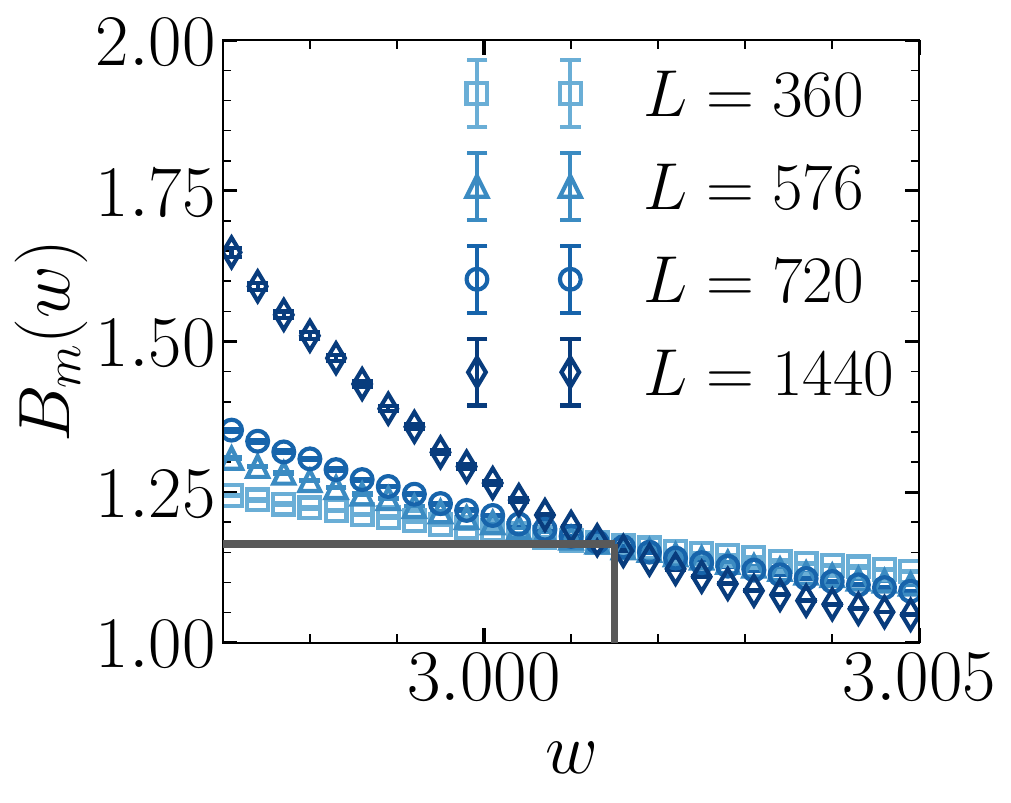} \\
(b)
\end{tabular}
	\caption{Binder ratio $B_m$ for the dimer-loop model on (a) the kagome and (b) triangular lattices, {\em i.e.}, with Ising spins $\zeta$ defined on the dice and honeycomb lattices. $B_m(w)$ exhibits a well-defined crossing at critical points $w_c \approx 1.9315(2)$ and $w_c \approx 3.0015(3)$ respectively in these two cases, consistent with the locations of the critical points estimated in Ref.~\cite{Pandey_Kundu_Damle_NonBipartiteDimerLooparXiv2026} (marked in figures by the vertical line). At criticality, $B_m^{\rm crit} \approx 1.164$, consistent with the known Ising value of this universal ratio (marked in figures by the horizontal line). }
		\label{fig:BinderCrossingNonBip}
\end{figure}

\begin{figure}
\centering
\begin{tabular}{c}
\includegraphics[width=0.7\linewidth]{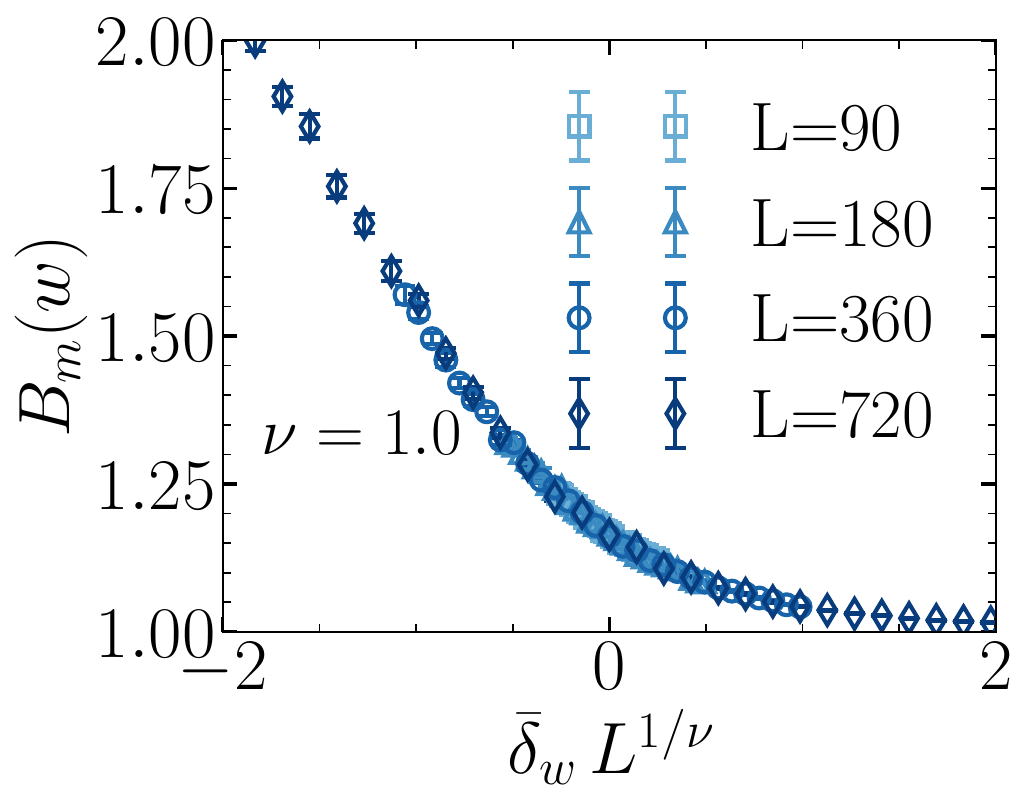} \\
(a) \\[0.3cm]
\includegraphics[width=0.7\linewidth]{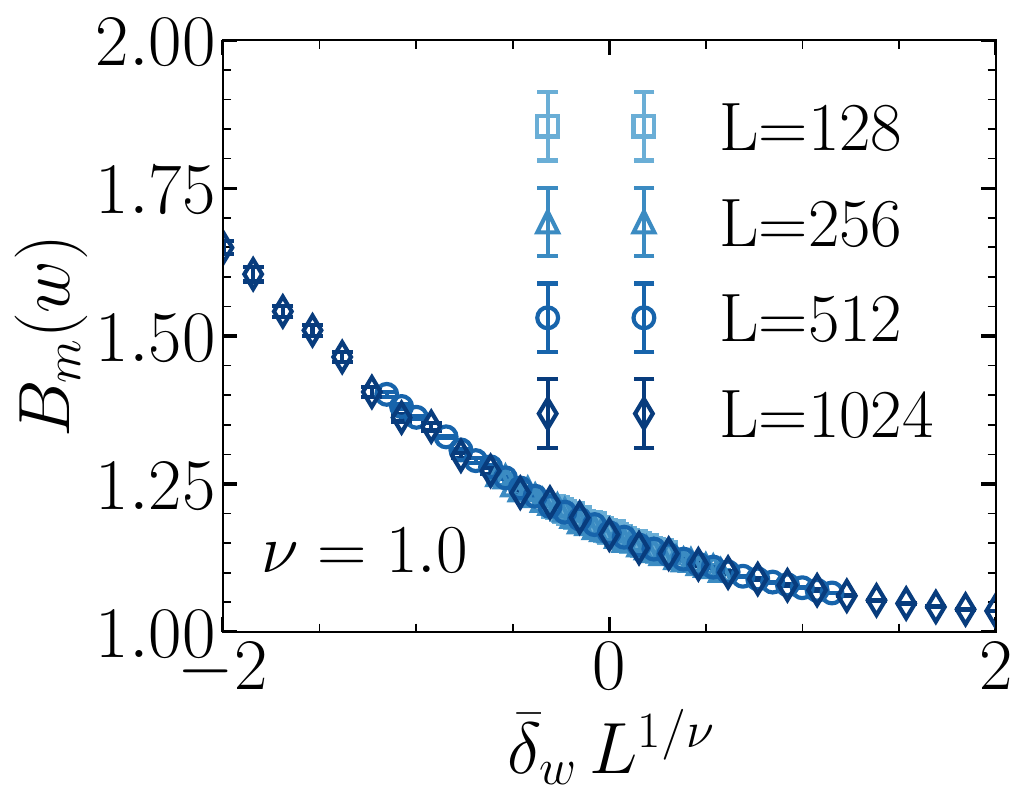} \\
(b)
\end{tabular}
	\caption{The $w$ and $L$ dependence of the Binder ratio $B_m$ in the vicinity of $w_c$ for the dimer-loop model on (a) the honeycomb and (b) square lattices, {\em i.e.}, with Ising variables $\zeta$ defined on the triangular and square lattices, collapses onto a finite-size scaling form ${B}_m(w,L) = F_{{B}}\!\left(\bar{\delta}_w\,L^{1/\nu}\right)$, where $\bar{\delta}_w=(w-w_c)/w_c$ and $\nu = \nu_{\rm Ising} = 1$. Values of $w_c$ are the same as in Fig.~\ref{fig:BinderCrossingBipartite}}
		\label{fig:BinderCollapseBipartite}
\end{figure}

\begin{figure}
\centering
\begin{tabular}{c}
\includegraphics[width=0.7\linewidth]{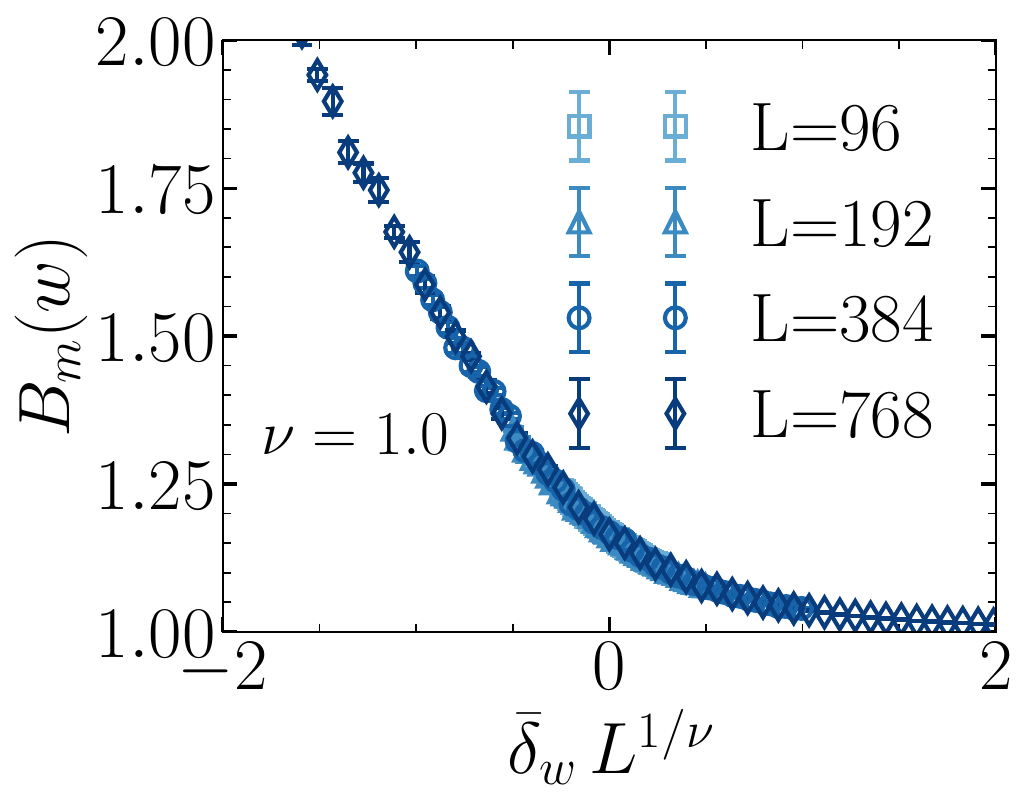} \\
(a) \\[0.3cm]
\includegraphics[width=0.7\linewidth]{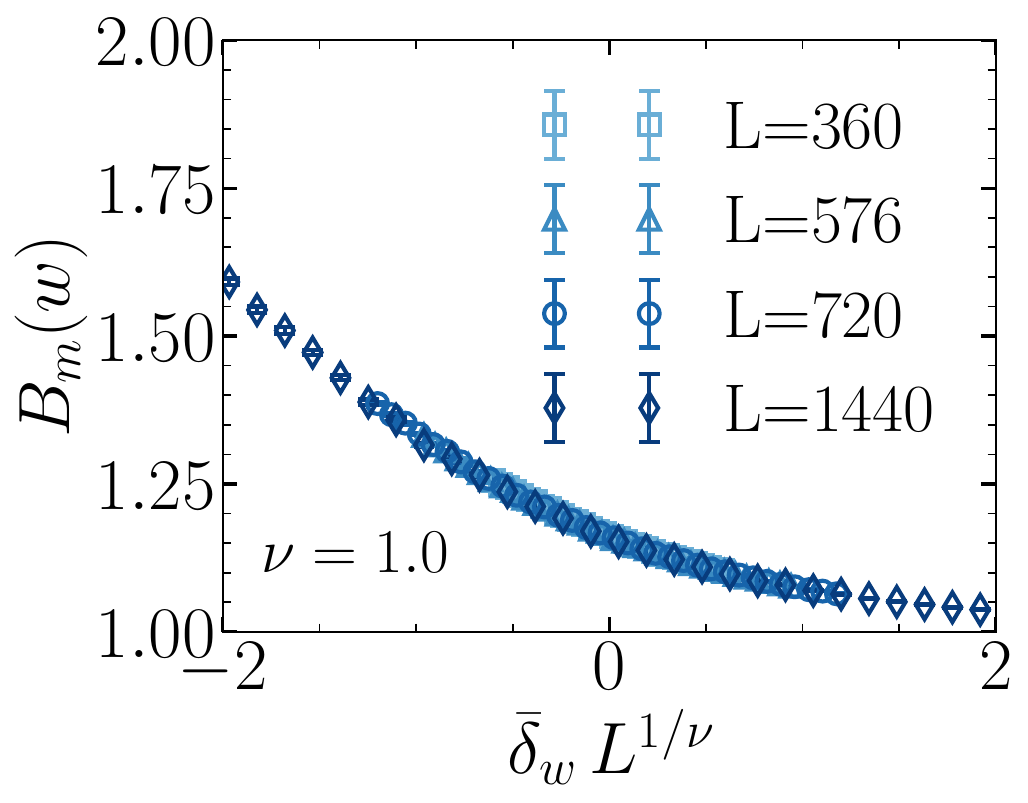} \\
(b)
\end{tabular}
	\caption{The $w$ and $L$ dependence of the Binder ratio $B_m$ in the vicinity of $w_c$ for the dimer-loop model on (a) the kagome and (b) triangular lattices, {\em i.e.}, with Ising spins $\zeta$ defined on the dice and honeycomb lattices, collapses onto a finite-size scaling form  ${B}_m(w,L) = F_{{B}}\!\left(\bar{\delta}_w\,L^{1/\nu}\right)$, where $\bar{\delta}_w=(w-w_c)/w_c$ and $\nu = \nu_{\rm Ising} = 1$. Values of $w_c$ are the same as in Fig.~\ref{fig:BinderCrossingNonBip}}
		\label{fig:BinderCollapseNonBip}
\end{figure}

 As shown in Figs.~\ref{fig:BinderCrossingBipartite} and \ref{fig:BinderCrossingNonBip}, $B_m(w)$ computed for different system sizes $L$ does indeed display a sharp crossing at  values of $w$ consistent, within error bars, with the respective locations of the critical points previously reported in Refs.~\cite{Kundu_Damle_PRX_2025,Pandey_Kundu_Damle_NonBipartiteDimerLooparXiv2026}. In addition, in the vicinity of these critical points, we find that the Binder ratio displays the expected finite-size scaling behavior
\begin{equation}
	{B}_m(w,L) = F_{{B}}\!\left(\bar{\delta}_w\,L^{1/\nu}\right),
\end{equation}
with $\bar{\delta}_w = (w-w_c)/w_c$ and $\nu = 1.0$. This is shown in Fig.~\ref{fig:BinderCollapseBipartite} and Fig.~\ref{fig:BinderCollapseNonBip}.

\begin{figure}
\centering
\begin{tabular}{c}
\includegraphics[width=0.7\linewidth]{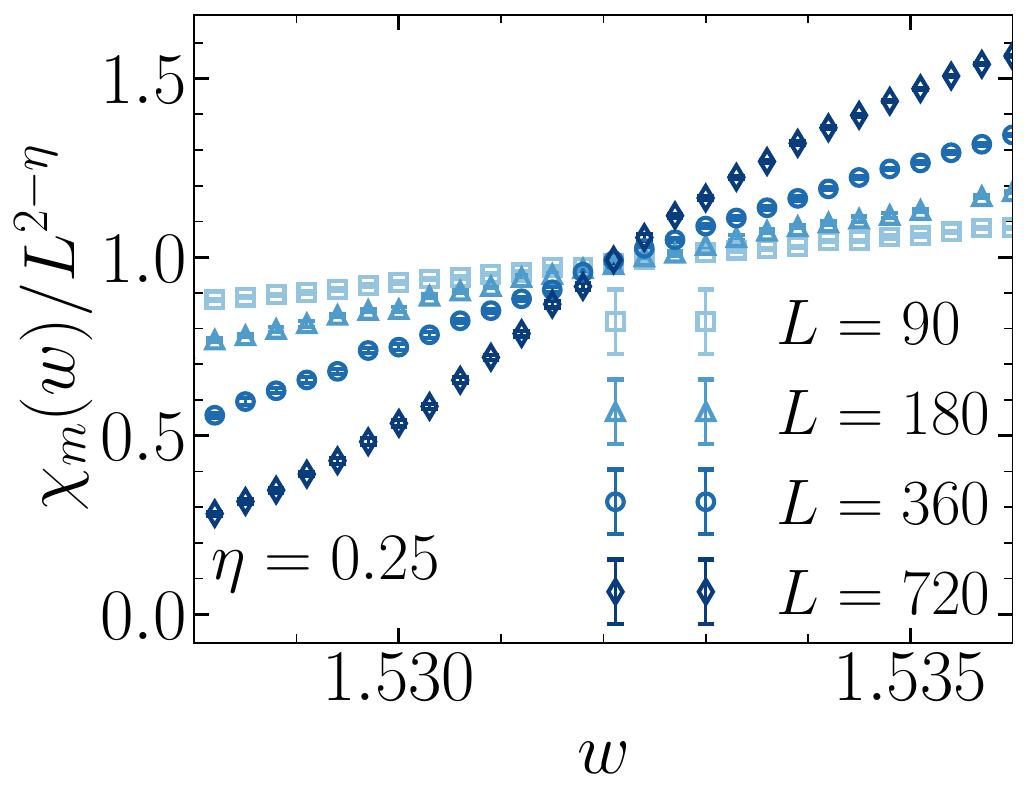} \\
(a) \\[0.3cm]
\includegraphics[width=0.7\linewidth]{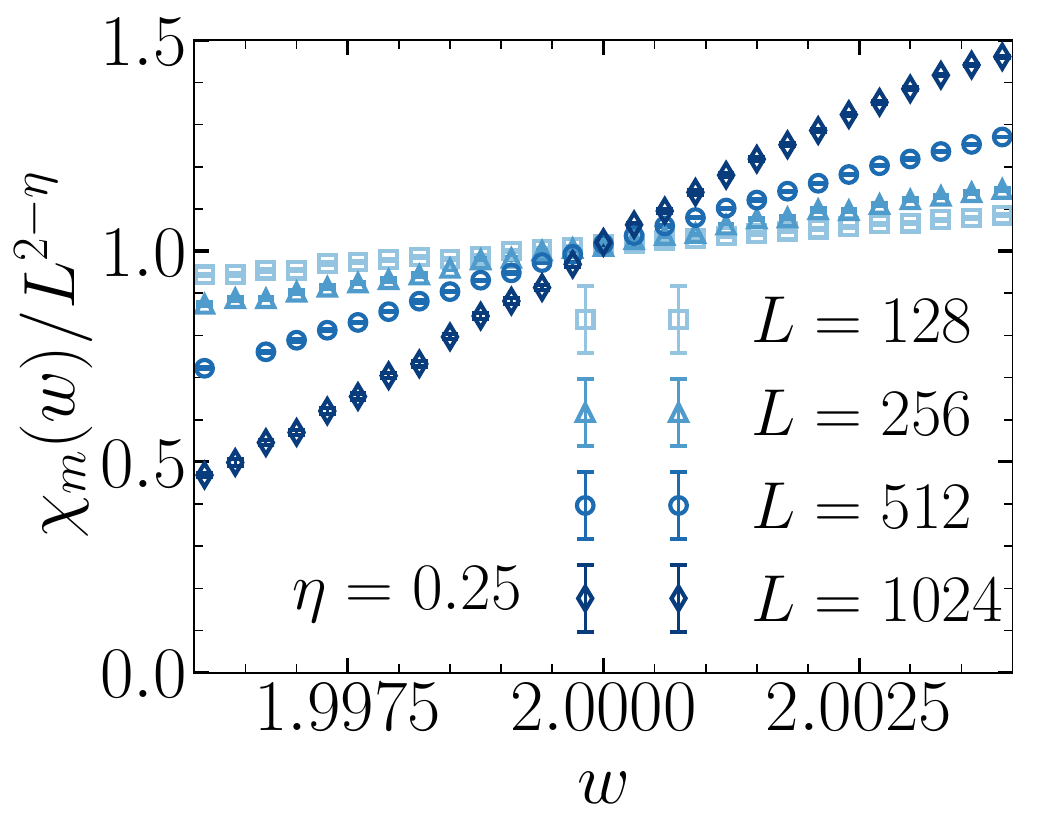} \\
(b)
\end{tabular}
	\caption{The uniform Ising susceptibility $\chi_m$ rescaled by $L^{2-\eta_{\rm Ising}}$ for the dimer-loop model on (a) the honeycomb and (b) square lattices, {\em i.e.}, with Ising variables $\zeta$ defined on the triangular and square lattices, displays a sharp crossing as a function of $w$; the location of the crossing point is consistent with the value of $w_c$ at which the Binder ratio $B_m$ crosses in Fig.~\ref{fig:BinderCrossingBipartite}}
		\label{fig:ChiCrossingBipartite}
\end{figure}

\begin{figure}
\centering
\begin{tabular}{c}
\includegraphics[width=0.7\linewidth]{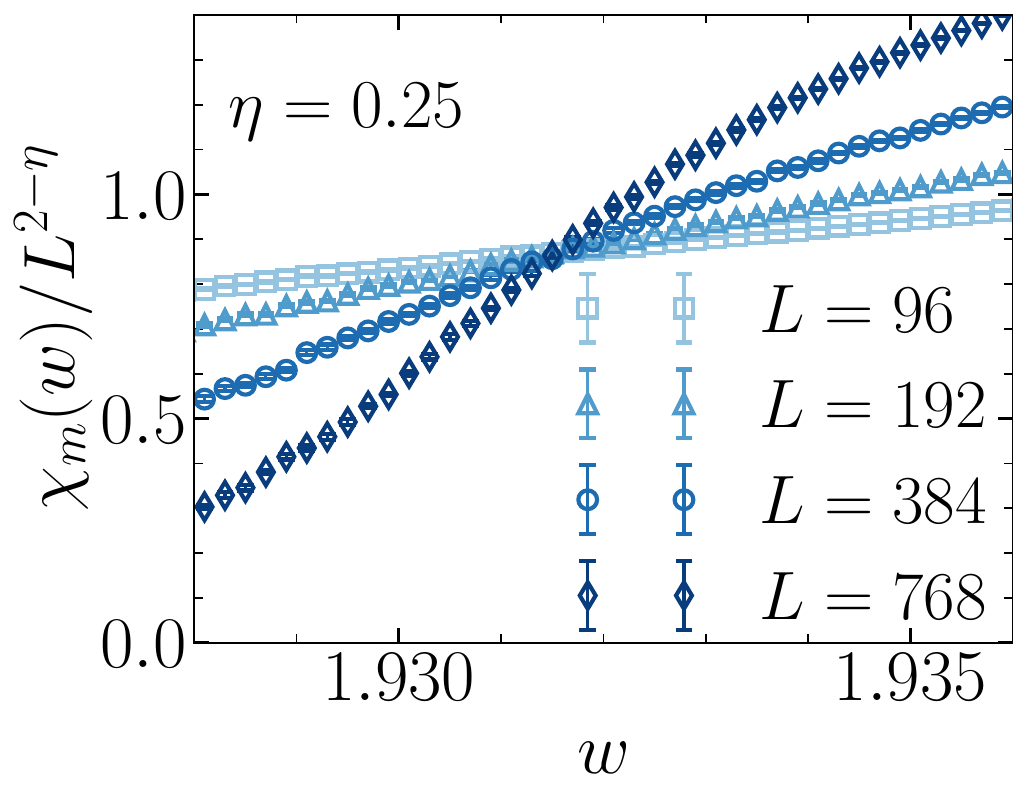} \\
(a) \\[0.3cm]
\includegraphics[width=0.7\linewidth]{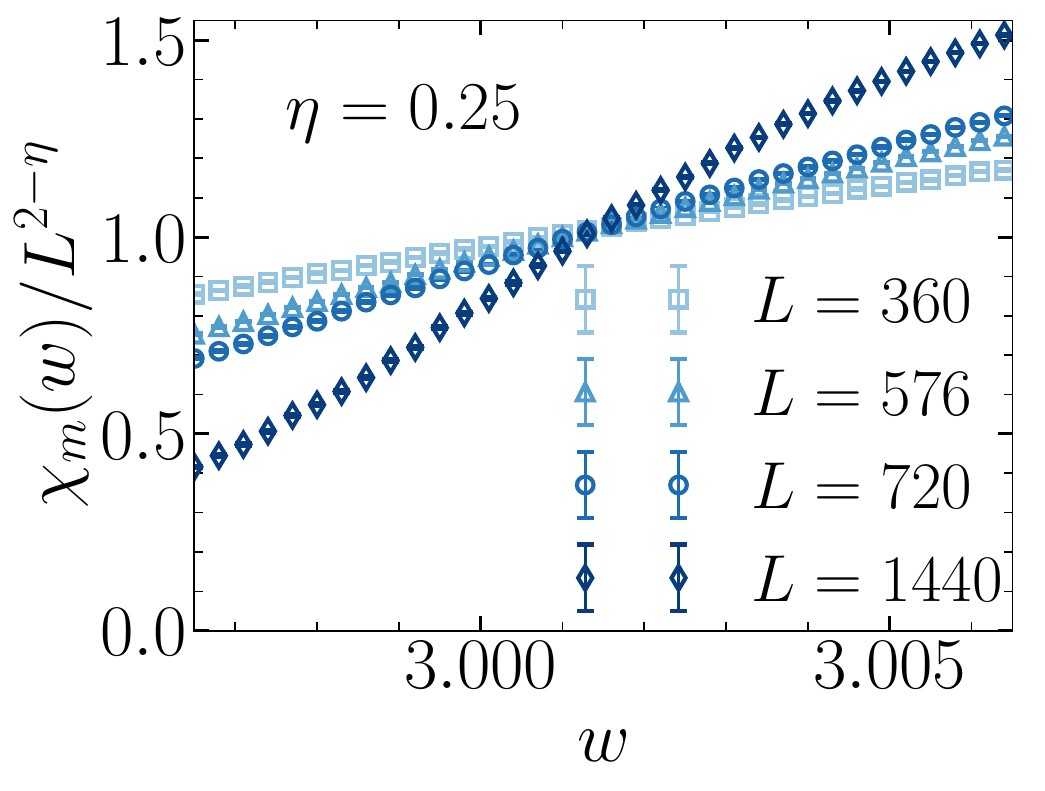} \\
(b)
\end{tabular}
	\caption{The uniform Ising susceptibility $\chi_m$ rescaled by $L^{2-\eta_{\rm Ising}}$ for the dimer-loop model on (a) the kagome and (b) triangular lattices, {\em i.e.}, with Ising spins $\zeta$ defined on the dice and honeycomb lattices, displays a sharp crossing as a function of $w$; the location of the crossing point is consistent with the value of $w_c$ at which the Binder ratio $B_m$ crosses in Fig.~\ref{fig:BinderCrossingNonBip}}
		\label{fig:ChiCrossingNonBip}
\end{figure}

\begin{figure}
\centering
\begin{tabular}{c}
\includegraphics[width=0.7\linewidth]{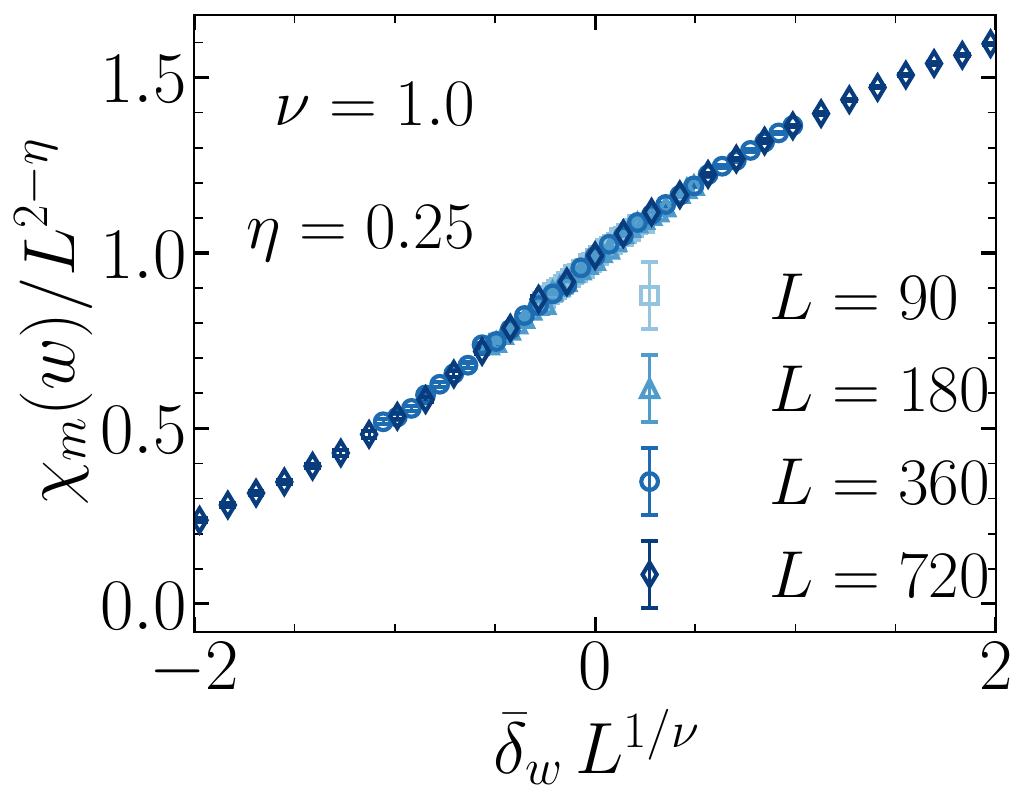} \\
(a) \\[0.3cm]
\includegraphics[width=0.7\linewidth]{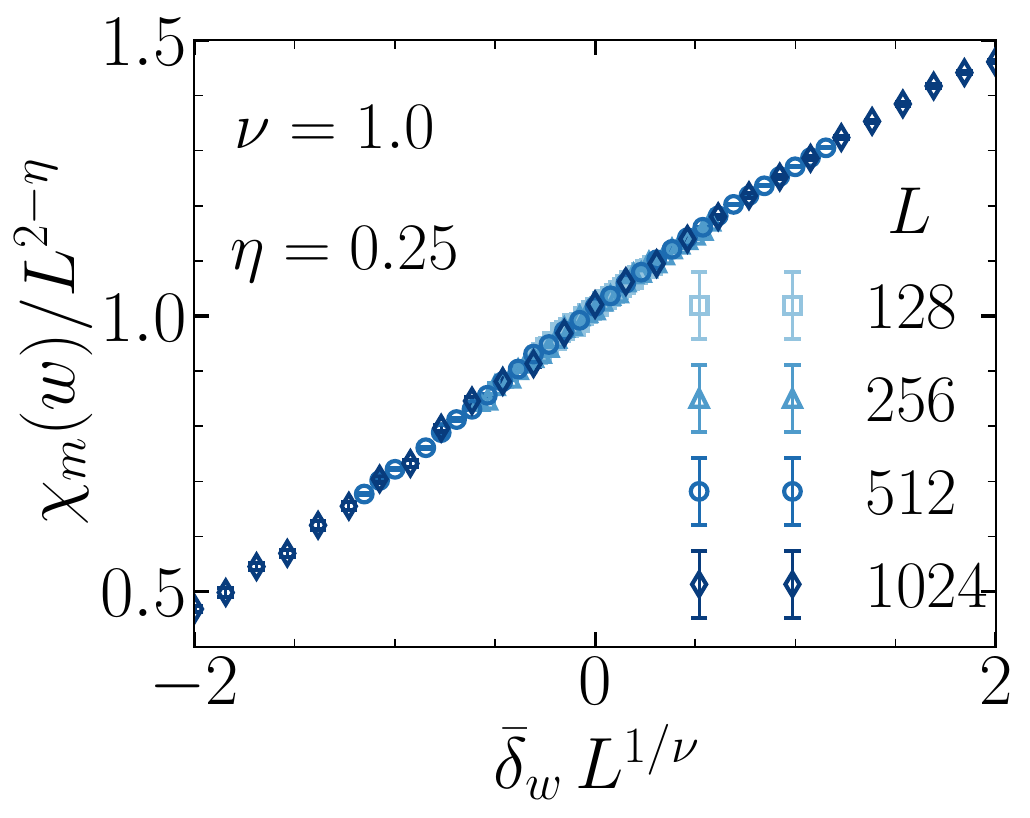} \\
(b)
\end{tabular}
	\caption{The $w$ and $L$ dependence of the uniform Ising susceptibility $\chi_m$ in the vicinity of $w_c$ for the dimer-loop model on (a) the honeycomb and (b) square lattices, {\em i.e.}, with Ising variables $\zeta$ defined on the triangular and square lattices, collapses onto a finite-size scaling form $\chi_m(w,L)=L^{2-\eta}F_{\chi}\!\left(\bar{\delta}_w L^{1/\nu}\right)$, where $\bar{\delta}_w=(w-w_c)/w_c$, $\eta = 0.25$ and $\nu = \nu_{\rm Ising} = 1$. Values of $w_c$ are the same as in Fig.~\ref{fig:BinderCrossingBipartite}}
		\label{fig:ChiCollapseBipartite}
\end{figure}

\begin{figure}
\centering
\begin{tabular}{c}
\includegraphics[width=0.7\linewidth]{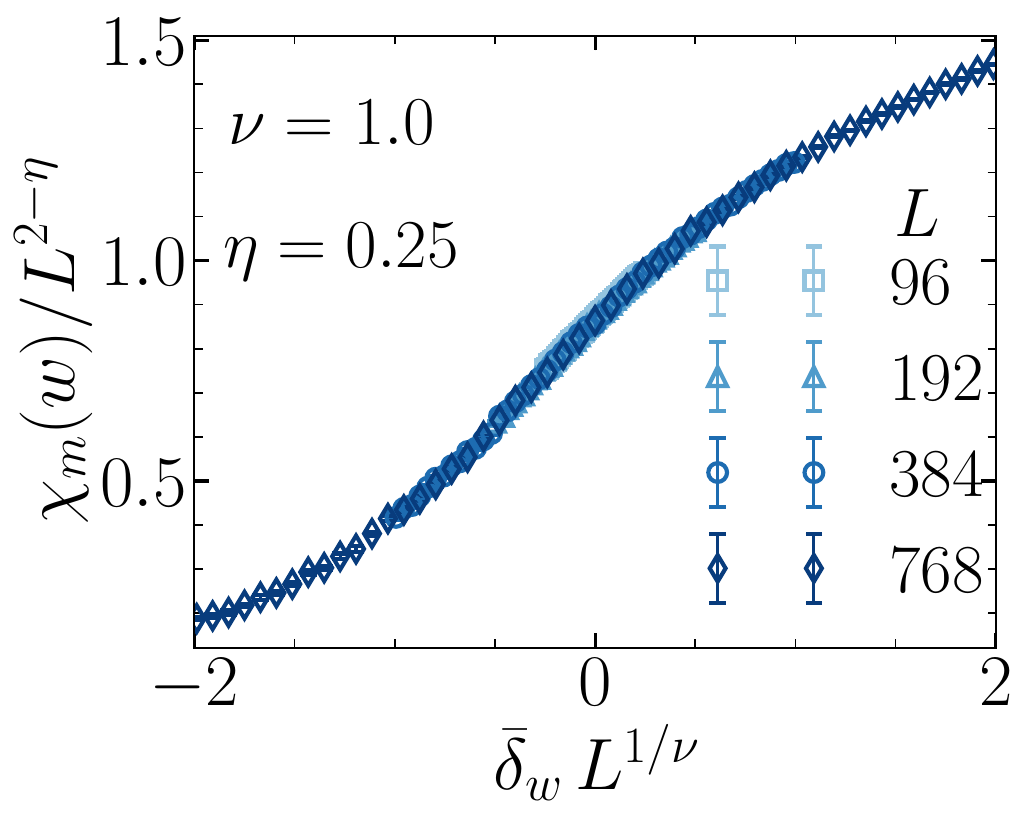} \\
(a) \\[0.3cm]
\includegraphics[width=0.7\linewidth]{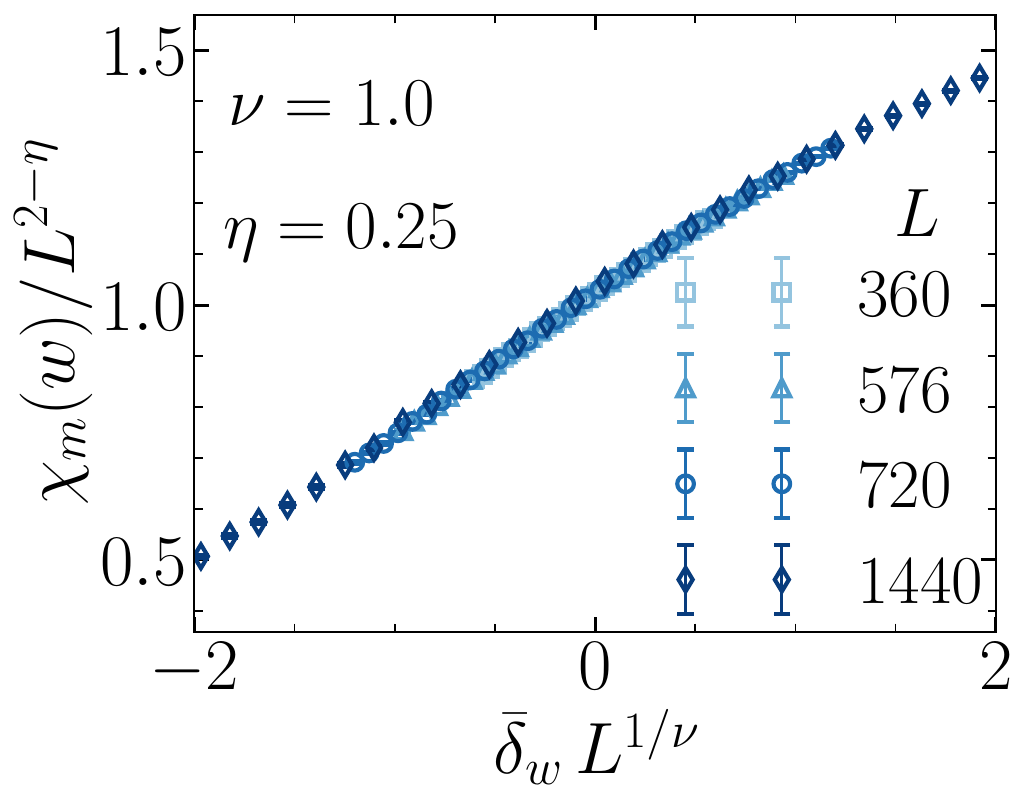} \\
(b)
\end{tabular}
	\caption{The $w$ and $L$ dependence of the uniform Ising susceptibility $\chi_m$ in the vicinity of $w_c$ for the dimer-loop model on (a) the kagome and (b) triangular lattices, {\em i.e.}, with Ising spins $\zeta$ defined on the dice and honeycomb lattices, collapses onto a finite-size scaling form $\chi_m(w,L)=L^{2-\eta}F_{\chi}\!\left(\bar{\delta}_w L^{1/\nu}\right)$, where $\bar{\delta}_w=(w-w_c)/w_c$, $\eta=\eta_{\rm Ising} = 0.25$ and $\nu = \nu_{\rm Ising} = 1$. Values of $w_c$ are the same as in Fig.~\ref{fig:BinderCrossingNonBip}}
		\label{fig:ChiCollapseNonBip}
\end{figure}

In Figs.~\ref{fig:ChiCrossingBipartite} and \ref{fig:ChiCrossingNonBip} we display the scaled susceptibility $\chi_m(w)/L^{2-\eta}$ for different system sizes $L$ on all four lattices. When the anomalous dimension $\eta$ is chosen equal to the Ising value, $\eta=\eta_{\rm Ising} = 1/4$, we see that the curves for different system sizes all exhibit a sharp crossing at a value of $w$ consistent, within errors, with the earlier estimates of the critical point in each of the four cases studied. In addition, the susceptibility displays the expected finite-size scaling form
\begin{equation}
	\chi_m(w,L) = L^{(2-\eta)}\,F_{\chi}\!\left(\bar{\delta}_w\,L^{1/\nu}\right)
\end{equation}
in the vicinity of the critical coupling $w_c$, with $\nu = 1.0$ and $\eta = \eta_{\rm Ising} = 0.25$. This is shown in
Fig.~\ref{fig:ChiCollapseBipartite} and Fig.~\ref{fig:ChiCollapseNonBip}.

\subsection{Domain wall geometry}
\label{subsec:DomainWallGeom}
Another prediction of our scaling theory is that the statistical properties of nontrivial ($s>2$) loops, particularly the statistics of large loops, must coincide with the large-scale geometry of Ising domain walls, both in the $w<w_c$ long-loop phase, and at the critical point. 
Fortunately, as was pointed out to us by Jaubert, the random geometry of domain walls in the two-dimensional Ising paramagnet and at the two-dimensional Ising transition is well-understood via a mapping to stochastic Loewner evolution (SLE)~\cite{Cardy_SLE,Fogedby_review}. Therefore, we can subject this prediction to rather precise tests without having to undertake separate numerical simulations of the conventional two-dimensional Ising model on any lattice.

For starters, assuming that large-scale properties of domain walls in the Ising paramagnet are controlled by the infinite-temperature fixed point, and assuming details of the lattice geometry do not matter for such properties, one can use the infinite-temperature triangular lattice Ising model, in which each Ising spin is individually up or down with probability $p_{\infty} = 1/2$, to map these large-scale properites of paramagnetic domain walls to the corresponding properties of critical percolation clusters in the  site percolation problem on the triangular lattice. This mapping, which identifies up spins with surviving sites and down spins with deleted sites, works because the percolation threshold for site percolation on the triangular lattice is $p_c = p_{\infty} = 1/2$. 
Furthermore, the aforementioned SLE methods~\cite{Cardy_SLE,Fogedby_review} predict that these properties of critical percolation clusters coincide with the properties of large loops in the fully-packed loop representation of the six-vertex model. 

Since our scaling theory maps the $w<w_c$ long-loop phase to the paramagnetic phase of the Ising spins $\zeta$, this SLE-based argument predicts that the loop size distribution $P_{l}^{<}(s)$ in this $w<w_c$ long-loop phase must have the same scaling behavior as the corresponding distribution in the six-vertex model. And indeed, this is exactly what Ref.~\cite{Kundu_Damle_PRX_2025} and Ref.~\cite{Pandey_Kundu_Damle_NonBipartiteDimerLooparXiv2026} found, both in the bipartite and in the nonbipartite cases. Thus, this prediction of our scaling theory checks out perfectly.

Next, we note that the SLE prediction~\cite{Cardy_SLE,Fogedby_review} for the {\em critical} Ising model is that the perimeter of the largest domain wall in a finite-size sample of linear dimension $L$ grows as $L^{\theta_c^{\rm Ising}}$ at the Ising critical point, where
$\theta_c^{\rm Ising} = 11/8$. 
Thus, another immediate consequence of our scaling theory is that the critical loop size distribution is expected to have a finite-size cut off at a maximum loop size scale $s_{\rm max}(L)$ that obeys the scaling
\begin{eqnarray}
s_{\rm max}(L) &\sim & L^{\theta_c^{{\rm Ising}}} \; , \nonumber \\
\theta_c^{{\rm Ising}} & = & 11/8 \; .
\label{eq:SmaxScaling}
\end{eqnarray}

In Ref.~\cite{Kundu_Damle_PRX_2025} and Ref.~\cite{Pandey_Kundu_Damle_NonBipartiteDimerLooparXiv2026}, the loop size distribution at $w_c$ in both the bipartite and the nonbipartite cases was found to fit well to a scaling form
\begin{eqnarray}
P^{\rm crit}_{l}(s, L) = \frac{c_1}{L^{\tau_c \theta_c}}f\left(\frac{c_2 s}{L^{\theta_c}}\right) \; ,
\label{eq:LoopSizeDistCrit}
\end{eqnarray}
for $s \gg 1$ (here, $c_1$ and $c_2$ are lattice-dependent non-universal scale factors). The best fit value of $\theta_c$ was estimated to be $\theta_c \approx 1.375(10)$, and $\tau_c$ was found to obey the scaling relation $\tau_c = 1+ 2/\theta_c$ within statistical errors~\cite{Kundu_Damle_PRX_2025,Pandey_Kundu_Damle_NonBipartiteDimerLooparXiv2026}. 
Further, it was argued that the scaling relation found to be obeyed by $\tau_c$ is equivalent to the statement that there are only ${\mathcal O}(1)$ loops whose size scales as $L^{\theta_c}$ in a system of linear size $L$~\cite{Kundu_Damle_PRX_2025}. 

Comparing this estimated value of $\theta_c$ in the scaling form Eq.~\ref{eq:LoopSizeDistCrit} with the exponent $\theta_c^{\rm Ising}$ in our scaling prediction Eq.~\ref{eq:SmaxScaling}, we see that the results of Ref.~\cite{Kundu_Damle_PRX_2025} and Ref.~\cite{Pandey_Kundu_Damle_NonBipartiteDimerLooparXiv2026} are indeed consistent with this scaling prediction as well. 
Thus, the Ising theory developed here fully accounts for the loop size statistics both in the long-loop phase and at the critical point of the dimer-loop models under consideration.

\subsection{Large-$r$ behavior of defect correlators}
\label{subsec:DefectCorr}
From our earlier discussion in which we introduced the dual Ising field $\tau$, it is clear that the Kadanoff-Ceva definition~\cite{Kadanoff_Ceva_1971} of the dual Ising variables $\tau$ connects directly with the definition of the elementary defect correlator $C^{(e)}(\vec{r})$ that is measured directly in the Monte Carlo simulations. More precisely, it is clear from this reasoning that the half-vortex worm algorithm constructs worms whose head and tail both have a dual Ising field $\tau$ attached to them. This is true in both the bipartite and the nonbipartite settings.

In the nonbipartite case, this immediately implies that the correlation function $C^{(e)}(\vec{r})$ directly maps on to the correlation function $\langle \tau (0) \tau (\vec{r}) \rangle$ of the Ising theory. This has immediate consequences: First, the correlation function $C^{(e)}(\vec{r})$ is expected to exhibit long-range order in the small-$w$ phase, {\em i.e.}, expected to go to a positive constant in the large-$r$ limit, while it is expected to decay exponentially to zero at large $r$ in the large-$w$ phase. Second, at the critical point, it is expected to decay as a power law:
\begin{eqnarray}
C^{(e)} (\vec{r}) &\sim &  \frac{1}{r^{\eta_{\rm crit}^{(e)}}} \; ,\nonumber \\
\eta_{\rm crit}^{(e)} &=& \eta_{\rm Ising} \; {\rm for} \; w=w_c \; {\rm (nonbipartite } \, {\rm case)} \;.
\label{eq:CewCritNonBip}
\end{eqnarray}

In the bipartite case, we need to also consider the defects introduced by the worm in the Gaussian height action that describes both phases of bipartite dimer-loop models. From the perspective of the height theory, the half-vortex worm update also places a half-vortex of vorticity $\pm 1/2$ at the tail of the worm and its antidefect, a half-vortex of vorticity $\mp 1/2$ at the head of the worm. In other words, there is an insertion of the half-vortex creation operator $v_{1/2}$ at $0$ and its adjoint $v_{-1/2}$ at $\vec{r}$ (or vice versa). This is in addition to the insertions of the disorder operators $\tau(0)$ and $\tau(\vec{r})$. In the bipartite case, $C^{(e)}(\vec{r})$ thus maps on to the correlation function $\langle \tau (0)v_{\pm 1/2}(0) \tau (\vec{r}) v_{\mp 1/2}(\vec{r})\rangle$ in our scaling picture. 

Assuming the correlations of $\tau$ are decoupled from correlations of $v$,  {\em i.e.}, assuming $C^{(e)}(\vec{r})$ factorizes at large $r$ into a product of the two correlators
\begin{equation}
C^{(e)}(\vec{r}) = \langle v_{\pm 1/2}(0) v_{\mp 1/2} (\vec{r})\rangle \langle \tau (0) \tau (\vec{r}) \rangle  \; {\rm (assumption)} \; ,
\label{eq:FactorizationAssumption}
\end{equation}
we obtain some interesting and precise predictions: First, since $\tau$ is short-range correlated in the large-$w$ phase, this implies that $C^{(e)}(\vec{r})$ decays exponentially to zero at large $r$ in the large-$w$ phase. However, in the small-$w$ phase, the long distance behavior of $C^{(e)}(\vec{r})$  is controlled by the corresponding asymptotic behavior of $\langle v_{\pm 1/2}(0) v_{\mp 1/2} (\vec{r})\rangle$ since $\langle \tau (0) \tau (\vec{r}) \rangle$ goes to a positive constant at large $r$.

We now recall~\cite{Kundu_Damle_PRX_2025} that $\langle v_{\pm 1/2}(0) v_{\mp 1/2} (\vec{r})\rangle$ has power-law behavior, with the exponent controlled by the stiffness $g$ of the coarse-grained height field $h(\vec{r})$. This height theory predicts~\cite{Kundu_Damle_PRX_2025} 
\begin{equation}
\langle v_{\pm 1/2}(0) v_{\mp 1/2} (\vec{r})\rangle \sim 1/r^{\eta^{(1/2)}}\; ,
\label{eq:vvCorrBipartite}
\end{equation}
where
\begin{eqnarray} 
\eta^{(1/2)}(g) &=& \frac{c^{{\rm sq}}g(w)}{4} \; ,\nonumber \\
c^{{\rm sq}} &=& 1 \;
\label{eq:constantForSquare}
\end{eqnarray}
on the square lattice, and
\begin{eqnarray}
\eta^{(1/2)}(g) &=& \frac{c^{{\rm ho}}g(w)}{4} \; ,\nonumber \\
c^{{\rm ho}} &=& \sqrt{3}/2 
\label{eq:constantForHoneycomb}
\end{eqnarray}
on the honeycomb lattice. Here, the constants $c^{{\rm sq}} =1$ and $c^{{\rm ho}} = \sqrt{3}/2$ differ from each other because of differences in the standard normalization convention of the height stiffness $g$ on the two lattices~\cite{Kundu_Damle_PRX_2025,Patil_Dasgupta_Damle_2014,Ramola_Damle_Dhar_PRL_2015}.

 This implies that $C^{(e)}(\vec{r})$ has a power-law form at large $r$ in the small-$w$ phase, with the $w$-dependent power-law exponent being equal to $\eta^{(1/2)}(g)$ (Eq.~\ref{eq:constantForSquare} and Eq.~\ref{eq:constantForHoneycomb}):
 \begin{equation}
C^{(e)} (\vec{r}) \sim \frac{1}{r^{\eta^{(1/2)}}} \; {\rm for} \; w < w_c \; {\rm (bipartite } \, {\rm case)} \;.
\label{eq:CewLessBip}
\end{equation}
At criticality, both factors in Eq.~\ref{eq:FactorizationAssumption} have power-law behavior at large $r$. Therefore, at the critical point, we predict:
\begin{eqnarray}
C^{(e)} (\vec{r}) &\sim &\frac{1}{r^{\eta_{\rm crit}^{(e)}}} \;, \nonumber \\
\eta_{\rm crit}^{(e)} &=& \eta_{\rm Ising} + \eta^{(1/2)}(g_c) \; \; {\rm for} \; w=w_c \; {\rm (bipartite } \, {\rm case)} \; . \nonumber \\
&&
\label{eq:CewCritBip}
\end{eqnarray}
Finally, we note that although it cannot be easily measured due to algorithmic difficulties, we expect from this argument that $C_d(\vec{r})$, which maps to the correlator $\langle v_{\pm 1}(0) v_{\mp 1} (\vec{r})\rangle$ (since the Ising field $\tau$ squares to identity), will have a power-law decay with exponent $4\eta^{(1/2)}(g)$ for all $w$, including at the critical point.

\begin{figure}
\centering
\begin{tabular}{c}
\includegraphics[width=0.7\linewidth]{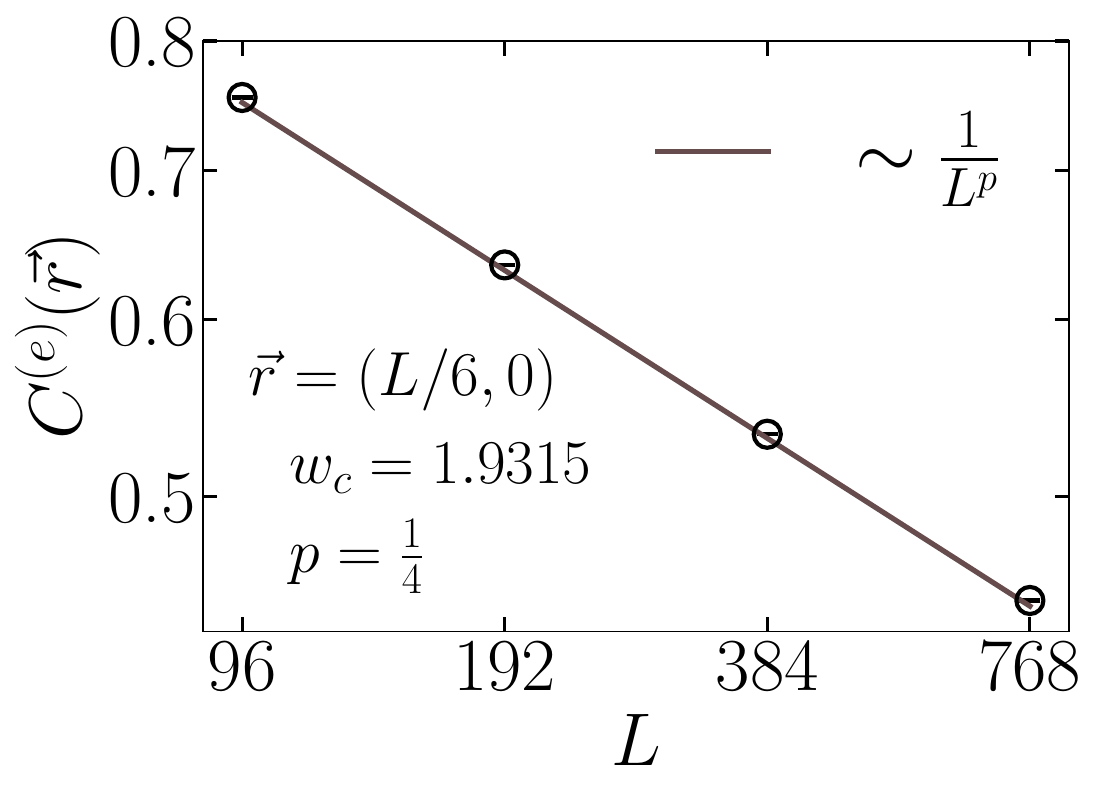} \\
(a) \\[0.3cm]
\includegraphics[width=0.7\linewidth]{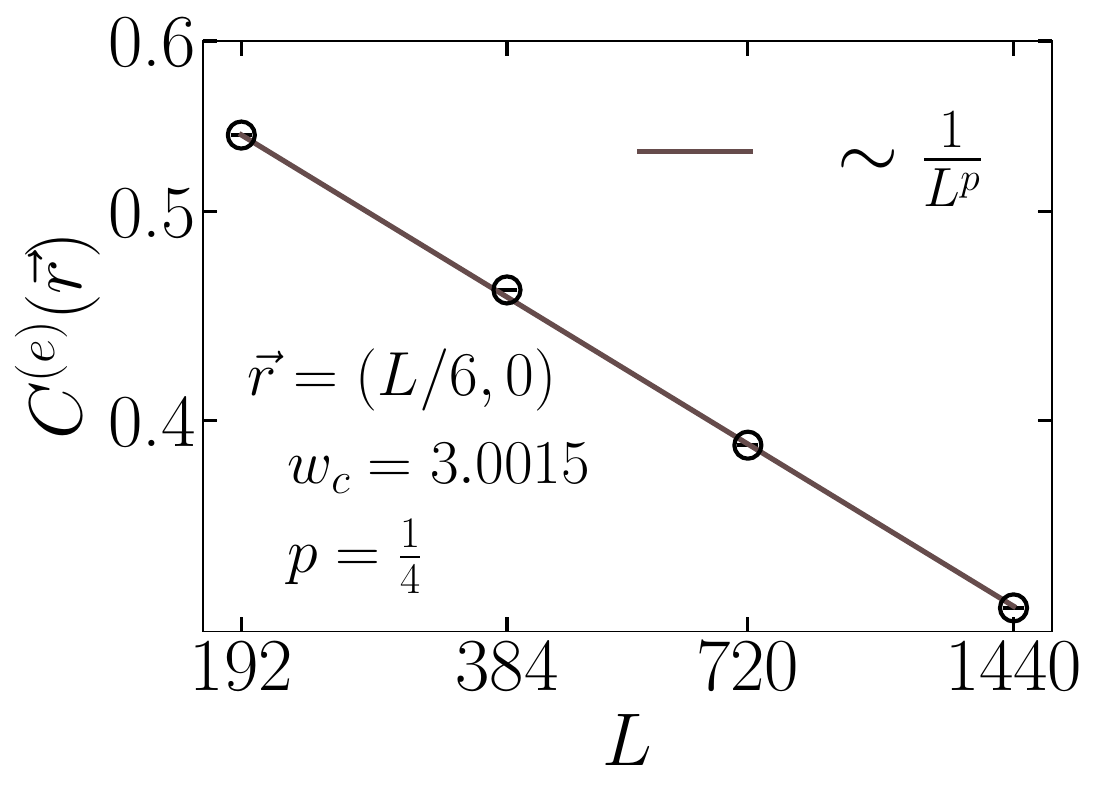} \\
(b)
\end{tabular}
	\caption{The elementary defect correlator $C^{(e)}(\vec{r})$ in the nonbipartite kagome and triangular lattice dimer-loop models exhibits power-law behavior at criticality, with a power-law exponent that is consistent with the scaling predictions of Eq.~\ref{eq:CewCritNonBip}}
		\label{fig:HalfWormHeadTailNonBip}
\end{figure}

Earlier work has already studied $C^{(e)}(\vec{r})$ in the two phases and at the critical point~\cite{Kundu_Damle_PRX_2025,Pandey_Kundu_Damle_NonBipartiteDimerLooparXiv2026}. In the small-$w$ phase, the numerical results in the bipartite case were fully consistent with the expected power-law behavior Eq.~\ref{eq:CewLessBip}. 
In our numerical study, we have  independently revisited the measurement of $C^{(e)}$ at the critical point in both the bipartite and nonbipartite cases. In the nonbipartite cases, we find that the prediction of Eq.~\ref{eq:CewCritNonBip} is obeyed to excellent accuracy by our numerical results for the critical elementary defect correlator. This is shown in Fig.~\ref{fig:HalfWormHeadTailNonBip}.

\begin{figure}
\centering
\begin{tabular}{c}
\includegraphics[width=0.7\linewidth]{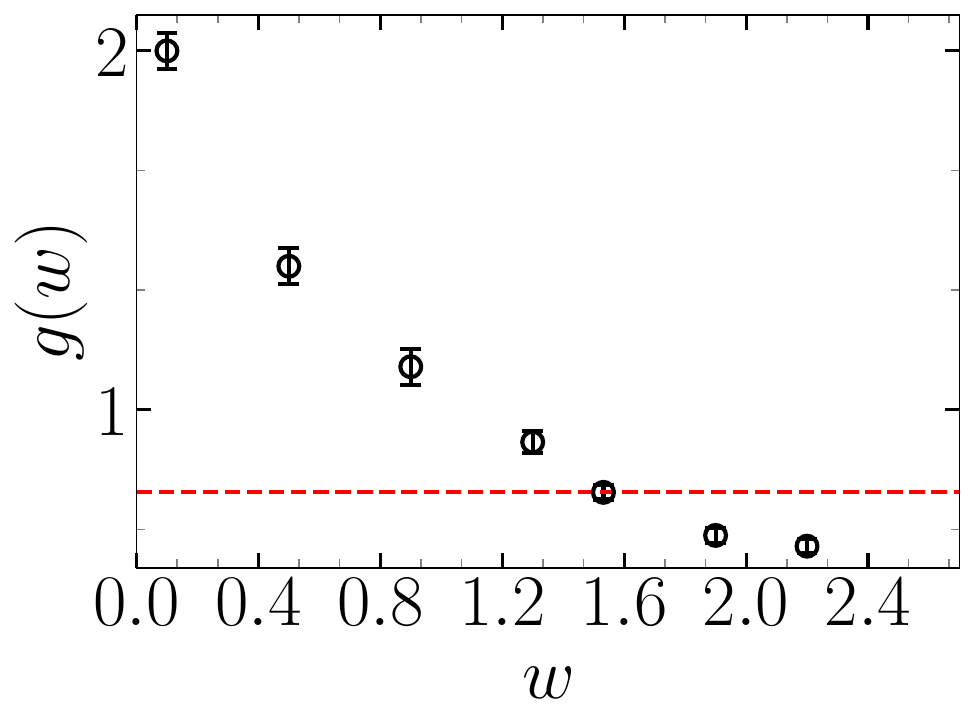} \\
(a) \\[0.3cm]
\includegraphics[width=0.7\linewidth]{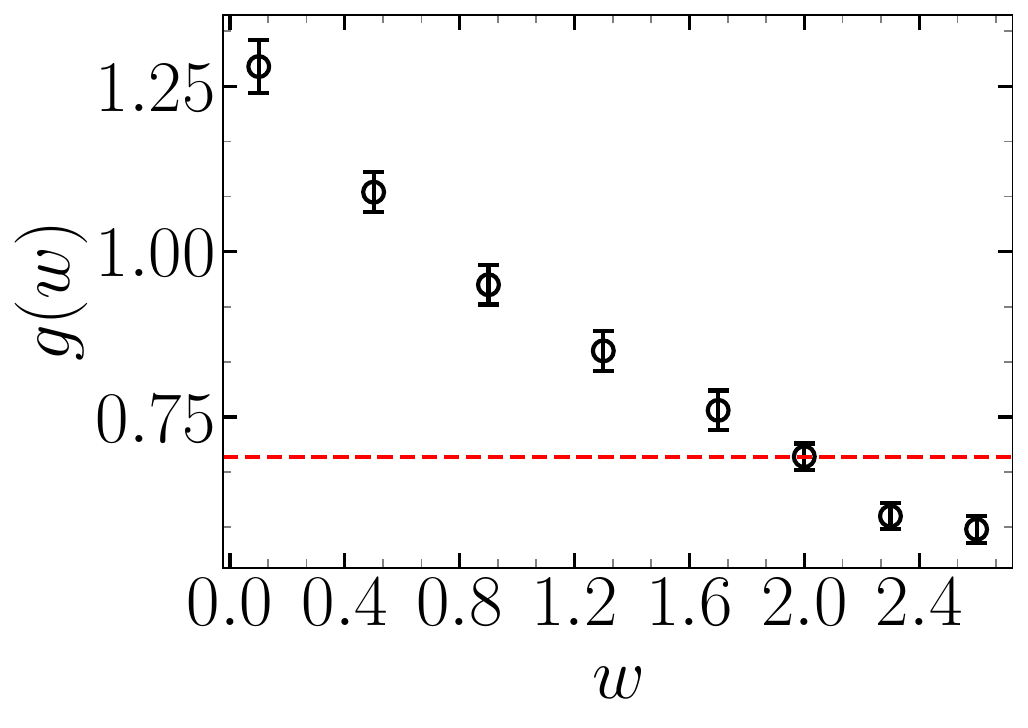} \\
(b)
\end{tabular}
\caption{Stiffness $g(w)$ (see Eq.~\ref{eq:Seff}) as a function of $w$ for (a) the honeycomb-lattice and (b) square-lattice  dimer-loop models, extracted from fits to the flux histograms (see Fig.~\ref{fig:FluxHistograms} in Appendix). The red horizontal dashed lines indicate the critical stiffness $g_c$.}
\label{fig:Stiffnessvsw}
\end{figure}

\begin{figure}
\centering
\begin{tabular}{c}
\includegraphics[width=0.7\linewidth]{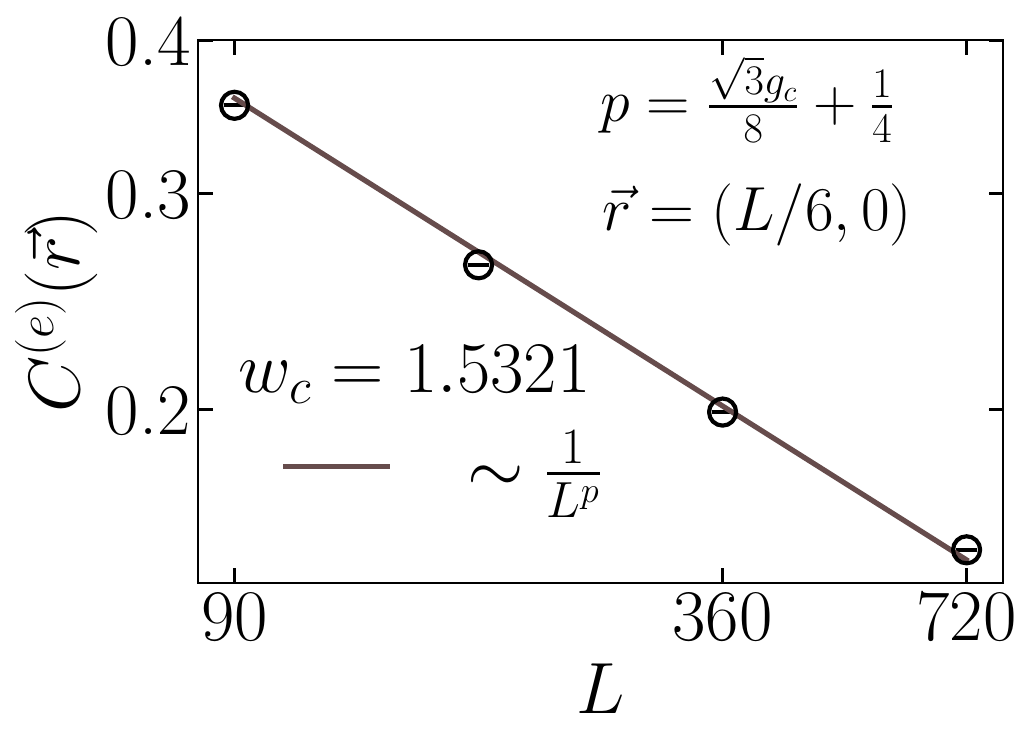} \\
(a) \\[0.3cm]
\includegraphics[width=0.7\linewidth]{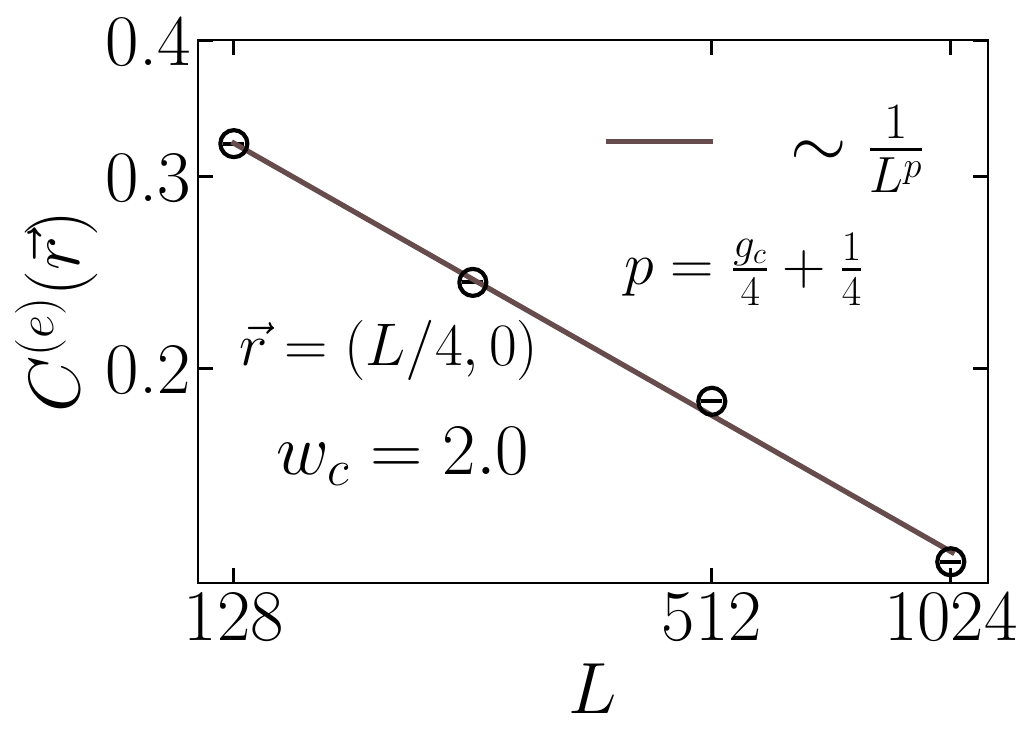} \\
(b)
\end{tabular}
	\caption{The elementary defect correlator $C^{(e)}(\vec{r})$ in the bipartite honeycomb and square lattice dimer-loop models exhibits power-law behavior at criticality, with a power-law exponent that is consistent with the scaling predictions of Eq.~\ref{eq:CewCritBip}}
		\label{fig:HalfWormHeadTailBipartite}
\end{figure}

We have also extracted the best-fit values of the stiffness $g(w)$ on a grid of values of $w$ on the honeycomb and square lattices by fitting the flux histograms to the predictions derived from the Gaussian effective action Eq.~\ref{eq:Seff}, as described in Sec.~\ref{sec:FreshComputations}; for examples of the fits that yield these estimates of $g$, see Fig.~\ref{fig:FluxHistograms}. These results for $g(w)$ are shown in Fig.~\ref{fig:Stiffnessvsw}.
Using the values of $g(w_c)$ obtained from Fig.~\ref{fig:Stiffnessvsw}, we find that the scaling predictions of Eq.~\ref{eq:CewCritBip} are obeyed quite well by our results for the critical elementary defect correlator in the bipartite case as well. This is shown in Fig.~\ref{fig:HalfWormHeadTailBipartite}.

\subsection{Columnar/three-sublattice correlations of Ising and dimer-loop variables in the bipartite case}
\label{subsec:ColumnarCorr}
From the work of Ref.~\cite{Kundu_Damle_PRX_2025}, we already know that the dimer-loop occupation variables exhibit power-law three-sublattice (columnar) order in the large-$w$ short-loop phase on the honeycomb (square) lattice, but there is no such oscillatory power-law behavior of the dimer-loop correlation functions in the small-$w$ long-loop phase. 
In Ref.~\cite{Kundu_Damle_PRX_2025} this was understood as a consequence of the fact that $\exp(2\pi i h)$ was not a ``legal'' operator in the small-$w$ phase for the following reason: Although the small-$w$ phase was described by a Gaussian height action for the coarse-grained height field $h$ in the same way as the large-$w$ phase, the ``compactification radius'' (a global shift of $h$ that represents a redundancy of description arising from locality~\cite{Kundu_Damle_PRX_2025}) of $h$ is $1/2$ in the small-$w$ phase, while it is $1$ in the large-$w$ phase. As a result, $\exp(2\pi i h)$, which is the leading term in the operator correspondence for the three-sublattice (columnar) Fourier component of dimer-loop variables in the honeycomb (square) dimer model, is a valid operator in the effective theory only in the large-$w$ phase.

Here, we provide an alternate perspective on this, which will also lead us to a testable prediction for the behavior of such three-sublattice or columnar correlations of the dimer-loop variables at $w_c$.
To illustrate the key idea, we consider the honeycomb case for which a clean and rather precise argument can be constructed by adapting the argument given in Ref.~\cite{Damle_SurprisesMagnetsNetMoments_2009} (available online as Ref.~\cite{Damle_SurprisesMagnetsNetMoments_2014}). There, it was argued that the leading term in the coarse-grained height model description of spin correlations of the triangular lattice antiferromagnet at $T=0$ was given by the operator $\exp(i \pi h)$ and the correlations of this operator encode correlations at the three-sublattice wavevector $(2\pi/3,2\pi/3)$ in the $T=0$ ensemble comprising all the ground states of the classical triangular lattice Ising antiferromagnet. 

In the present case, a very similar argument can be made: Recall from Sec.~\ref{sec:Review} that $n_{\langle AB \rangle}$ is the link occupation variable that takes on a value of $+1$ if occupied by a dimer, $+1/2$ if occupied by a loop segment, and $0$ if unoccupied. Now, note that our Ising spin $\zeta$ flips (does not flip) when a link $\langle AB \rangle$ is crossed if $2n_{\langle AB\rangle}$ on this link is odd (even). Next, notice that the 
change in the microscopic height variable $H$ due to crossing a link while going anticlockwise around an $A$ sublattice site is given by the value of the corresponding polarization field $\vec{P} = \hat{e}_{\langle AB \rangle} (n_{\langle AB \rangle} - 1/3)$ on that link. Using these ingredients and reasoning exactly as in Ref.~\cite{Damle_SurprisesMagnetsNetMoments_2009} (available online as Ref.~\cite{Damle_SurprisesMagnetsNetMoments_2014}), we now conclude that $\zeta(\vec{R})$ has an oscillatory component at wavevector $(2\pi/3, 2\pi/3)$, which is encoded by the operator $\exp(2\pi i h)$ of the coarse-grained height theory. 

Thus, we obtain the correspondence 
\begin{eqnarray}
\psi_{I}(\vec{r}) &\sim & \exp(2\pi i h(\vec{r})) \; ,
\label{eq:psiICorrespondence}
\end{eqnarray} 
{\em valid both in the small-$w$ phase and the large-$w$ phase of the dimer-loop model} as long as the  Ising variable $\zeta$ is constructed only in integer flux sectors in which it is well-defined (see Sec.~\ref{sec:IsingVariables}), and all Ising observables are only measured as averages over these integer flux sectors.
By analogy to this honeycomb case, we also expect that the columnar component $\psi_{I}$ of the coarse-grained Ising field corresponding to the square-lattice dimer-loop model also obeys the same operator correspondence $\psi_{I}(\vec{r}) \sim \exp(2\pi i h(\vec{r}))$. However, in this square lattice case, we do not have a comparably clean argument for this in microscopic terms. In the square lattice case, we will therefore assume this to be true and ask if it is validated by our numerical results on the square lattice dimer-loop model. Modulo this assumption in the square lattice case, we now have a coarse-grained height description of $\psi_{I}(\vec{r})$, which represents the tendency of the  Ising spin $\zeta$ to oscillate about a uniform background at the three-sublattice or columnar wavevectors. 

As a result, we predict for the correlator of $\psi_{I}$:
\begin{eqnarray}
\langle \psi_{I}^{*}(\vec{r}) \psi_{I}(0) \rangle &=& \frac{1}{r^{\eta_{\psi_{I}}}} \; , \nonumber \\
\eta_{\psi_{I}} &=& \frac{1}{c^{\rm sq}g} \;  {\rm (square} \; {\rm lattice)} \; , \nonumber \\
\eta_{\psi_{I}} &=& \frac{1}{c^{\rm ho} g}   \;  {\rm (honeycomb} \; {\rm lattice)} \; ,
\label{eq:CpsiIPrediction}
\end{eqnarray}
where the constants $c^{\rm sq} =1 $ on the square lattice and $c^{\rm ho} = \sqrt{3}/2$ on the honeycomb lattice are the same constants that appear in Eq.~\ref{eq:vvCorrBipartite}, Eq.~\ref{eq:constantForSquare} and Eq.~\ref{eq:constantForHoneycomb}. For the honeycomb-lattice (square-lattice) dimer-loop model, this implies that the power-law Bragg peak in the structure factor of the Ising field $\zeta$ at the three-sublattice (columnar) wavevectors will scale as $L^{2-\eta_{\psi_{I}}}$ for a $L \times  L$ sample.

\begin{figure*}[t]
	\centering
	\begin{tabular}{cc}
\includegraphics[width=0.5\linewidth]{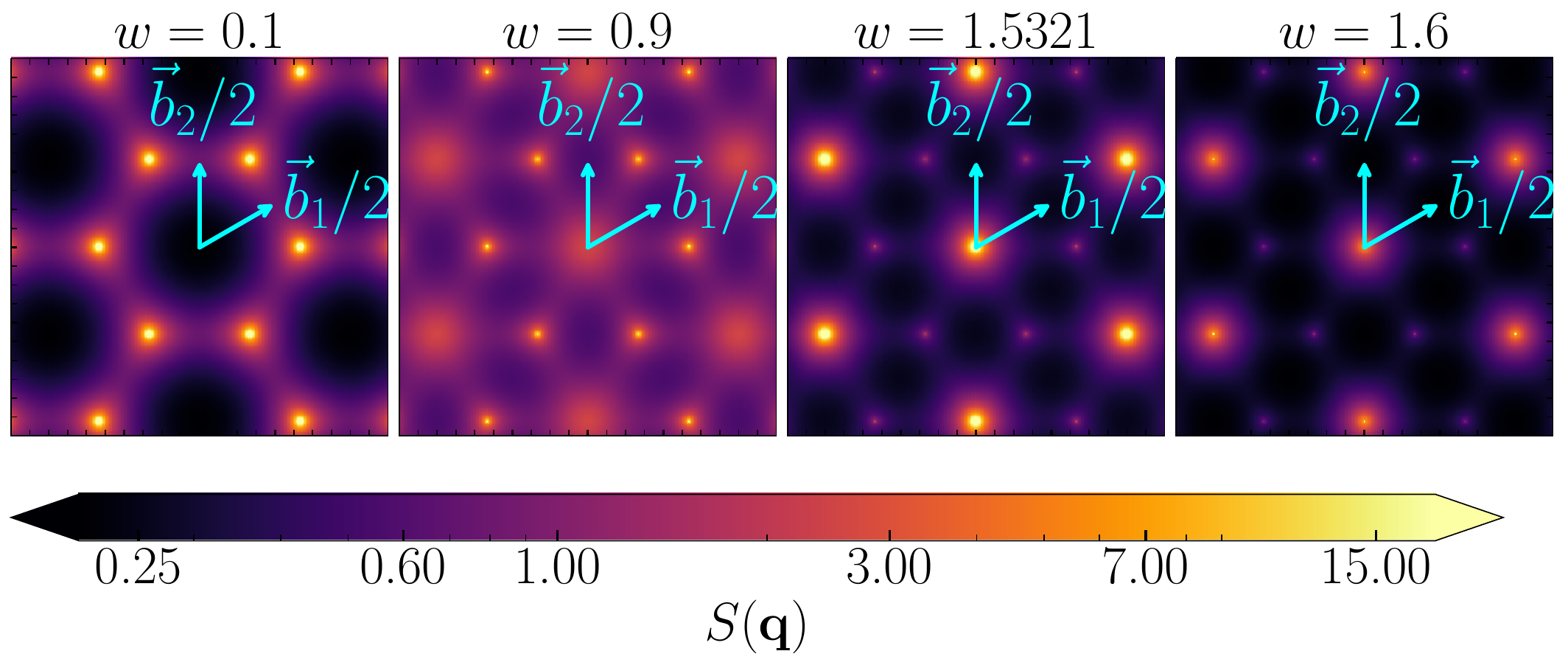}	&
\includegraphics[width=0.5\linewidth]{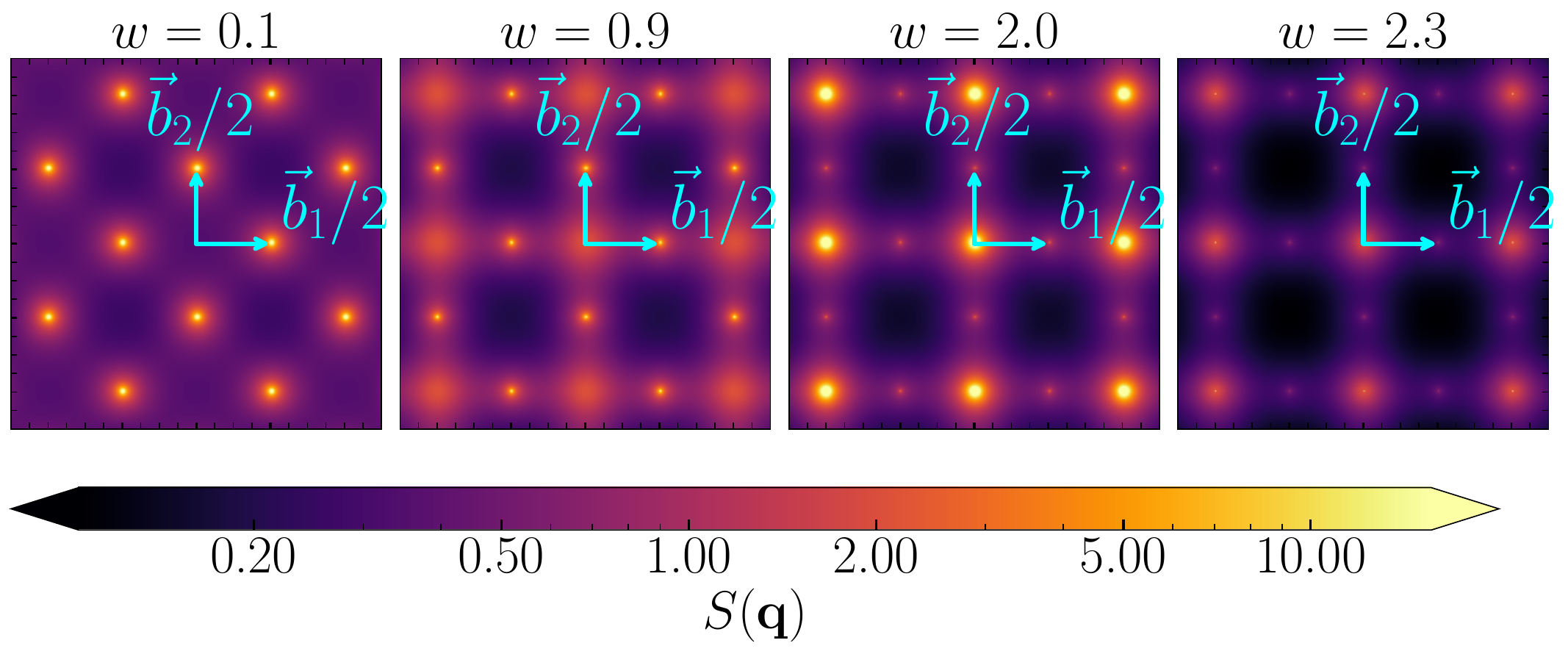}\\
(a) & (b)
\end{tabular}
	\caption{Structure factor of Ising variables $\zeta$ defined on (a) the triangular and (b) the square lattice, {\em i.e.}, dual respectively to the honeycomb and square lattices of the corresponding bipartite dimer-loop models. $\vec{b}_1$ and $\vec{b}_2$ are the reciprocal lattice wavevectors. For all $w$, the Ising structure factor has power-law Bragg peaks at (a) the three-sublattice (b) the columnar wavevectors. In the $w>w_c$ short-loop phase, ferromagnetic Bragg peaks at zero wavevector are also clearly visible, and their intensity makes it difficult to see the power-law Bragg peaks at the three-sublattice or columnar wavevectors. There is absolutely no ferromagnetic signal for $w< w_c$, while the critical point shows power-law peaks both at zero wavevector and at the three-sublattice or columnar wavevectors.}

	
	\label{fig:BipartiteStructureFactorPanel}
	
\end{figure*}

\begin{figure*}[t]
	\centering
	\begin{tabular}{cc}
	\includegraphics[width=0.5\linewidth]{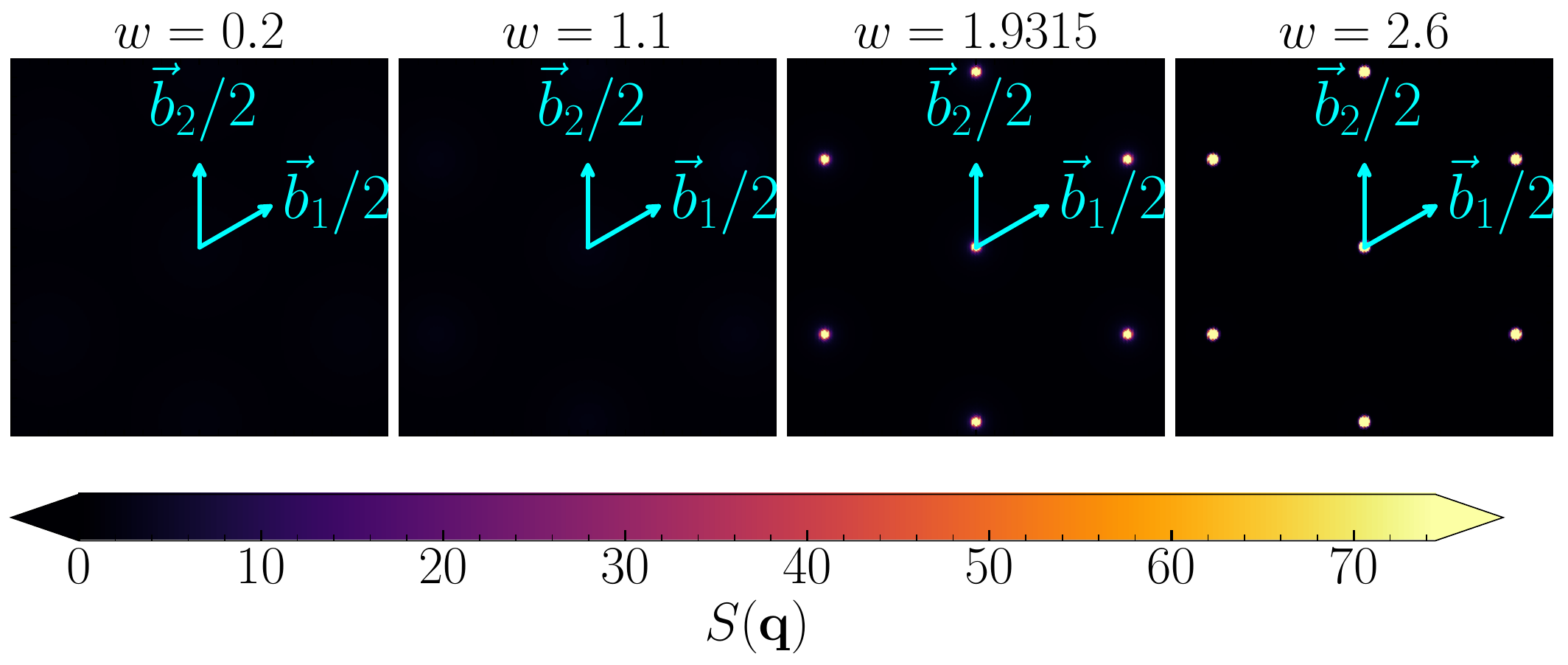}	&
	\includegraphics[width=0.5\linewidth]{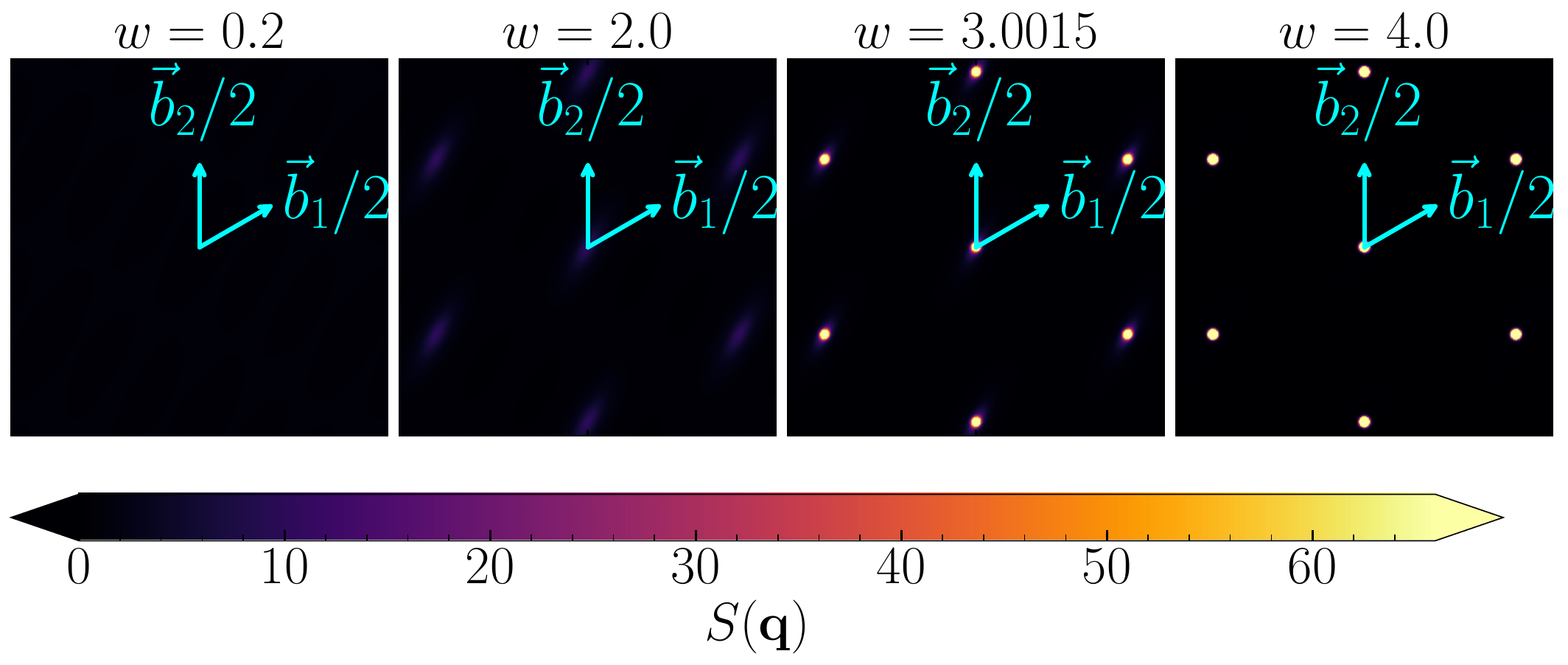}\\
	(a) & (b)
\end{tabular}	
	
	\caption{Structure factor of Ising variables $\zeta$ defined on (a) the dice and (b) the honeycomb lattice, {\em i.e.}, dual respectively to the kagome and triangular lattices of the corresponding nonbipartite dimer-loop models. $\vec{b}_1$ and $\vec{b}_2$ are the reciprocal lattice wavevectors. In the $w>w_c$ short-loop phase, ferromagnetic Bragg peaks at zero wavevector are clearly visible. In contrast, there is absolutely no ferromagnetic signal for $w< w_c$. Finally, at criticality, one has a power-law Bragg peak at zero wavector, characteristic of the ferromagnetic Ising transition.}

	
	\label{fig:NonBipartiteStructureFactorPanel}
\end{figure*}

In our numerical study, we have measured the structure factor $S_{I}(\vec{q})$ of the Ising spins $\zeta$. The corresponding results are shown in Fig.~\ref{fig:BipartiteStructureFactorPanel} for the bipartite cases and Fig.~\ref{fig:NonBipartiteStructureFactorPanel} for the nonbipartite cases.
From these figures, the following consistent picture emerges: On the honeycomb (square) lattice there are power-law Bragg peaks at the three-sublattice (columnar) wavevectors in both phases as well as at the critical point. In the large-$w$ phase, these coexist with a ferromagnetic Bragg peak at wavevector $\vec{q} = 0$, that signals the presence of long-range ferromagnetic order for the Ising variables. In the nonbipartite cases, there is no feature in the structure factors other than the ferromagnetic Bragg peak in the large-$w$ phase. In particular, the small-$w$ phase is characterized by a completely featureless structure factor for the Ising variables. 

\begin{figure}
\centering
\begin{tabular}{c}
\includegraphics[width=0.7\linewidth]{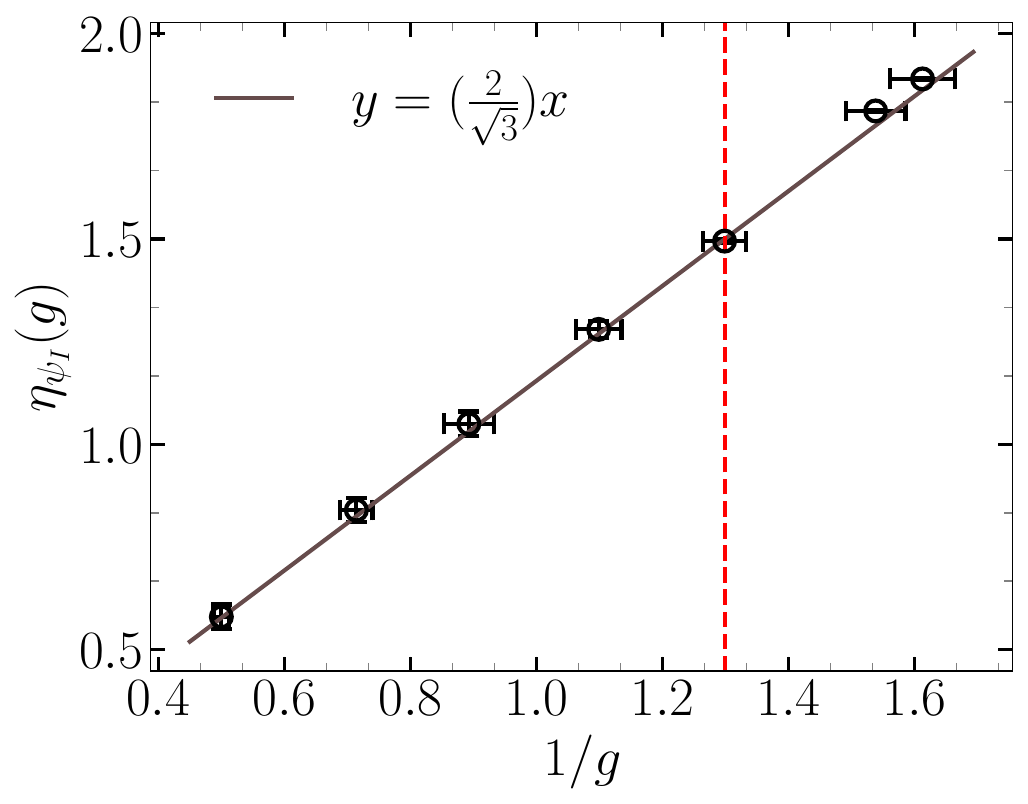} \\
(a) \\[0.3cm]
\includegraphics[width=0.7\linewidth]{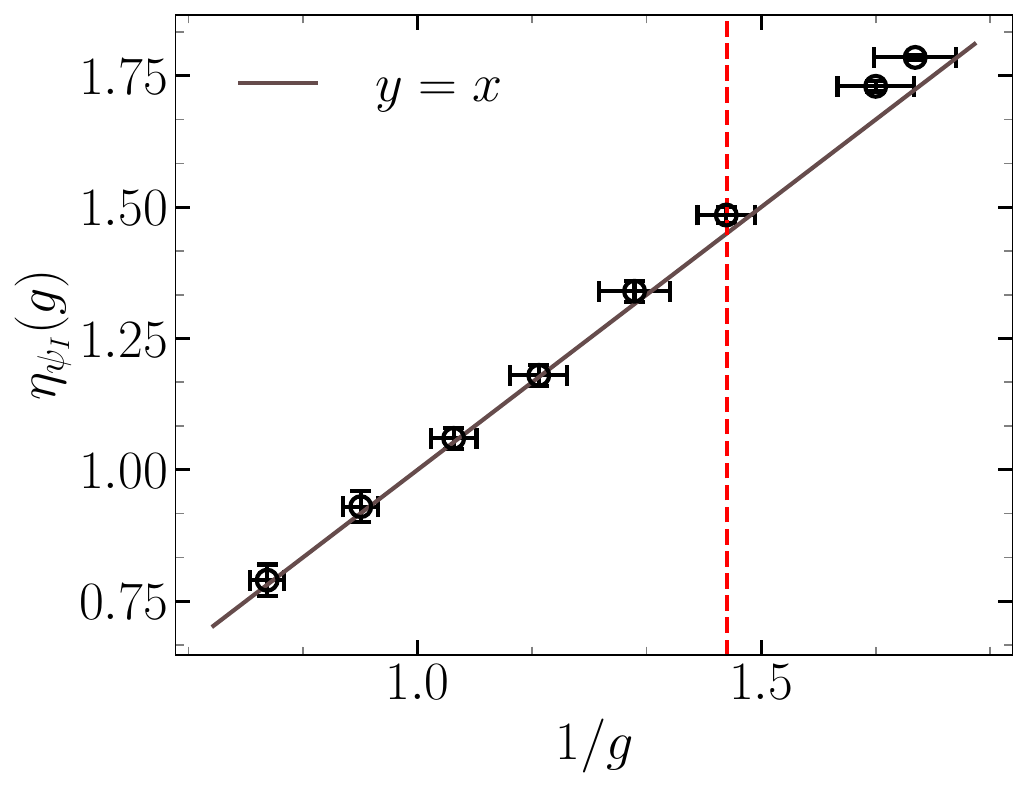} \\
(b)
\end{tabular}
\caption{The Ising structure factor $S_{I}(\vec{q})$ at (a) the three-sublattice wavevectors of the triangular lattice and (b) the columnar wavevectors of the square lattice scales as $L^{2-\eta_{\psi_{I}}}$ in both phases and at the critical point of the corresponding honeycomb and square lattice dimer-loop models. The stiffness-dependent exponent $\eta_{\psi_{I}}(g)$ obtained from our fits to this power-law behavior is seen to obey the predictions of Eq.~\ref{eq:CpsiIPrediction} reasonably well.}
\label{fig:IsingPowerVsStiffness}
\end{figure}

To test the predictions of Eq.~\ref{eq:CpsiIPrediction}, we have monitored the $L$ dependence of the intensity of the power-law Bragg peak in the Ising structure factor on the honeycomb and square lattices. Fitting this $L$-dependence to a power law allows us to extract an estimate for the value of the exponent $\eta_{I}$ from these fits (for examples of such fits, see Fig.~\ref{fig:PowerLawPeakScaling} in the Appendix). We find these best-fit values of $\eta_{\psi_{I}}$ obeys the predictions of Eq.~\ref{eq:CpsiIPrediction} quite well. This is clear from the results displayed in Fig.~\ref{fig:IsingPowerVsStiffness}.

Next, we obtain a coarse-grained description of the  corresponding tendency of the dimer-loop variables to develop oscillations at these wavevectors. In Ref.~\cite{Kundu_Damle_PRX_2025}, this was encoded in the three-sublattice or columnar order-parameter field $\psi(\vec{r})$, whose correlation function $C_{\psi}(\vec{r})$ was found to have power-law correlations in the large-$w$ short-loop phase but not in the small-$w$ long-loop phase. To obtain a scaling relation between $\psi(\vec{r})$ and the Ising fields $\sigma(\vec{r})$ and $\psi_{I} (\vec{r})$, we now note that the dimer-loop occupation number of a link  is partially fixed by the product of the Ising variables $\zeta $ on either side of the link.
Therefore, one contribution to $\psi(\vec{r})$ is given by the product of $\sigma(\vec{r})$ and $\psi_{I}(\vec{r})$. This yields the important operator correspondence
\begin{eqnarray}
\psi(\vec{r}) \sim \sigma(\vec{r})\psi_{I}(\vec{r}) &\sim & \sigma(\vec{r}) \exp(2 \pi i h(\vec{r})) \; .
\label{eq:Representationofpsi}
\end{eqnarray}

Assuming once again (as we did in Sec.~\ref{subsec:DefectCorr}) that the Ising sector decouples from the height theory, this implies that the correlator $\langle \psi^*(\vec{r}) \psi(0) \rangle$ has the factorized representation
\begin{eqnarray}
\langle \psi^*(\vec{r}) \psi(0) \rangle & = & \langle \sigma(\vec{r}) \sigma(0) \rangle \langle e^{2\pi i h(\vec{r})} e^{-2\pi i h(0)} \rangle \; {\rm (assumption)} \; .\nonumber \\
&&
\label{eq:Factorizationofpsi}
\end{eqnarray}

From this, we see that the large-distance behavior of $C_{ \psi}(\vec{r})$ can simply be described by the corresponding behavior of the correlations of $\exp(2 \pi i h(\vec{r}))$ in the effective height model if the Ising spins $\zeta$ are in a ferromagnetic phase, {\em i.e.}, $\sigma$ has a expectation value (since its fluctuations about this mean will lead to subdominant corrections). This is precisely the case in the large-$w$ short-loop phase in which the Ising spins $\zeta$ are in a ferromagnetic state. However, in the small-$w$ long-loop phase, the Ising spins $\zeta$ are in a paramagnetic state, and correlations of $\sigma$ are expected to be short-ranged. This implies that $C_{\psi}(\vec{r})$ is expected to be extremely short ranged in spite of the fact that $\exp(2 \pi i h(\vec{r}))$ has slowly-decaying power-law correlations.

Thus, this operator correspondence Eq.~\ref{eq:Representationofpsi} is perhaps the most precise rationale for the absence of power-law three-sublattice or columnar order in the long-loop phase of the bipartite dimer-loop models of Ref.~\cite{Kundu_Damle_PRX_2025}. In addition, it yields a concrete prediction for the critical behavior of these correlation functions:
\begin{eqnarray}
C_{\psi}^{\rm crit}(\vec{r})  &\sim& \langle \sigma(\vec{r}) \sigma(0) \rangle_{\rm crit} \times \langle e^{2\pi i h(\vec{r})} e^{-2\pi i h(0)}\rangle_{\rm crit} \nonumber \\
&&
\end{eqnarray}

This predicts that the critical exponent $\eta_{\psi}$ is a sum of two contributions from the two critical correlators:
\begin{eqnarray}
C_{\psi}^{\rm crit}(\vec{r})  & \sim & \frac{1}{r^{\eta_{\psi}^{\rm crit}}} \; , \nonumber \\ 
\eta_\psi^{\rm crit} &=& \frac{1}{4} + \frac{1}{c^{\rm sq}g_c^{\rm sq}} \;  {\rm (square} \; {\rm lattice)}  \nonumber \\
\eta_\psi^{\rm crit} &=& \frac{1}{4} + \frac{1}{c^{\rm ho} g_c^{\rm ho}}   \;  {\rm (honeycomb} \; {\rm lattice)} \; ,
\label{eq:CritCpsiPrediction}
\end{eqnarray}
where $g_c^{\rm sq}$ ($g_c^{\rm ho}$) is the value of the stiffness of the coarse-grained height at the critical point of the square-lattice (honeycomb-lattice) dimer-loop model (as measured from the flux histogram at the critical point), and the constants $c^{\rm so} =1$ and $c^{\rm ho} = \sqrt{3}/2$ differ due to differing conventions for the stiffness on the two lattices (as already noted in the discussion accompanying Eq.~\ref{eq:CewCritBip})~\cite{Kundu_Damle_PRX_2025,Patil_Dasgupta_Damle_2014,Ramola_Damle_Dhar_PRL_2015}.

Finally, we note that this also implies that the microscopic observable represented by the coarse-grained field $\psi^2(\vec{r})$ will have correlations that are correctly predicted by the correlator of $\exp(4 \pi i h)$ {\em in both phases}.
In Sec.~\ref{subsec:FourhInterpretation}, we identify this observable for the interesting honeycomb lattice case.

Earlier work has already studied $C_{\psi}(\vec{r})$ in the  two phases and at the critical point~\cite{Kundu_Damle_PRX_2025} of the honeycomb and square lattice dimer loop models. In the large-$w$ phase, the numerical results in the bipartite case were fully consistent with the power-law behavior expected of the correlation function 
$\langle e^{2\pi i h(\vec{r})}e^{-2\pi i h(0)}\rangle$, {\em i.e.}, a power-law exponent identical to $\eta_{\psi_{I}}$, while the small-$w$ phase was characterized by short-ranged behavior, consistent with the argument given here. 

\begin{figure}[htbp]
\centering
\begin{tabular}{c}
\includegraphics[width=0.7\linewidth]{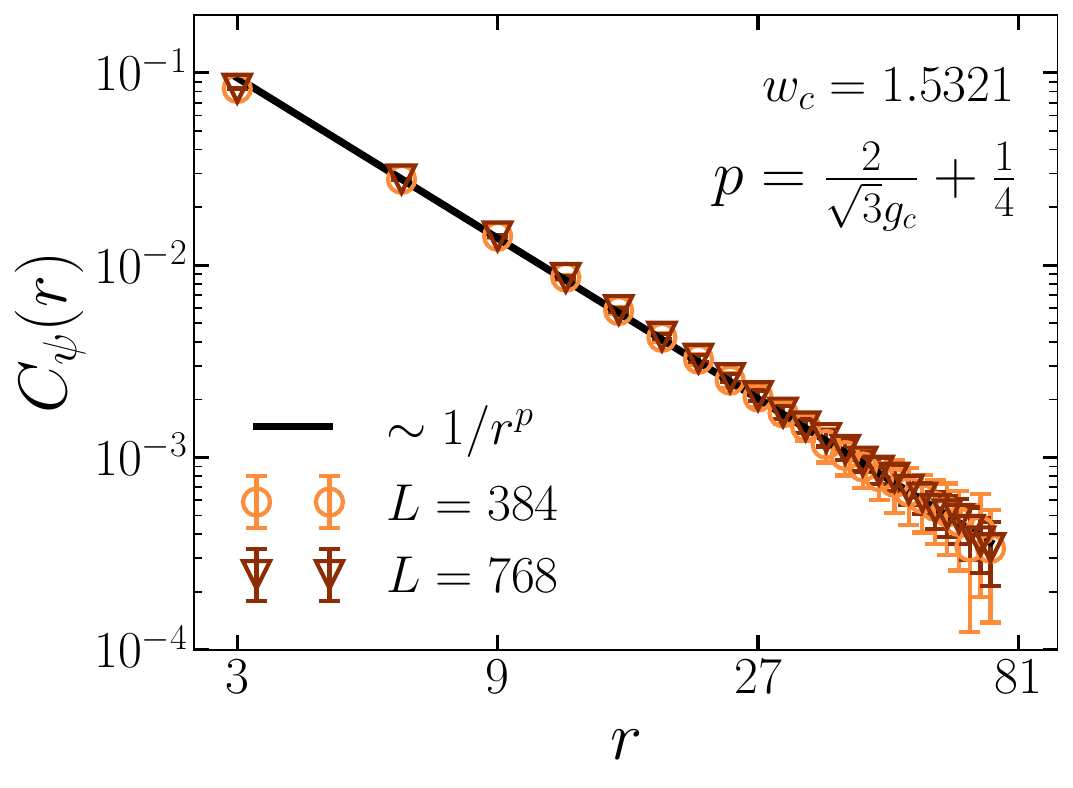} \\
(a) \\[0.3cm]
\includegraphics[width=0.7\linewidth]{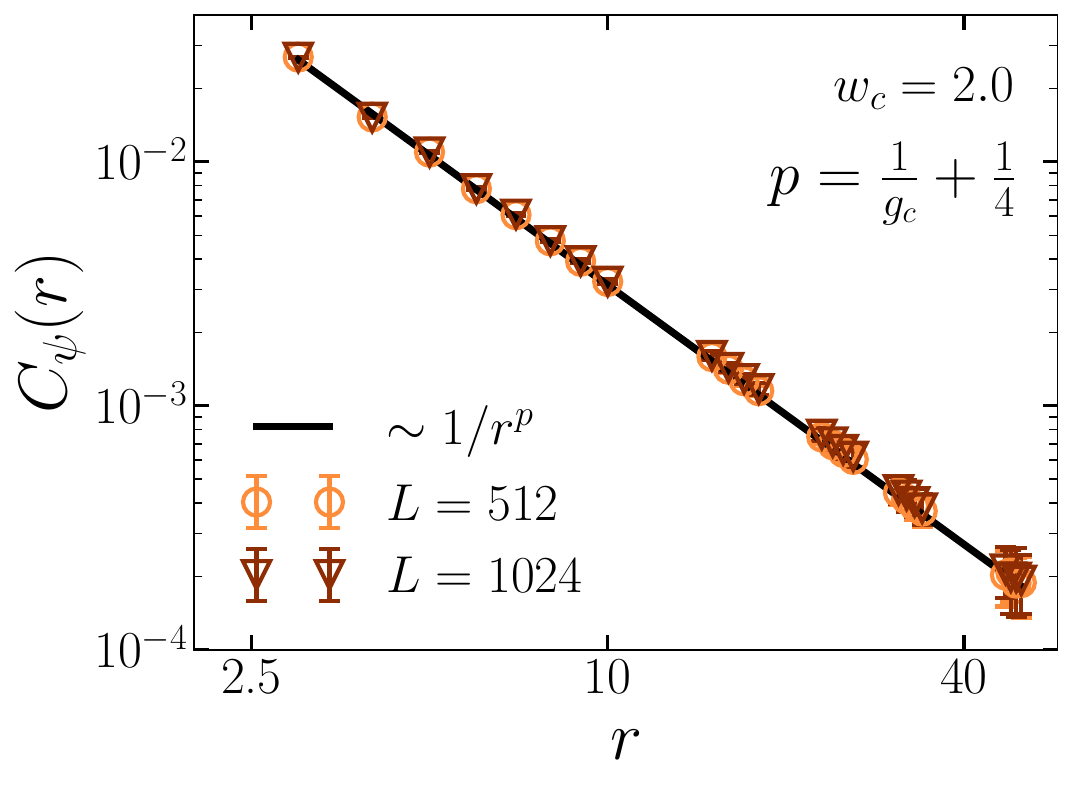} \\
(b)
\end{tabular}
\caption{Columnar order parameter correlation function near criticality
for the (a) honeycomb and (b) square lattice dimer-loop models (Data taken from Ref.~\cite{Kundu_Damle_PRX_2025}).
The solid black lines show the predicted power-law
decay, $C_\psi(r)\sim r^{-p}$, with exponent
$p=\eta_{\psi}^{\rm crit}$ (Eq.~\ref{eq:CritCpsiPrediction}), where $\eta_{\psi}^{\rm crit} = 2/(\sqrt{3}g_c)+1/4$ ($\eta_{\psi}^{\rm crit} = 1/g_c+1/4$) for the honeycomb (square) lattice case. Thus, the numerical results of Ref.~\cite{Kundu_Damle_PRX_2025} are consistent within statistical errors with our scaling predictions from Eq.~\ref{eq:CritCpsiPrediction}}
\label{fig:CriticalColumnarCorrelations}
\end{figure}

We have also revisited the earlier results for the power-law behavior of the critical $C_{\psi}(\vec{r})$ by taking the data of Ref.~\cite{Kundu_Damle_PRX_2025} for this critical correlation function on the honeycomb and square lattices and comparing it to our scaling prediction Eq.~\ref{eq:CritCpsiPrediction}. We find that the results are completely consistent with this prediction. This is seen quite clearly in Fig.~\ref{fig:CriticalColumnarCorrelations}, which shows the data of Ref.~\cite{Kundu_Damle_PRX_2025} for these critical correlators in juxtaposition with the theoretical predictions of Eq.~\ref{eq:CritCpsiPrediction}.

\subsection{What do correlations of $\exp(4\pi i h)$ describe?}
\label{subsec:FourhInterpretation}
The preceeding analysis that led us to the operator identification $\psi(\vec{r}) \sim \sigma(\vec{r}) \exp(2 \pi i h(\vec{r}))$ immediately leads to the natural question: What correlation function of the dimer-loop model is described by the correlation function of $\psi^2(\vec{r}) \sim \exp(4 \pi i h(\vec{r}))$? For the square lattice, the answer is clear on symmetry grounds: It describes nematic correlations of the dimer-loop variables.

What about the honeycomb lattice? Here, the situation is less clear since $\psi$ encodes the strength of the oscillatory behavior of the dimer-loop occupation numbers at the three-sublattice wavevector $\vec{Q} \equiv (2\pi/3,2\pi/3)$, and $\exp(2i\vec{Q} \cdot \vec{r}) \equiv  \exp(-i\vec{Q} \cdot \vec{r})$. So $\psi^2$ must also encode some behavior at the same set of three-sublattice wavevectors.

To answer this, one can go to the $w=0$ limit of the fully-packed loop model. This is exactly dual to the fully-packed dimer model, with the empty links of the  loop model mapping to the dimers of the dimer model. In this case, we know that the empty links have three-sublattice order. Taking into account the difference in the normalization of our height field in the $w=0$ limit relative to the standard normalization of the coarse-grained height field used in the effective height description of the honeycomb lattice dimer model, we see that these empty-link correlations are described by precisely the correlation function $\langle e^{4 \pi i h(\vec{r})} e^{-4 \pi i h(0)} \rangle$ which we are discussing.
While there is no such duality to help us at any nonzero finite value of $w$, this operator correspondence is expected to remain valid throughout both phases. 

\begin{figure}[htbp]
\centering
\begin{tabular}{c}
\includegraphics[width=0.7\linewidth]{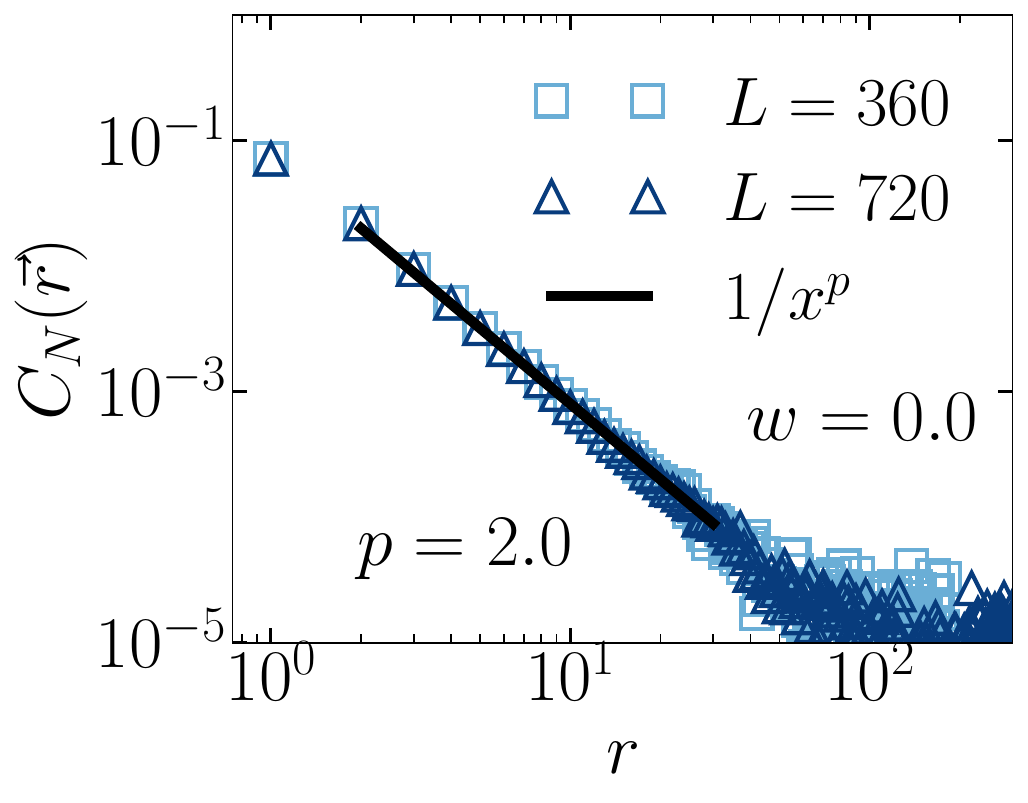} \\
(a) \\[0.3cm]
\includegraphics[width=0.7\linewidth]{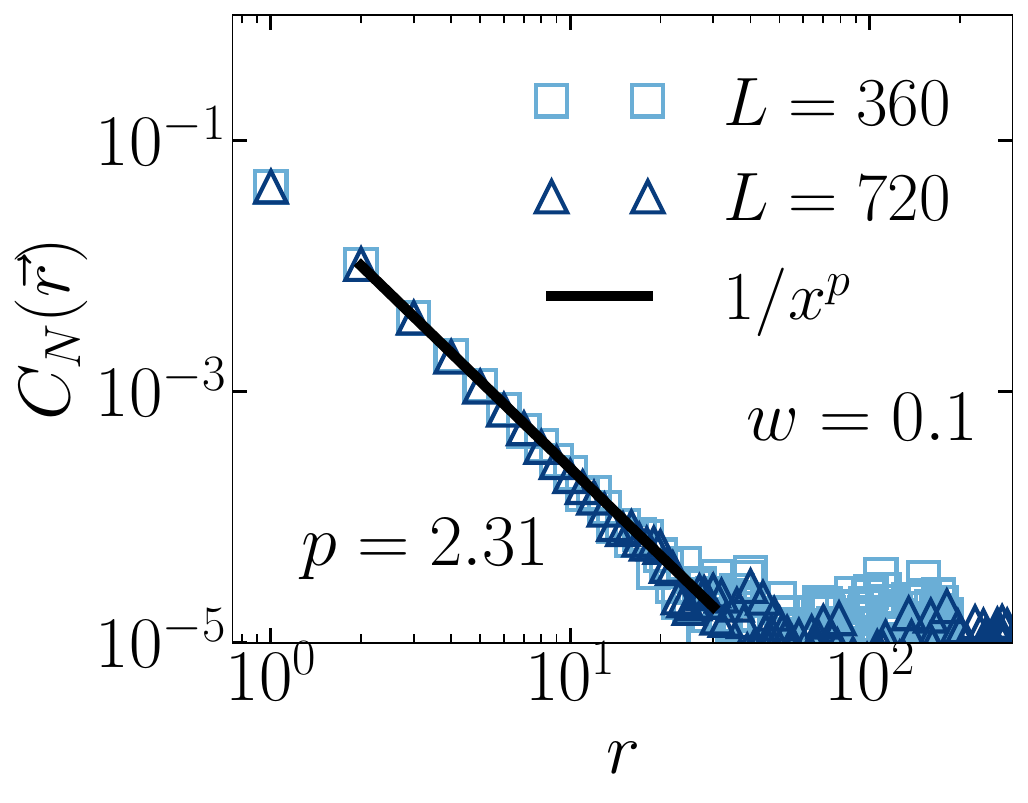} \\
(b)
\end{tabular}
\caption{The three-sublattice order parameter correlator of empty links, Eq.~\ref{eq:EmptyLinkCorr}, evaluated along the diagonal direction $x=y=r$, for $w=0$ and $w=0.1$ in the long-loop phase on the honeycomb lattice. From the data, it is clear that the correlator decays as a power-law. We find that the prediction of $4\eta_{\psi_{I}}$ (with $\eta_{\psi_I}(g)$ defined in Eq.~\ref{eq:CpsiIPrediction}) for the power-law exponent gives an excellent account of the data when we use the values $g(0) \approx 2.30(1)$ and $g(0.1) = 2.00(5)$ obtained from fits to the flux histograms as shown in the Appendix. In the $w=0$ case, this is of course expected from the exact mapping of the $w=0$ loop model to the $w= \infty$ dimer model. The agreement for $w=0.1$ is however a nontrivial check of the argument of Sec.~\ref{subsec:FourhInterpretation}.}
\label{fig:BiquadraticRealSpace}
\end{figure}

Thus, we predict that the $\psi_{\rm empty}(\vec{r})$, the analog of the three-sublattice order parameter field $\psi(\vec{r})$ of Ref.~\cite{Kundu_Damle_PRX_2025} but constructed by assigning a modified occupation number of $1$ to empty links and $0$ to links occupied by dimers or loop segments, will show power-law three-sublattice order with exponent  $4\eta_{\psi_I} (g)$ (with $\eta_{\psi_I}(g)$ defined in Eq.~\ref{eq:CpsiIPrediction}) in both phases and at the critical point:
\begin{eqnarray}
C_N(\vec{r}) = \langle \psi^{*}_{\rm empty}(\vec{r}) \psi_{\rm empty}(0) \rangle &=& \frac{1}{r^{4\eta_{\psi_I}(g)}} 
\label{eq:EmptyLinkCorr}
\end{eqnarray}
The best place to test this is in the small-$w$ long-loop phase, since $g(w)$ is largest in this regime. From the numerical results of Fig.~\ref{fig:BiquadraticRealSpace}, we see that this prediction is obeyed to good accuracy by our results for $C_N(\vec{r})$ for $w=0.1$.

\subsection{Aside: Heuristic picture for the bipartite case}
\label{subsec:HeuristicXY}
What is this composite operator $\tau(\vec{r}) v_{\pm 1/2}(\vec{r})$? Here we present another, perhaps more intuitively appealing way to think about this, based on ideas developed in Ref.~\cite{Pandey_Damle_Spin1preprint2025,Pandey_Kundu_Damle_3by2preprint2026} in the context of similar confinement-deconfinement phenomena in a class of spin-$1$ and spin-$3/2$ pyrochlore magnets. This picture also provides an alternative (albeit heuristic) rationale for the Ising character of the transition and the deconfined (confined) behavior of the defect correlator $C^{(e)}$ in the small-$w$ (large-$w$) phase, in addition to providing another argument for the presence (absence) of power-law columnar or three-sublattice order in the large-$w$ phase (small-$w$ phase). 

The head and the tail of the worm are places where the polarization field on links of the lattice develops a divergence of $\pm 1/2$ while otherwise being divergence free. Since the partition function $Z(w)$ of the fully-packed bipartite dimer-loop model in effect describes the statistical mechanics of this fluctuating divergence-free polarization field $\vec{P}$, we may follow the idea introduced in related work~\cite{Pandey_Damle_Spin1preprint2025,Pandey_Kundu_Damle_3by2preprint2026} on $S=1$ and $S=3/2$ pyrochlore magnets and simply view this divergence-free link field as the link current variable in the usual description of a two-dimensional $XY$ model in terms of link currents. 

If the microscopic polarization field were to take on integer values symmetrically distributed around $0$, or even half-integer values distributed in this way, as it does in the pyrochlore magnets, this idea can be made precise at a quantitative level, as was done in some follow-up work on those pyrochlore magnets~\cite{Watanabe_PRL_2026,Watanabe_PRX_2026}. But since our microscopic variables take on values $\pm 3/4$ and $\pm 1/4$, we caution that this view in terms of an $XY$ model is at this point an appealing heuristic. Nevertheless, it does provide insight, as we now illustrate.

Let $\exp(i \theta(\vec{r}))$ be the $XY$ spin in this heuristic description.
Then, $\langle e^{i \theta(\vec{r}) }e^{- i \theta(\vec{r}')} \rangle $, 
the correlator of the $XY$ spin $\exp(i \theta)$, is obtained by computing the ratio of $Z_{e}/Z$ since the insertions of $\exp(\pm i \theta)$ in the trace correspond to a pair of elementary sources introduced into an otherwise divergence-free configuration of link currents, {\em i.e}, a couple of elementary defects in an otherwise fully-packed dimer-loop model. This is nothing but the correlation function $C_e(\vec{r})$ of the dimer-loop model. 

From the behavior of $C^{(e)}$ established in earlier work~\cite{Kundu_Damle_PRX_2025}, the
 large-$w$ short-loop phase corresponds in this heuristic picture to a thermodynamic phase in which the $XY$ field $e^{i \theta}$ is short-range correlated, {\em i.e.}, a paramagnetic phase of the $XY$ model, while the small-$w$ long-loop phase is a power-law ferromagnetic phase of this $XY$ model. What about the correlation function $\langle e^{2i \theta(\vec{r})} e^{- 2i \theta(\vec{r}')} \rangle $? By the same logic, this maps to the correlation function $C_d(\vec{r})$ of the dimer-loop model. Following the arguments in Ref.~\cite{Kundu_Damle_PRX_2025}, this is expected to be power-law ordered in both the long-loop and the short-loop phase, although it is difficult to obtain direct evidence of the power-law order in the long-loop phase due to algorithmic difficulties~\cite{Kundu_Damle_PRX_2025}\cite{Kundu_Damle3Dpreprint2025}. 

In other words, the transition at $w_c$ is a transition from a small-$w$ power-law ferromagnetic phase to a large-$w$ power-law nematic phase of this $XY$ model. A natural way to characterize such a transition is to follow Ref.~\cite{Pandey_Damle_Spin1preprint2025} and introduce the representation $\exp(i\theta(\vec{r}) )= \tau(\vec{r}) \exp(i \phi(\vec{r}))$, where $\phi \in [0,\pi )$ is an angle that parameterizes the orientation of the directrix of the nematic state, and the Ising variable $\tau$ determines the orientation of the $XY$ spin along this directrix. 
Clearly, this Ising field $\tau$, which should be identified with the Kadanoff-Ceva disorder field introduced earlier in our scaling theory,  has long range order in the small-$w$ phase but is disordered in the large-$w$ phase. On the other hand, the directrix is ordered in both phases. This provides a nice heuristic for the Ising character of the transition. 
By the same logic, $v_{\pm 1/2}(\vec{r})$ can be identified with the nematic directrix variable in this heuristic $XY$ picture. 

From this $XY$-model point of view, the height field theory Eq.~\ref{eq:Seff} is essentially the usual dual description of this two-dimensional $XY$ model in terms of a coarse-grained height. Thus, the vertex operator $\exp(2\pi i h)$ of this height theory can be identified with the operator that creates a {\em half-vortex} in the $XY$ field $\exp(i\theta)$. Such half-vortices in the $XY$ field make sense in the large-$w$ power-law nematic phase but not in the small-$w$ power-law ferromagnet; note that we are now talking of {\em half-vortices in the $XY$ field of this heuristic description}, not the defects in the dimer-loop model that lead to a half-vortex ambiguity in the definition of the height field. Following this line of thought, $\exp(4\pi i h)$ can be identified with the operator that creates the regular full vortex in the $XY$ field $\exp(i\theta)$, and this operator of course makes sense both in the power-law ferromagnetic phase as well as the power-law nematic phase. This provides another route to the conclusion reached in Sec.~\ref{subsec:ColumnarCorr}, that the microscopic observable corresponding to the field $\psi^{2}(\vec{r})$, which is modeled by $\exp(4\pi i h)$, will have power-law correlations with exponent $4\eta_{\psi_{I}}$ in both phases of the honeycomb and square lattice dimer-loop models.

Thus, this heuristic picture in terms of an $XY$ model provides an intuitive understanding of the composite operator $\tau (\vec{r}) v_{\pm 1/2}(\vec{r}) $ and opens another route to three key conclusions of  Ref.~\cite{Kundu_Damle_PRX_2025}: i) the transition is an Ising transition (ii) the defect correlator $C^{(e)}$ is deconfined (confined) in the small-$w$ (large-$w$) phase, and (iii) the small-$w$ phase on the honeycomb (square) lattice does not have observable power-law three-sublattice (columnar) order of dimer-loop variables, while the large-$w$ phase does have such power-law order, which can be modeled by correlations of $\exp(2\pi i h)$ in the coarse-grained height theory.

Having dwelt at length on this heuristic picture, we hasten to emphasize once again that our earlier predictions in Sec.~\ref{subsec:DefectCorr}, Sec.~\ref{subsec:ColumnarCorr} and Sec.~\ref{subsec:FourhInterpretation} for  the bipartite case {\em did not} rely in any way on this heuristic picture. Indeed, they relied only on the Gaussian nature of the height action that describes both the phases of bipartite dimer-loop models, and, in Sec.~\ref{subsec:DefectCorr} and Sec.~\ref{subsec:ColumnarCorr}, on the assumption of decoupling of the Ising sector of the theory from the height sector. Therefore, modulo these two assumptions, they remain valid independent of the extent to which this heuristic picture can be made precise. 


\section{Discussion}
\label{sec:Discussion}
Our scaling theory thus leads to a number of concrete and testable predictions. For several of these, the corresponding numerical results are already available from Ref.~\cite{Kundu_Damle_PRX_2025} and Ref.~\cite{Pandey_Kundu_Damle_NonBipartiteDimerLooparXiv2026}, which identified the flux confinement-deconfinement phenomena in the bipartite and nonbipartite settings respectively. As already noted in Sec.~\ref{sec:ScalingTheory}, these scaling predictions are in excellent agreement with the corresponding computational findings of Ref.~\cite{Kundu_Damle_PRX_2025} and Ref.~\cite{Pandey_Kundu_Damle_NonBipartiteDimerLooparXiv2026}. In addition, we have seen in Sec.~\ref{sec:ScalingTheory} that our scaling theory also leads to concrete predictions for the behavior of various observables related to the Ising variable $\zeta$ defined in Sec.~\ref{sec:IsingVariables}, and the results of our Monte Carlo simulations are in full agreement with these predictions as well.

Given that this amounts to an essentially complete theoretical picture for the Ising character of these interesting classical confinement-deconfinement transitions in such dimer-loop models, two natural question arise: Are there interesting $T=0$ quantum phase transitions that constitute the quantum analogs of such confinement-deconfinement phenomena? How can one adapt these classical ideas to produce a fully quantum scaling theory for universal aspects of such $T=0$ confinement-deconfinement transitions?
We hope to return to these questions in future work.

\section*{Acknowledgments}
KD thanks Max Metlitski for a stimulating discussion, Ludovic Jaubert for a guided tour of the SLE literature on Ising domain walls, and Souvik Kundu for a fruitful collaboration on earlier work that provided the motivation for the questions addressed here.
We gratefully acknowledge generous allocation of computing resources by the Department of Theoretical Physics (DTP) of the Tata Institute of Fundamental Research (TIFR), and related technical assistance from K. Ghadiali and A. Salve. The work of JP was supported at the TIFR by a graduate fellowship from DAE, India. KD was supported at the TIFR by DAE, India, and in part by a J.C. Bose Fellowship (JCB/2020/000047) of SERB, DST India, and by
the Infosys-Chandrasekharan Random Geometry Center (TIFR).

\bibliography{bibliographyMerged}

\appendix 

\begin{figure*}
	\centering
	\includegraphics[width=0.24\textwidth]{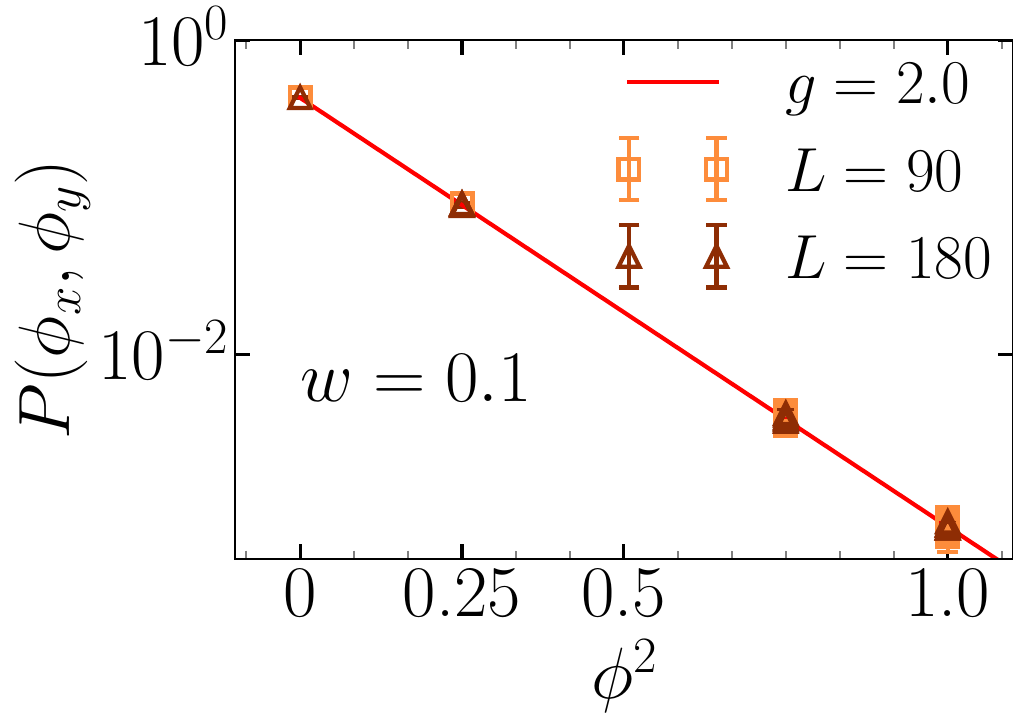}
	\hfill
	\includegraphics[width=0.24\textwidth]{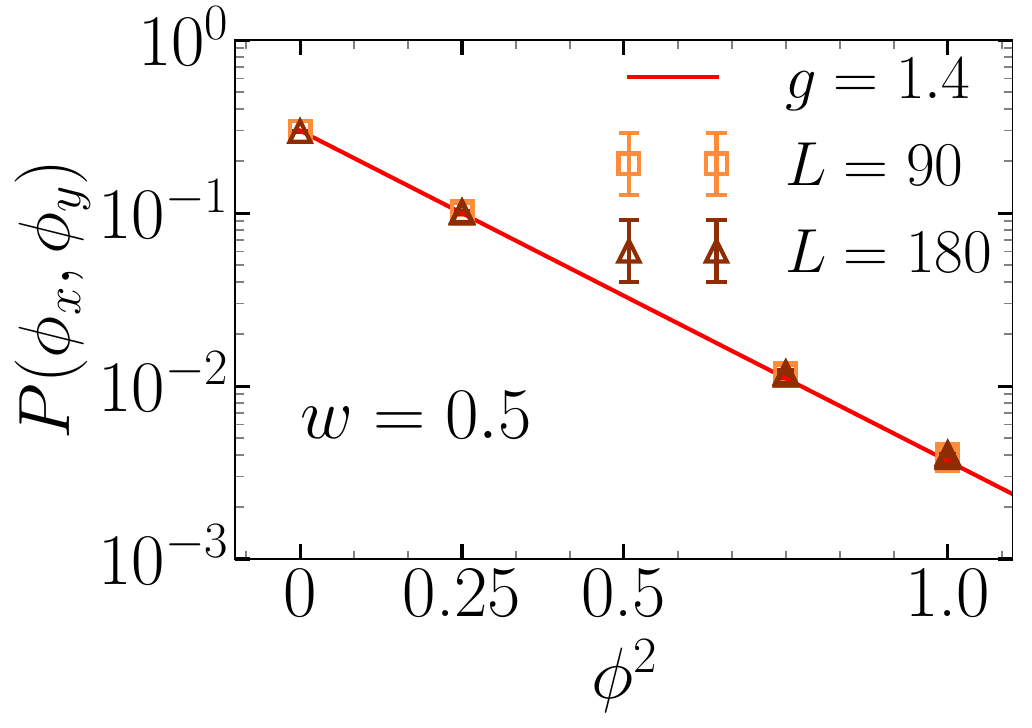}
	\hfill
	\includegraphics[width=0.24\textwidth]{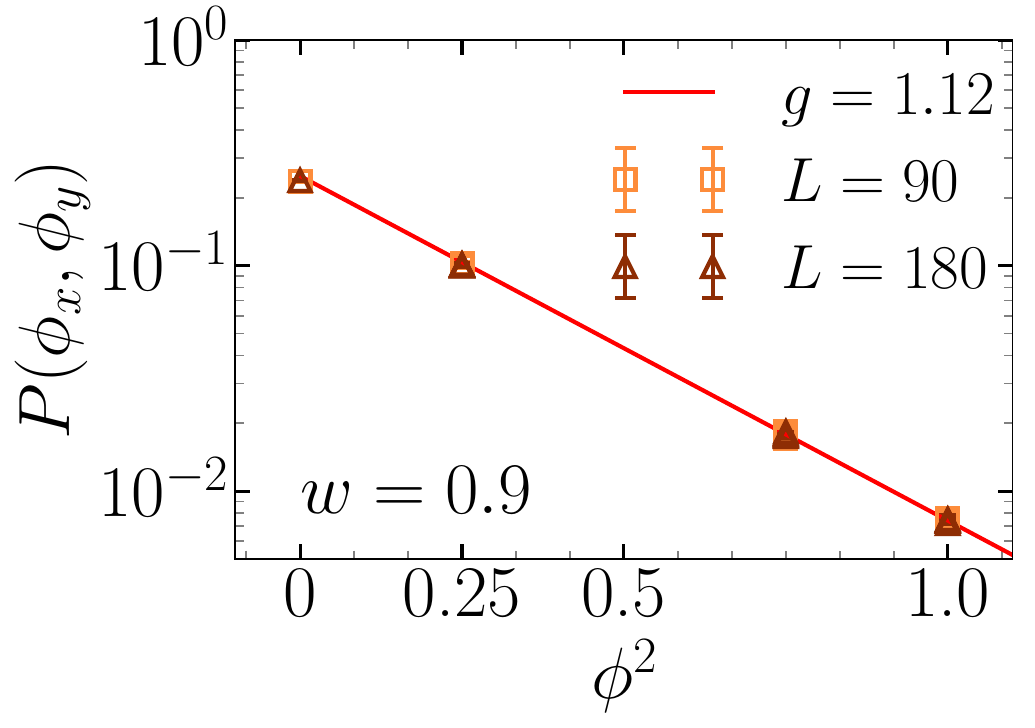}
	\hfill
	\includegraphics[width=0.24\textwidth]{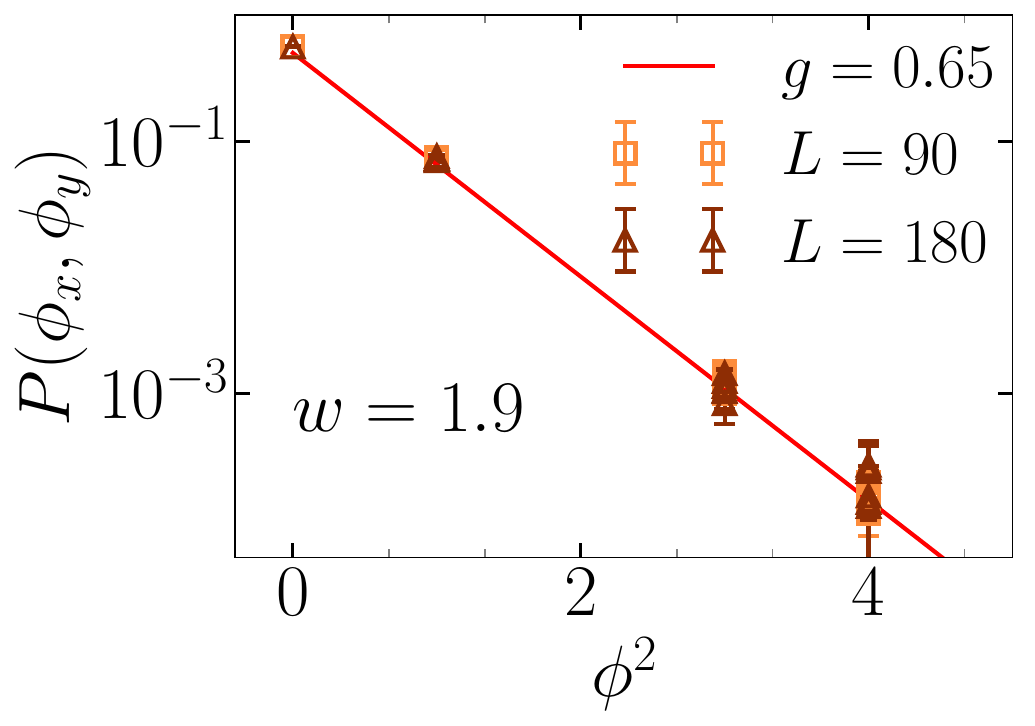}
	
	\makebox[0.24\textwidth]{(a)}
	\hfill
	\makebox[0.24\textwidth]{(b)}
	\hfill
	\makebox[0.24\textwidth]{(c)}
	\hfill
	\makebox[0.24\textwidth]{(d)}
	
	\vspace{2mm}
	
	\includegraphics[width=0.24\textwidth]{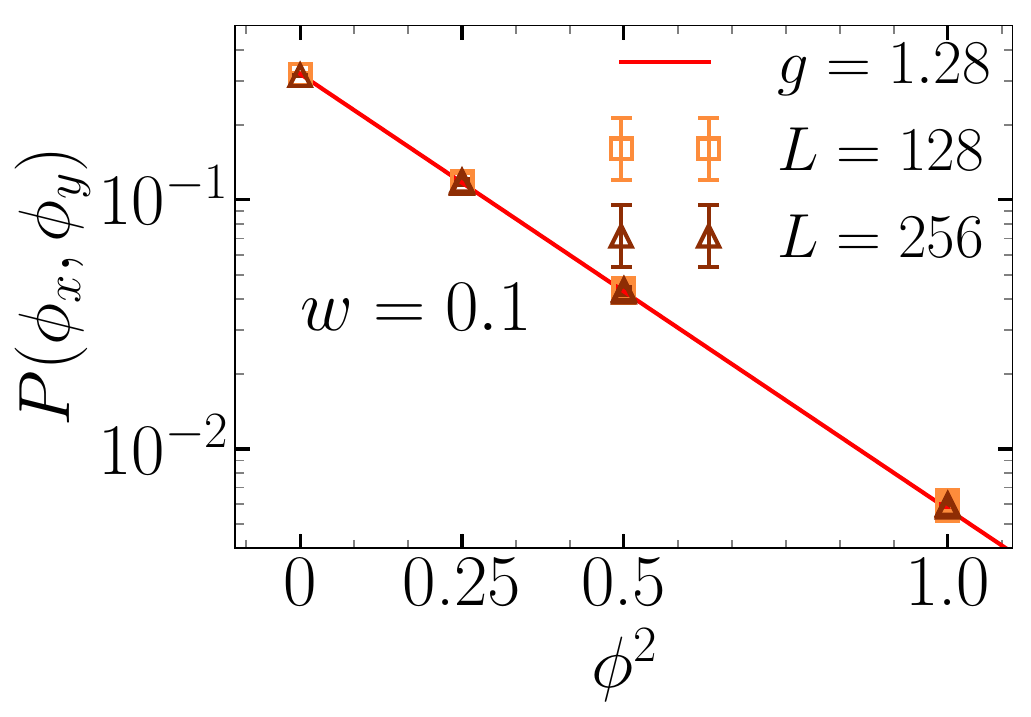}
	\hfill
	\includegraphics[width=0.24\textwidth]{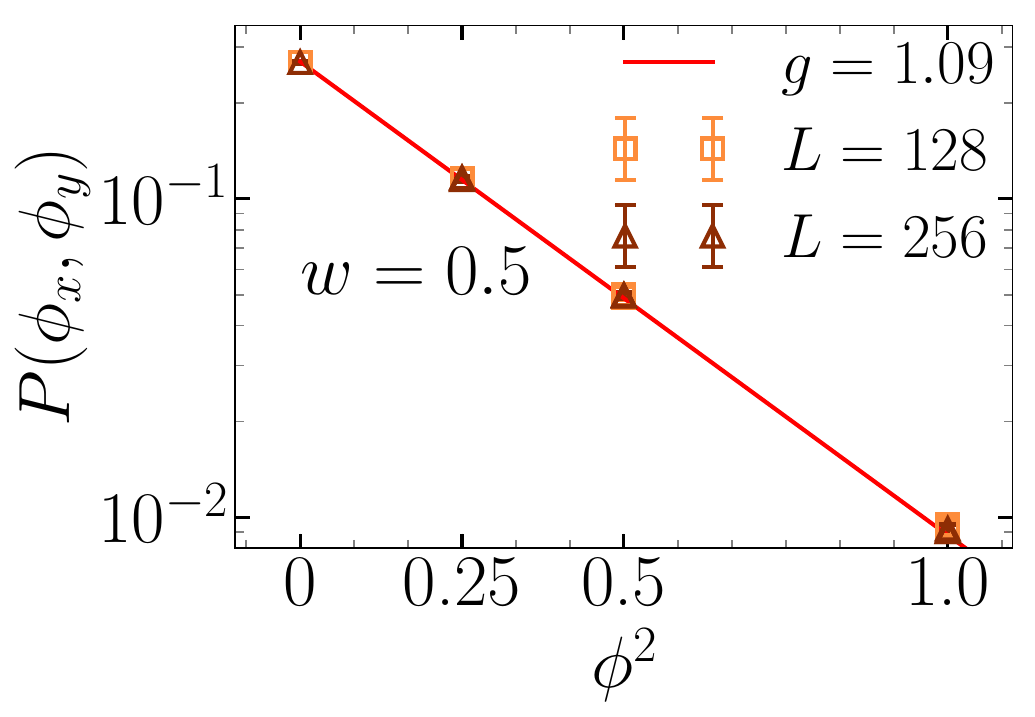}
	\hfill
	\includegraphics[width=0.24\textwidth]{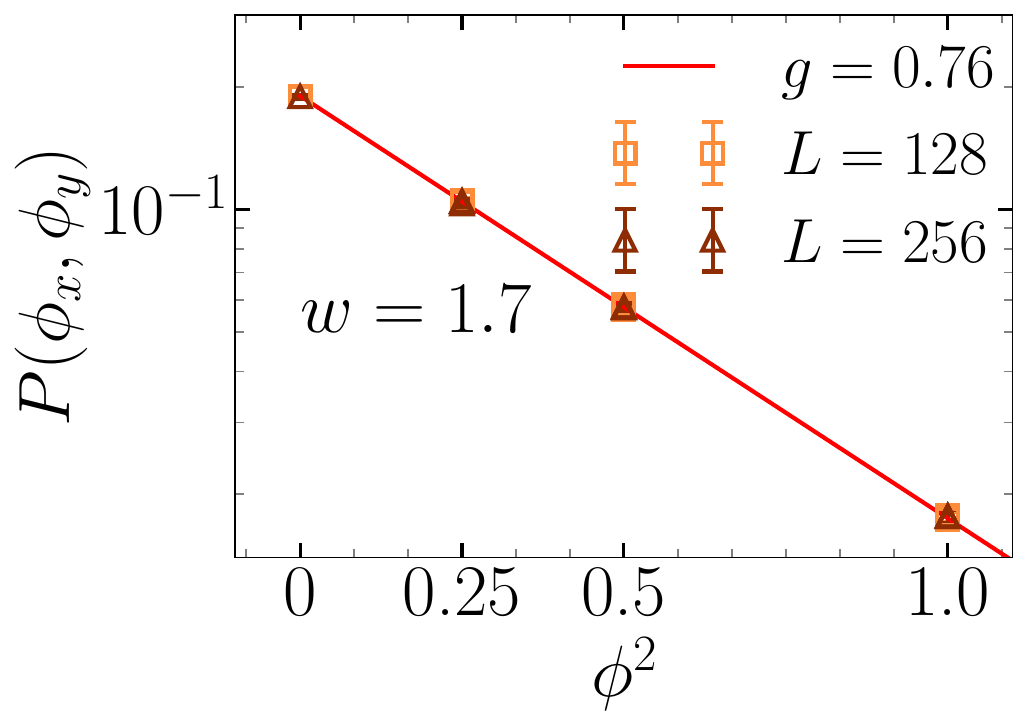}
	\hfill
	\includegraphics[width=0.24\textwidth]{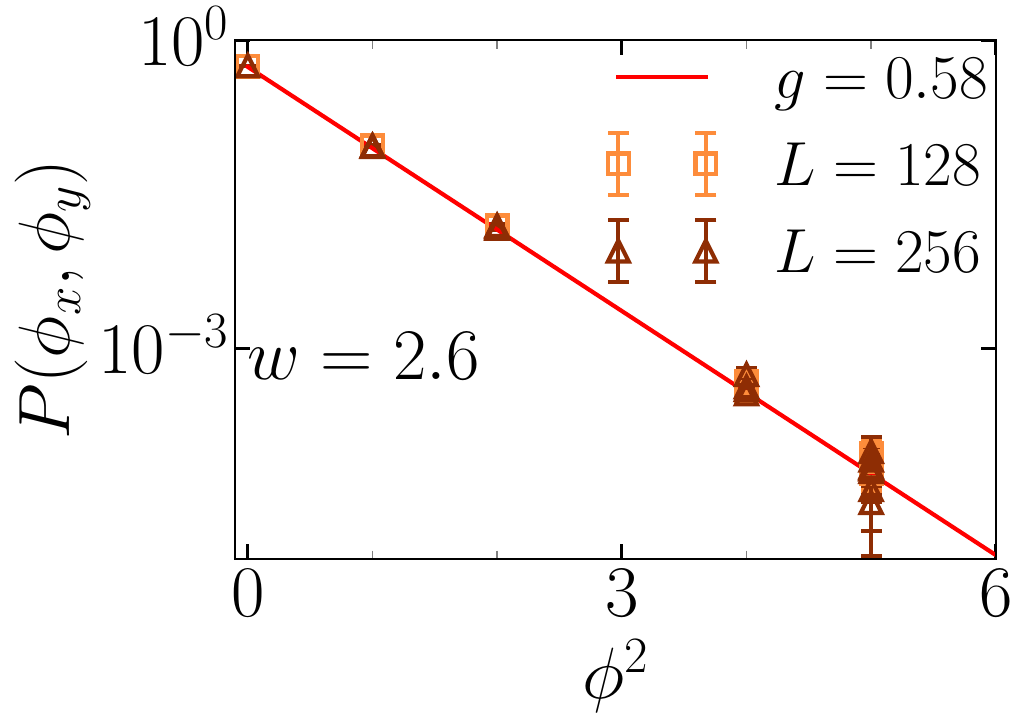}
	
	\makebox[0.24\textwidth]{(e)}
	\hfill
	\makebox[0.24\textwidth]{(f)}
	\hfill
	\makebox[0.24\textwidth]{(g)}
	\hfill
	\makebox[0.24\textwidth]{(h)}
	
	\caption{Probability distributions of the fluxes $P(\phi_x,\phi_y)$, as defined in Ref.~\cite{Kundu_Damle_PRX_2025}, for the honeycomb- and square-lattice dimer-loop models at representative values of $w$ in the two phases. Panels (a)--(d) show results for the honeycomb-lattice model, for which $\phi^2=\phi_x^2+\phi_y^2+\phi_x\phi_y$, while panels (e)--(h) show results for the square-lattice model, for which $\phi^2=\phi_x^2+\phi_y^2$. Away from the critical point $w_c$, the flux distributions in both phases are described by an $L$-independent Gaussian form, $P(\phi_x,\phi_y)\sim\exp(-\pi g(\phi^2))$ on both lattices. In the $w>w_c$ phase, non-integer flux sectors are exponentially suppressed in the thermodynamic limit in both cases.}
	
	\label{fig:FluxHistograms}

\end{figure*}

\begin{figure*}
	\centering
	
	\includegraphics[width=0.24\textwidth]{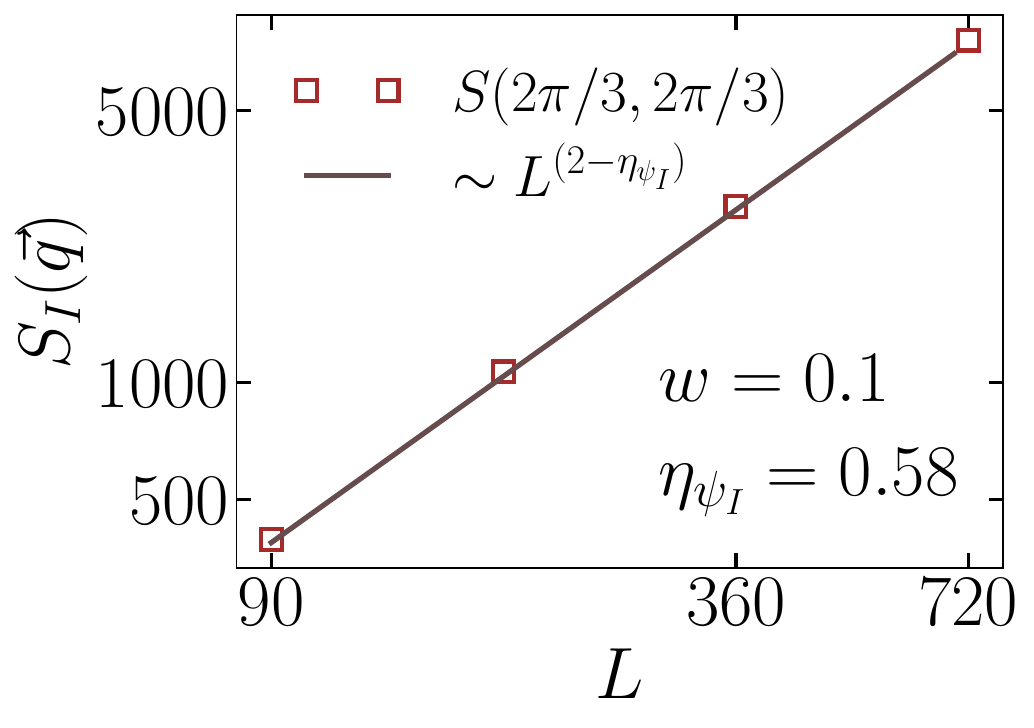}
	\hfill
	\includegraphics[width=0.24\textwidth]{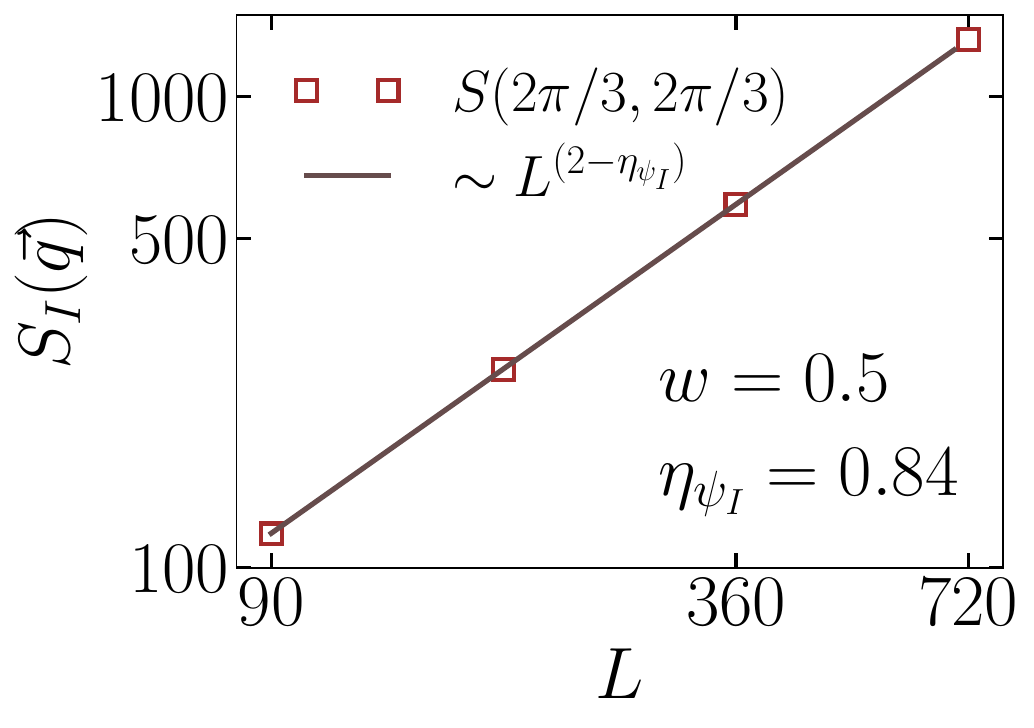}
	\hfill
	\includegraphics[width=0.24\textwidth]{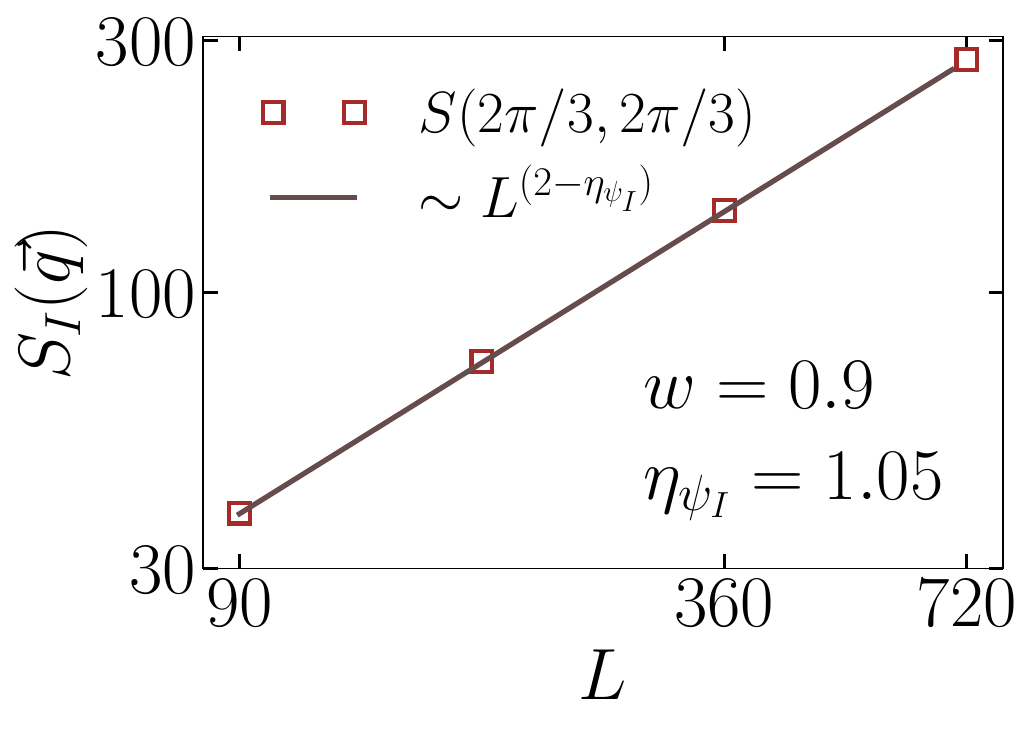}
	\hfill
	\includegraphics[width=0.24\textwidth]{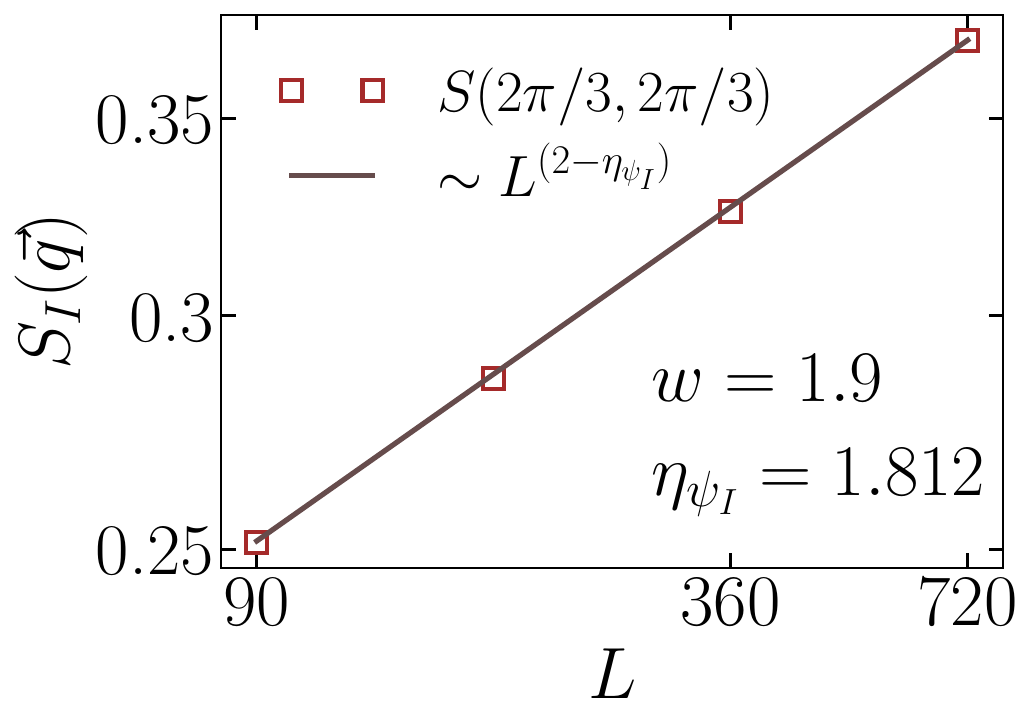}
	
	\makebox[0.24\textwidth]{(a)}
	\hfill
	\makebox[0.24\textwidth]{(b)}
	\hfill
	\makebox[0.24\textwidth]{(c)}
	\hfill
	\makebox[0.24\textwidth]{(d)}
	
	\vspace{2mm}
	
	\includegraphics[width=0.24\textwidth]{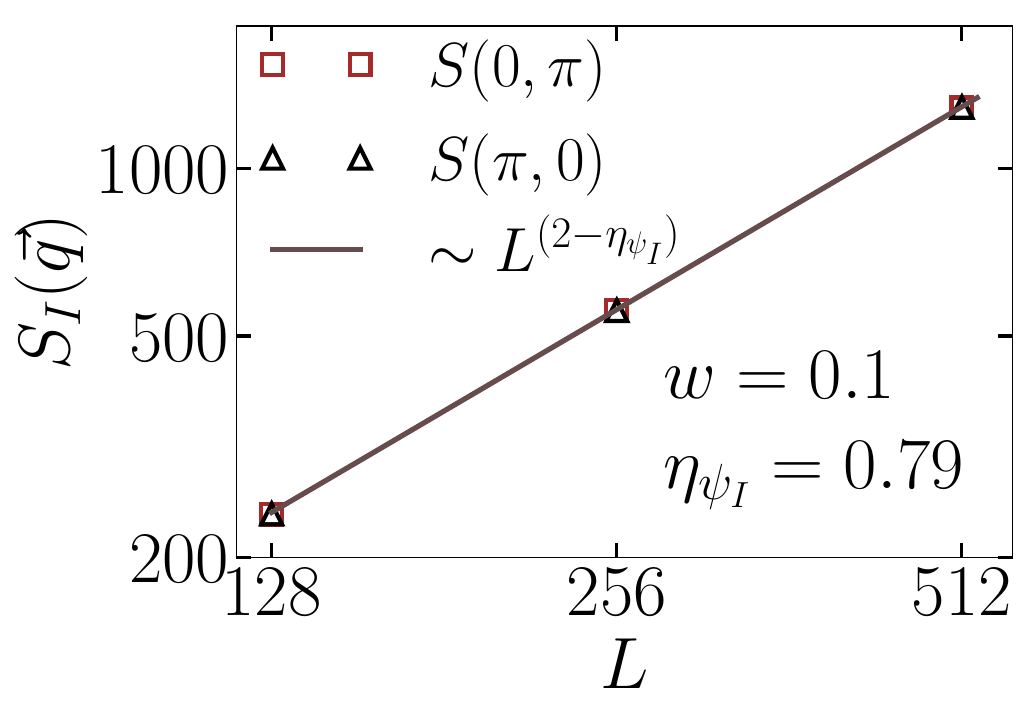}
	\hfill
	\includegraphics[width=0.24\textwidth]{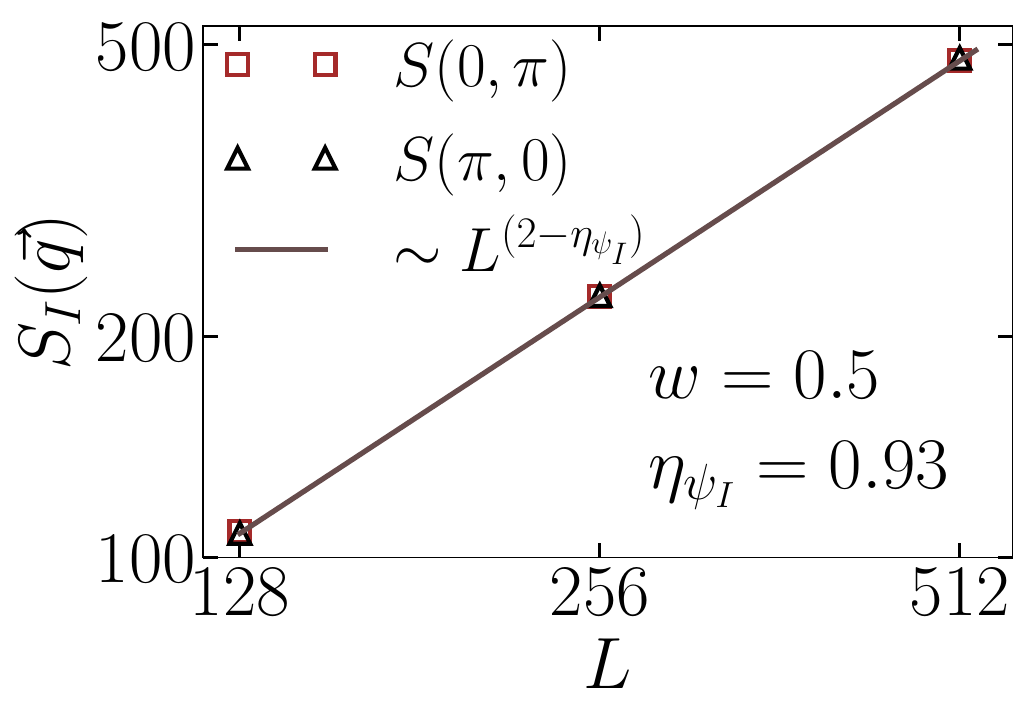}
	\hfill
	\includegraphics[width=0.24\textwidth]{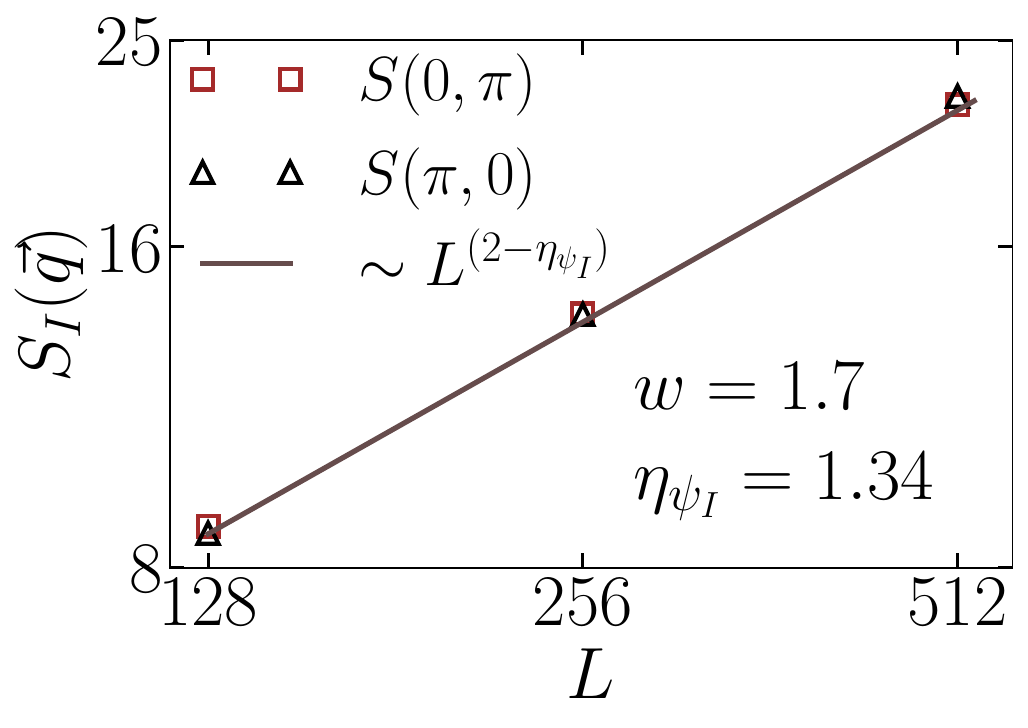}
	\hfill
	\includegraphics[width=0.24\textwidth]{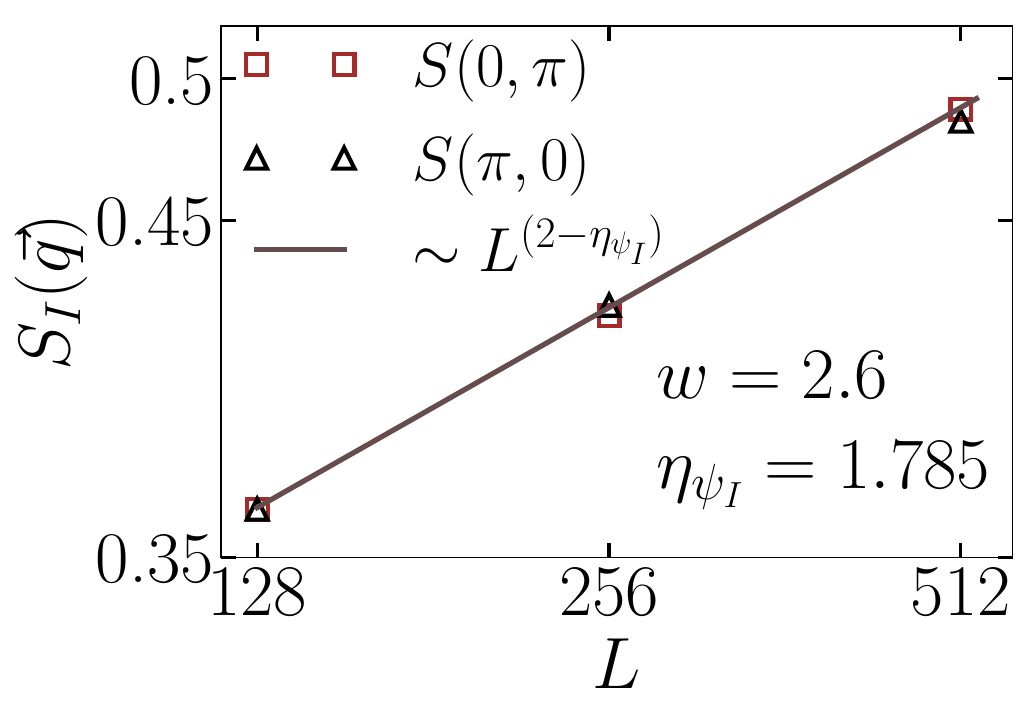}
	
	\makebox[0.24\textwidth]{(e)}
	\hfill
	\makebox[0.24\textwidth]{(f)}
	\hfill
	\makebox[0.24\textwidth]{(g)}
	\hfill
	\makebox[0.24\textwidth]{(h)}
	
	\caption{Power-law scaling of the Ising structure factor peaks at representative values of $w$ in the two phases of the bipartite lattice dimer-loop models. Panels (a)--(d) show the peak at $\vec{q}=(2\pi/3,2\pi/\sqrt{3})$ of the honeycomb-lattice dimer-loop model, while panels (e)--(h) show the peaks at $\vec{q}=(0,\pi)$ and $(\pi,0)$ for the square-lattice dimer-loop model. The power-law fits allow us to extract a best-fit value of the exponent $\eta_{\psi_{I}}$ for each value of $w$.}
	
	\label{fig:PowerLawPeakScaling}
\end{figure*}

\widetext

\section*{Appendix}
In this appendix, we first present illustrative examples of the fits used to determine $g(w)$ from data on the flux distribution. These fits are shown for a set of representative $w$ values in Fig.~\ref{fig:FluxHistograms}. In addition we present examples of the fits used to obtain the power-law scaling exponent of the power-law Bragg peaks in the structure factor of the Ising variables $\zeta$ at the three-sublattice (columnar) wavevectors in the honeycomb lattice (square lattice) dimer-loop model. These fits are shown in Fig.~\ref{fig:PowerLawPeakScaling}.

\end{document}